\documentclass[a4paper,11pt]{article}
\ifdefined\pdfoutput
  \pdfoutput=1
\fi
\usepackage{jheppub}
\usepackage{graphicx}
\usepackage{subcaption}
\usepackage{dsfont}
\usepackage[dvipsnames]{xcolor}
\usepackage{etoolbox}
\usepackage[T1]{fontenc}
\usepackage{amsmath}
\usepackage{amssymb}
\usepackage{bbm}
\usepackage{mathtools}
\usepackage{hyperref}
\usepackage{amsthm}
\usepackage{physics}
\usepackage{float}
\usepackage{tensor}
\usepackage{tikz}
\makeatletter
\patchcmd{\maketitle}{\@fpheader}{\\}{}{}
\usepackage{xcolor}
\usetikzlibrary{arrows.meta,decorations.pathmorphing,decorations.markings}
\usetikzlibrary{arrows.meta,decorations.markings}
\usetikzlibrary{calc}

\definecolor{outerblue}{HTML}{2563A6}
\definecolor{looporange}{HTML}{C76318}
\definecolor{contourpurple}{HTML}{7B3FB5}

\newcommand{\planeaxes}[2]{\draw[axis] (-3.3,0) -- (5.25,0)
    node[right=3pt,black] {$\operatorname{Re}s_1$};
  \draw[axis] (0,#1) -- (0,#2)
    node[above,black] {$\operatorname{Im}s_1$};
}

\newcommand{\branchpoints}{\foreach \x/\y in
    {-1.55/1.25,1.55/1.25,-1.55/-1.25,1.55/-1.25}{
    \draw[line width=.9pt]
      (\x-.065,\y-.065) -- (\x+.065,\y+.065)
      (\x-.065,\y+.065) -- (\x+.065,\y-.065);
  }
  \node[below=5pt,font=\small] at (-1.55,1.25)
    {$-s_2+im$};
  \node[below=5pt,font=\small] at (1.55,1.25)
    {$s_2+im$};
  \node[below=5pt,font=\small] at (-1.55,-1.25)
    {$-s_2-im$};
  \node[below=5pt,font=\small] at (1.55,-1.25)
    {$s_2-im$};
}

\newcommand{\half}{\frac{1}{2}}
\newcommand{\mO}{\mathcal{O}}
\makeatother
\definecolor{GrayBlue}{HTML}{1263D6}
\usepackage[english]{babel}

\title{Many backreacted bouncing geodesics in JT gravity}

\author[a,b,c]{Ahmed Almheiri,}
\author[a,c]{Yuhang Liu}

\affiliation[a]{Simons Center for Geometry and Physics, Stony Brook University,\\
Stony Brook, NY 11794, USA}
\affiliation[b]{Center for Cosmology and Particle Physics, New York University, New York, NY 10003, USA}
\affiliation[c]{New York University Abu Dhabi, Abu Dhabi, P.O. Box 129188, United Arab Emirates}

\emailAdd{almheiri@nyu.edu, yl13972@nyu.edu}

\abstract{We study the analytic extension of the thermal two-point function in JT gravity at finite $G_N$ on the disk. We show that continuing Euclidean time separation to negative values generates a sequence of non-perturbative terms that can be matched onto solutions of JT gravity. These describe complexified black hole spacetimes with a number of asymptotic boundaries connected through the inner horizon region. The path of the matter particle introduced by the correlator enters this region and, in the UV limit, approaches a null bouncing geodesic. Up to a remnant divergence from the coincident singularity, all of the non-perturbative corrections are finite in this limit, showing that backreaction can smooth out the bouncing singularity. We find that the infinite sum generates a natural boundary that bounds the analytic extension of the correlator.}

\AtEndDocument{\begingroup\bibliographystyle{JHEP}\bibliography{bibi}\endgroup}

\usepackage{placeins}
\usepackage{needspace}
\newif\ifsectionthreelayoutred
\sectionthreelayoutredfalse
\newcommand{\sectionthreelayoutmark}[1]{\begingroup
  \setlength{\fboxsep}{2pt}\setlength{\fboxrule}{0.35pt}\ifsectionthreelayoutred
    \fcolorbox{red}{white}{#1}\else
    \fcolorbox{white}{white}{#1}\fi
  \endgroup
}
\newcommand{\sectionthreeprofilepair}[2]{\sectionthreelayoutmark{\resizebox{.98\linewidth}{!}{\includegraphics[height=5cm]{#1}\hspace{3mm}\includegraphics[height=5cm]{#2}}}}

\begin{document}

\leftline{}
\vskip 2cm
\maketitle

\section{Introduction}

Boundary anchored two point functions seem to display signatures of curvature singularities under suitable analytic continuations{~\cite{Fidkowski:2003nf,Festuccia:2005pi}}. This manifests as a singularity in the correlator from null geodesics that reflect off the curvature singularity{~\cite{Afkhami-Jeddi:2025wra}}. For related works, see \cite{Ceplak:2024bja, Grozdanov:2026cut, Ceplak:2026ard,Oh:2026dky,Arnaudo:2026tcy,Jia:2026qvp,Valach:2026xjk, Ceplak:2025dds,Giombi:2026kdz,Grozdanov:2026ktq} However, singularities of boundary correlators are sometimes smoothed out by the probe backreacting on the geometry{~\cite{Fitzpatrick:2015dlt,Fitzpatrick:2016ive,Chen:2017yze, Yang:2018gdb, Faulkner:2017hll}} as the magnitude of the correlator competes with $e^{1/G_N}$. See \cite{Komargodski:2026oob} for an argument that finite $G_N$ smooths out some bouncing geodesic singularities.   This obstructs the probe from reaching too close to the singularity.  A related smoothing by finite string length effects has been studied in~\cite{Dodelson:2025jff,Buric:2026sit}. See also \cite{Batra:2026otu,Almheiri:2026cpv} for resolution of  bulk cone singularities due to finite $G_N$ effects.

In this work, we demonstrate this backreaction smoothing of bouncing geodesic singularities in JT black holes. The conformal diagram of these black holes resembles closely that of rotating BTZ or Reissner-Nordstrom black holes, featuring an inner horizon and an analytic extension to an infinite number of separate asymptotic AdS regions. The spacetime is locally AdS$_2$ everywhere and so there is no curvature singularity behind the inner horizon{~\cite{Mertens_2023}}. The closest thing to a singularity is that the dilaton tends to $-\infty$ there, suggesting that higher spacetime topologies might become important.

These black holes admit bouncing geodesics that start in one exterior and bounce off the ``singularity'' and reach a different asymptotic boundary in the future or past. These contributions to a single boundary correlator are revealed by analytic continuation of its arguments. As discussed in {\cite{ahmad2026continuingpastinnerhorizon}}, there are continuations that can relocate the operator insertions to any of the asymptotic exteriors in the maximally extended black hole spacetime. When these operators are null separated in the bulk, this continued boundary correlator becomes singular.

We will show that backreaction in JT gravity modifies this conclusion. We do this by implementing analytic continuations of the exact disk level JT correlation function found in {\cite{Yang:2018gdb,Mertens:2017mtv}}. This correlation function is known at finite Schwarzian coupling $C\equiv\phi_r/(8\pi G_N)$ in terms of  energy integrals as
\begin{align}
   G(u)  = {1 \over \cal N}\int \! \! \prod_{k= 1,2} \dd E_k \, \sinh [2 \pi \sqrt{2C E_k}] \times e^{-E_1 u - E_2  (\beta - u)}  {\Gamma\left[ \Delta \pm i \sqrt{2C E_1} \pm i\sqrt{2C E_2} \right] },  
\end{align}
where $u$ is the Euclidean time separation between the operators, $\beta$ is the inverse temperature, ${\cal N}$ is a normalization factor,  and the $\pm$ inside the $\Gamma$'s indicate a product over all possible signs (four terms in total).  With the short-distance normalization used here, ${\cal N}=\frac14 C^{2\Delta-2}\mathcal N_{\beta/C,\Delta}$, where $\mathcal N_{\beta,\Delta}$ is defined in~\eqref{norm}; in units $C=1$, this reduces to ${\cal N}=\mathcal N_{\beta,\Delta}/4$. As discussed recently in {\cite{ahmad2026continuingpastinnerhorizon}}, the continuation can be motivated from the semi-classical correlator
\begin{align}
    G(u) \sim  \mathrm{Exp}\left[-2 \Delta \ln\left(\sin{\pi u \over \beta} \right) \right].
\end{align}
For $u>0$, continuing $u \to -u-i0$ below the origin multiplies this correlator by an overall phase factor,
\begin{align}
    G(u) \to G(-u-i0) = G(u)e^{2\pi i \Delta}.
\end{align}
Interpreting the semi-classical correlator as $e^{-\Delta L}$ where $L$ is the renormalized geodesic length, this phase factor represents a timelike length of $2 \pi i$. This is precisely the timelike length between images of the same point in the different exteriors.

We implement this continuation to the exact disk-level two point function in JT gravity. Writing $u=-\epsilon-i0$ with $\epsilon>0$, we find at small $\epsilon$,
\begin{align}
G(-\epsilon-i0) \approx \ &
{e^{2\pi i\Delta}\over \epsilon^{2\Delta}}
+{i\sqrt{2\pi}\over2^{2\Delta}\Gamma(2\Delta)\sqrt{\epsilon}}
\left({\beta\over v}\right)^{3/2}
\sum_{n=1}^{\infty}
\left(\frac{2\pi n}{\epsilon}\right)^{4\Delta-1}\nonumber
\\
&\times\left[
(n+1)e^{2\pi in\Delta}
 e^{ -2\pi^2n^2/\epsilon+2\pi^2(n+1)^2/v-2\pi^2/\beta  }
\right.\nonumber \\
&\hspace{21mm}\left.
-(n-1)e^{2\pi i(n-2)\Delta}
 e^{ -2\pi^2n^2/\epsilon+2\pi^2(n-1)^2/v-2\pi^2/\beta  }
\right].
\label{eq:finalG_intro}
\end{align}
where $v \equiv \beta+\epsilon$. To restore  the Schwarzian coupling of JT gravity{~\cite{Maldacena:2016upp}}, replace $(u,\beta)$ by $(u/C,\beta/C)$ and multiply the correlator by $C^{-2\Delta}$; this convention fixes the leading short-distance term to $u^{-2\Delta}$. In each of exponentially small term, we see a competition between a divergent prefactor $\epsilon^{-4 \Delta + 1/2}$ and an exponential factor that vanishes more rapidly, $e^{-2 \pi n^2/\epsilon}$, as $\epsilon \to 0^+$; the backreaction cuts off the divergence. One way to think about this is that the competition is between a Boltzmann factor suppression $\rho(E(\epsilon))e^{-\beta E(\epsilon)} \approx ^{-2 \pi n^2/\epsilon}$ and a UV singularity $\epsilon^{-4\Delta + 1/2}$. Essentially, the null limit drives up the energy to states with vanishing support. Also, the modification of the scaling of the UV power from $2\Delta \to 4\Delta$ is an additional result of backreaction; the geodesic distance between the backreacted boundary insertions scales as $\sim u^{2}$ at small $u$.

The exponential terms are non-perturbative corrections to the two point function. Their emergence is evidence of crossing a Stokes line, or a series of Stokes lines, in the $u$ plane. We also find, somewhat surprisingly, that the continued correlator retains a copy of the unbackreacted correlator. Therefore the correlator still diverges at finite $G_N$, but its behavior depends on the contribution.

Another interesting property of this expression is that the infinite sum over the non-perturbative contributions eventually obstructs extending the analytic continuation. At large $n$, the sum has the form
\begin{align}
    \sum_n {n^{4\Delta }} \times e^{-{2 \pi^2n^2\beta  \over \epsilon(\beta + \epsilon)}}.
\end{align}
This sum has a unit radius of convergence. Moreover, the quadratic exponential dependence on $n$ predicts a \emph{natural boundary} on the unit circle due to Fabry's gap theorem.{\footnote{A review of lacunary series and Fabry's gap criterion can be found in  Section~2.1 of~\cite{Mizera:2022dko}.}} Therefore, there is no analytic extension beyond $\Big|e^{-{2 \pi^2  \beta\over \epsilon(\beta + \epsilon)}}\Big| = 1$. See figure~\ref{fig:natural-boundary} for the shape of this boundary.

\begin{figure}[H]
\centering
    \sectionthreelayoutmark{\includegraphics[width=.70\linewidth]{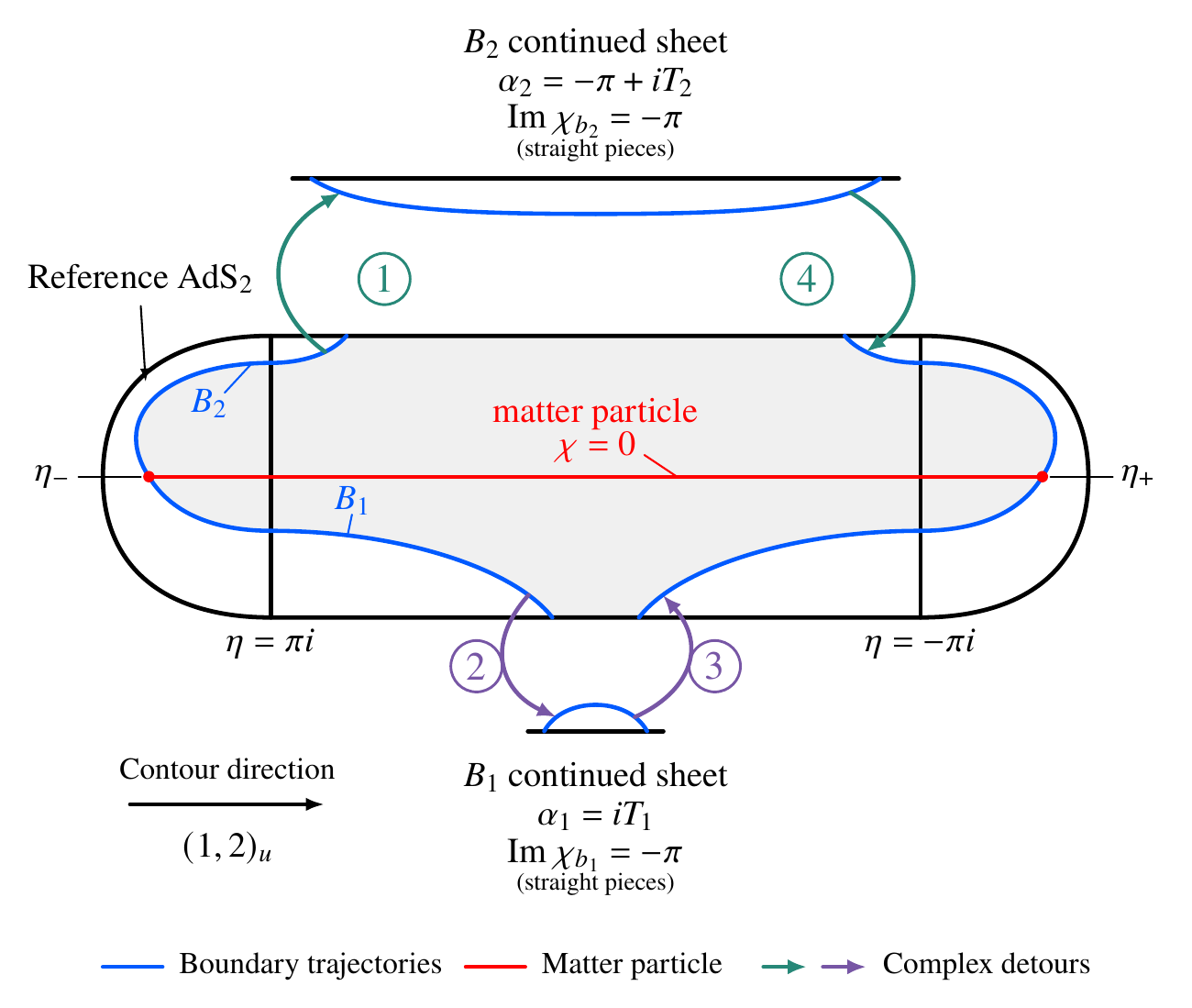}}
    \caption{The spacetime description of $(1,2)_u$.}
    \label{fig:spacetime_12}
\end{figure}

We also give spacetime interpretations to all the terms appearing in $G(-\epsilon-i0)$. Each term will be mapped to a different solution of JT gravity. These solutions will be described in terms of  trajectories of the JT boundary particle, which represents the reparameterization mode, and the matter particle inserted by the correlator{~\cite{Kitaev:2018wpr,Yang:2018gdb}}. As alluded to earlier, these geometries will involve the matter particle traveling through some number of black hole interiors and eventually out to an asymptotic boundary different from its origin. However, these spacetime will have complexified geometries where the boundary particles of the different asymptotic regions are connected in complex space. See figure, for example, \ref{fig:spacetime_12}. This means we can think of all the boundaries as part of a single boundary system.

{\flushleft \bf Note Added:} {\emph{While this work was in progress, \cite{Batra:2026gbq} appeared with overlapping results.}}

\section{Continuation of the exact disk correlator}

In this section, we study the analytic continuation of the exact disk correlator studied in {\cite{ahmad2026continuingpastinnerhorizon,Yang:2018gdb,Mertens:2017mtv}} that transports one  operator insertion to a future or past universe. For convenience, we rescale $(E_i^{-1},u,\beta) \to \phi_r \times (E_i^{-1},u,\beta)$ and then redefine $E_i = s_i^2/2$. We will sometimes refer to $s_i$ as the energy. The integral representation of the correlator then takes the form
\begin{align}
    \! \! \! G(u) &\equiv \tr \left[ e^{- \beta H} \mO(u) \mO(0) \right] \! = \! \! \int_{-\infty}^\infty  \! \! \!  \dd s_1 \dd s_2 s_1 s_2  e^{2 \pi s_1 + 2 \pi s_2-{s_1^2 \over 2} u - {s_2^2 \over 2}  (\beta - u)}  {\Gamma\left[ \Delta \pm i s_1 \pm is_2 \right] }, \\
    \! &= \! \! \int_{-\infty}^\infty \! \!   \! {\dd s_+ \dd s_- \over 8} (s_+^2 - s_-^2)  e^{2 \pi s_+-{\beta (s_+^2 + s_-^2) \over 8}+{ s_+ s_- \over 2}\left( {\beta \over 2} - u \right) }  {\Gamma\left[ \Delta \pm i s_\pm \right] },
\end{align}
where $s_\pm = s_1 \pm s_2$ and we used the symmetry in $s_i \to -s_i$ to extend the limits to $\pm \infty$. We will first analyze this integral in the probe limit and then discuss the effects of backreaction. Our ultimate goal will be to explain the integral's behavior under the continuation with semi-classical bulk descriptions.

\subsection{The probe limit}

We define the probe limit by the hierarchy $\phi_r/\beta \gg \Delta^2$, which in our rescaled parameters $\beta^{-1} \gg \Delta^2$. If we also take the semi-classical background limit where $\phi_r/\beta \gg 1$, then we expect the $s_1,s_2, s_+$ integrals to be highly peaked around a saddle point given by the thermal ensemble values, representing weak backreaction. The saddle values are $2 s_1^* = 2 s_2^* = s_+^* = 4\pi/\beta$. By contrast, the $s_-$ saddle $\sim \Delta$ at $\Delta \gg 1$. This justifies dropping the $\beta s_-^2/8$ in the exponential. The remaining integral is 
\begin{align}
     \int_{-\infty}^\infty  \! \dd w  e^{{ w}\left( {\beta \over 2} - u \right) }  {\Gamma\left[ \Delta \pm i w \beta/2\pi\right] }.
\end{align}
Here we introduced $w \equiv 2\pi s_-/\beta$, which can be interpreted  as the frequency of the probe field. This integral can be done exactly and gives the standard one-dimensional thermal correlator $(\sin \pi u/\beta)^{-2\Delta}${~\cite{Mertens:2017mtv,Lam:2018pvp}}. Nevertheless, it will be instructive for the backreacted case to focus on the inverse Fourier integral representation. In this subsection we will set $\beta = 2\pi$ for convenience; it can be restored by $(w^{-1},u) \to {2 \pi \over \beta}(w^{-1},u)$.

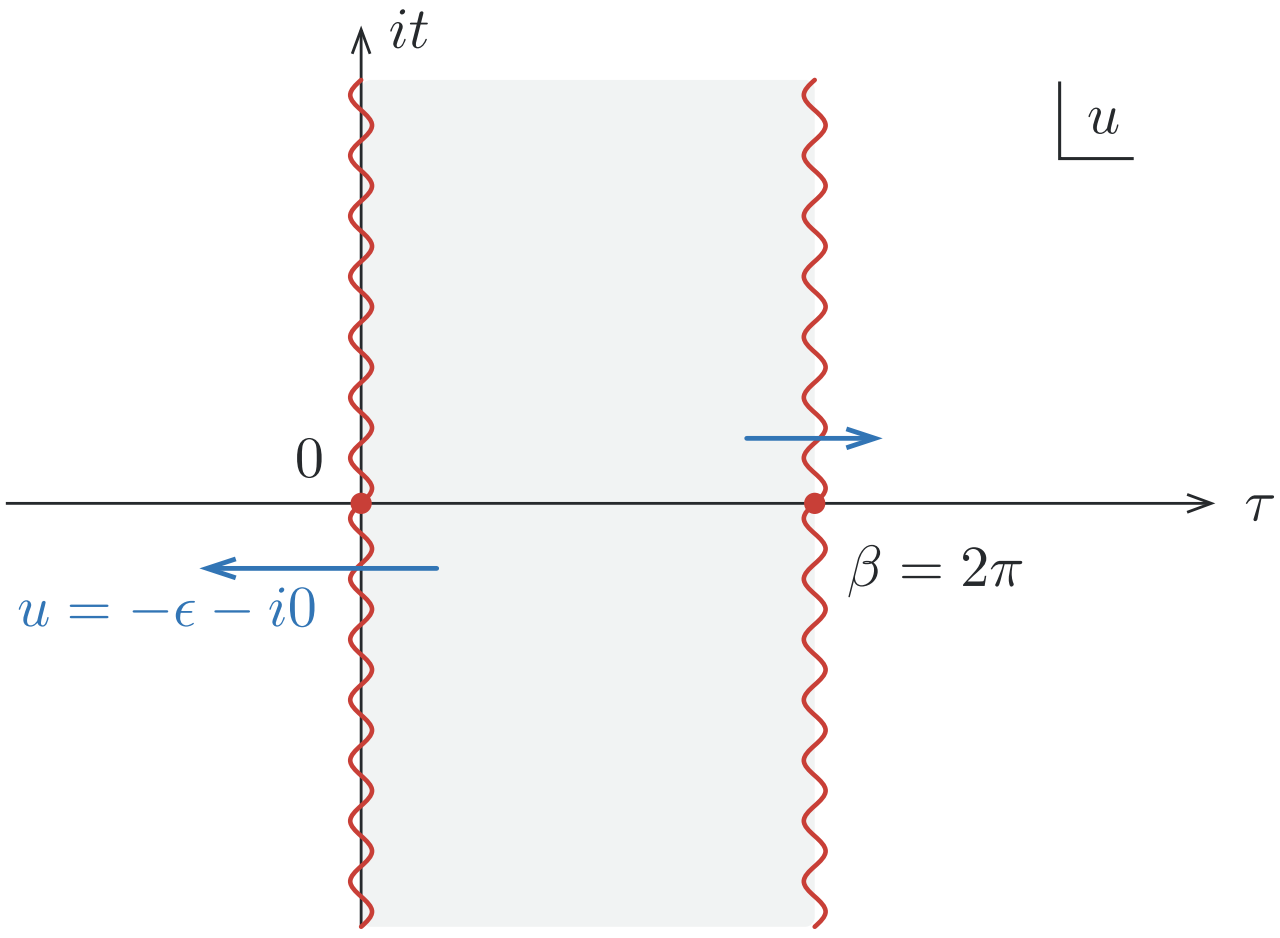
\begin{figure}[H]
    \centering

\begingroup
\definecolor{StripInk}{HTML}{26292C}
\definecolor{StripFill}{HTML}{F1F3F3}
\definecolor{StripRed}{HTML}{C83F37}
\definecolor{StripBlue}{HTML}{3275B5}

\begin{tikzpicture}[
  x=1cm,y=1cm,
  axis/.style={StripInk,line width=.53pt,
    -{Straight Barb[length=1.6mm,width=1.18mm]}},
  cut/.style={StripRed,line width=.87pt,line cap=round},
  shift arrow/.style={StripBlue,line width=.90pt,line cap=round,
    -{Straight Barb[length=1.9mm,width=1.25mm]}},
  every node/.style={inner sep=1.55pt}
]
\def\BetaX{3}
\def\Bottom{-2.8}
\def\Top{2.8}

\newcommand{\DrawThermalCut}[1]{\draw[cut] (#1,\Bottom)
    foreach \period in {0,...,13}{
      .. controls ({#1+.0377},{\Bottom+.4*\period+.0333})
              and ({#1+.072},{\Bottom+.4*\period+.0667})
          .. ({#1+.072},{\Bottom+.4*\period+.1})
      .. controls ({#1+.072},{\Bottom+.4*\period+.1333})
              and ({#1+.0377},{\Bottom+.4*\period+.1667})
          .. (#1,{\Bottom+.4*\period+.2})
      .. controls ({#1-.0377},{\Bottom+.4*\period+.2333})
              and ({#1-.072},{\Bottom+.4*\period+.2667})
          .. ({#1-.072},{\Bottom+.4*\period+.3})
      .. controls ({#1-.072},{\Bottom+.4*\period+.3333})
              and ({#1-.0377},{\Bottom+.4*\period+.3667})
          .. (#1,{\Bottom+.4*(\period+1)})
    };
  \fill[StripRed] (#1,0) circle[radius=2pt];
}

\fill[StripFill,rounded corners=1.8pt]
  (0,\Bottom) rectangle (\BetaX,\Top);

\draw[axis] (-2.35,0) -- (5.65,0);
\draw[axis] (0,\Bottom) -- (0,3.16);
\node[anchor=west,text=StripInk] at (5.78,-.03) {$\tau$};
\node[anchor=west,text=StripInk] at (.12,3.14) {$it$};

\DrawThermalCut{0}
\DrawThermalCut{\BetaX}

\draw[shift arrow] (.50,-.43) -- (-1.07,-.43);
\node[anchor=east,text=StripBlue] at (-.23,-.70) {$u=-\epsilon-i0$};
\draw[shift arrow] ({\BetaX-.45},.43) -- ({\BetaX+.45},.43);
\node[anchor=west,text=StripInk] at ({\BetaX+.15},-.45) {$\beta=2\pi$};
\node[anchor=west,text=StripInk] at (-0.5,.3) {$0$};

\draw[StripInk,line width=.57pt] (4.62,2.79) -- (4.62,2.28)
  -- (5.11,2.28);
\node[text=StripInk] at (4.91,2.53) {$u$};
\end{tikzpicture}
\endgroup

\caption{Branch cuts and analytic continuation outside of the thermal strip. Blue arrows show equivalent ways of continuation because of the symmetry of 2pt function under $u\leftrightarrow 2\pi-u$.}
    \label{analyticcontinuate}
\end{figure}

The analytic continuation we  consider can be motivated through the geodesic approximation, which applies at $\Delta \gg 1$. The $w$ saddle point equation is
\begin{align}
\pi - {  u  } = 2 \arctan { w \over \Delta} \quad \longleftrightarrow \quad {w - i \Delta  \over 2 i \Delta} = {1 \over e^{iu} - 1}, 
\end{align}
which is how a geodesic with boundary separation $u$ depends on the conserved energy along the geodesic $E \equiv i w/\Delta$. According to the geodesic analysis of {\cite{ahmad2026continuingpastinnerhorizon}}, winding $E$ around $\pm 1$ generates timelike excursions by routing the geodesic through Lorentzian turning points. This shifts the geodesic length by multiples of $2 \pi i$. For instance, a counterclockwise rotation of $E$ around $-1$, or in our convention $w$ around $i \Delta$, the geodesic length adapted to the metric $ds^2 = (x^2 + 1)d\tau^2 + (x^2 + 1)^{-1}dx^2$ transforms as
\begin{align}
    L = 2 \int_{\sqrt{E^2 - 1}}^\infty {\dd x  \over  \sqrt{x^2 -(E^2 - 1)}} \to L - 2 \int_{-\sqrt{ E^2 - 1}}^{\sqrt{ E^2 - 1}} {\dd x  \over  \sqrt{x^2 -(E^2 - 1)}}  = L - 2 \pi i \label{eq:geodesic}
\end{align}
where the $-2 \pi i$ is the length of the oppositely oriented Lorentzian excursion. Since the saddle point links $w$ and $u$, the counterclockwise rotation of $w$ around $i\Delta$ can be generated by shifting $\mathrm{Re}[u] \to \mathrm{Re}[u] - \lambda$ with $\mathrm{Im}[u]<0$; one $2\pi$ rotation of $w$ corresponds to $\lambda = 2\pi$. See figure \ref{analyticcontinuate}.

It will be useful to understand how the phase $e^{-\Delta L} \to e^{-\Delta L + 2\pi i \Delta}$ is generated in the inverse Fourier integral representation of the correlator. The defining integration contour is the real axis. As $u$ is continued clockwise to $-|u|-i0$ the integration contour must be rotated to preserve convergence at $|w| \to \infty$. Let's parameterize the analytic continuation of Euclidean time by writing $u = |u| e^{-i \theta}$ and where $\theta$ is increased from $0$ to $\pi$. The growth of the exponent as $|w| \to \infty$ along a ray of angle $\alpha$ goes as
\begin{align}
     - |w||u|e^{i (\alpha - \theta)} , &\quad \mathrm{Re}[w]>0, \quad  \alpha \in [-\pi/2,\pi/2] \\
     2\pi |w| e^{i \alpha} - |w||u|e^{i (\alpha - \theta)},  &\quad \mathrm{Re}[w]<0, \quad  \alpha \in [\pi/2,3\pi/2]
\end{align}
where we used the Stirling approximation of the $\Gamma$ functions with the principal branch logarithm. For $0 < \mathrm{Re}[u] < 2 \pi$ and Im$[u]<0$, the convergent region along the imaginary axis is Im$[w]>0$, away from the poles. See figure \ref{fig:w-contour-stages}.

\begingroup
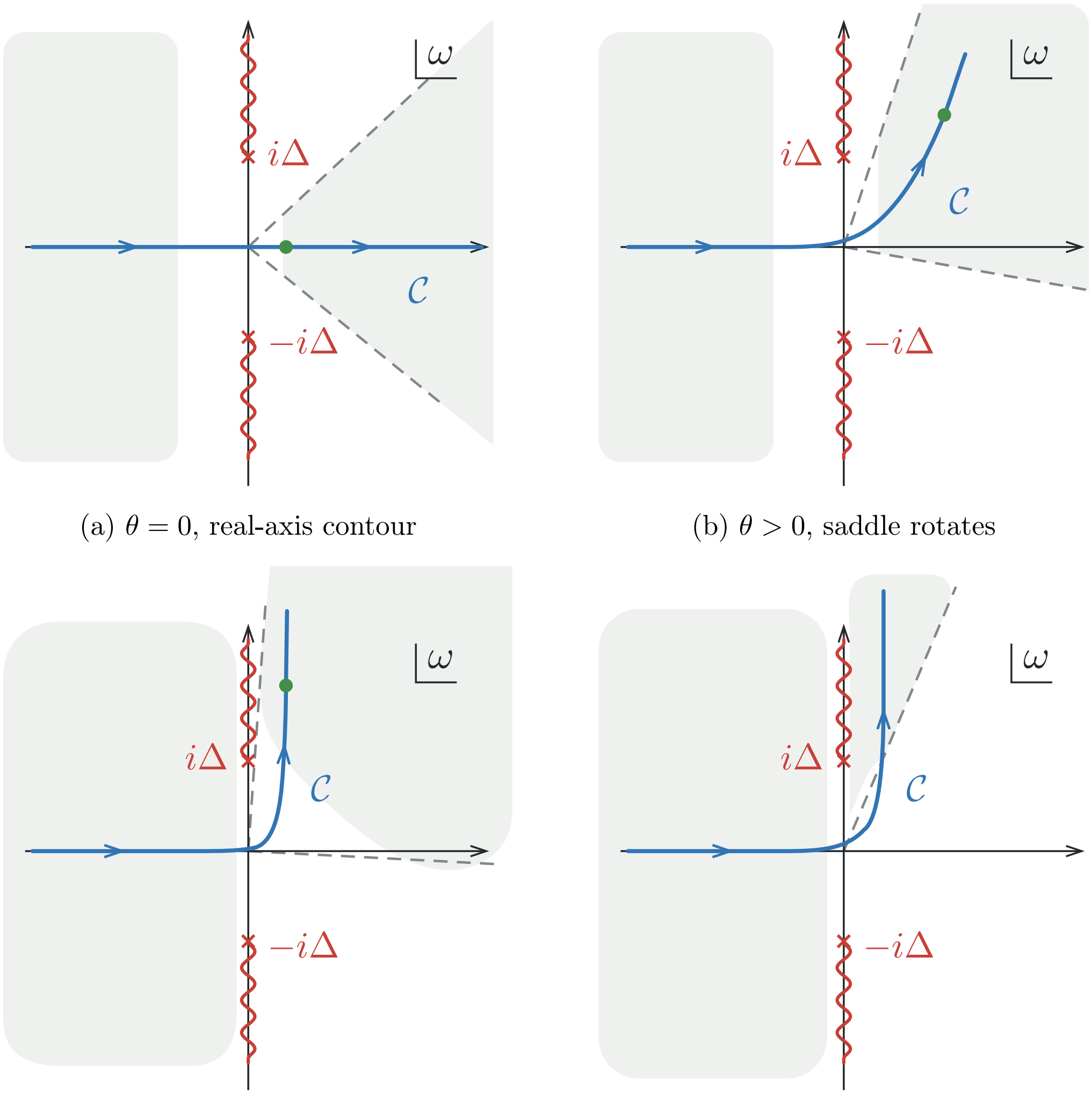
\begin{figure}[htbp]
  \centering
  \definecolor{WInk}{HTML}{26292C}
  \definecolor{WShade}{HTML}{EFF1EF}
  \definecolor{WRay}{HTML}{81878A}
  \definecolor{WRed}{HTML}{C83F37}
  \definecolor{WBlue}{HTML}{3275B5}
  \definecolor{WGreen}{HTML}{438E4A}
  \def\WBranchY{.86}
  \def\WCutEnd{2.02}

  \newcommand{\WStandardShade}{\fill[WShade,rounded corners=6pt] (-2.34,-2.05) rectangle (-.67,2.05);
    \begin{scope}
      \clip[rounded corners=6pt] (.33,-2.32) rectangle (2.34,2.05);
      \fill[WShade] (0,0) -- (\WLowerRay:4.4)
        arc[start angle=\WLowerRay,end angle=\WUpperRay,radius=4.4] -- cycle;
    \end{scope}}

  \newcommand{\WLowerCutShade}{\fill[WShade] (-2.34,1.59)
      .. controls (-2.34,1.92) and (-2.14,2.05) .. (-1.78,2.05)
      -- (-.57,2.05)
      .. controls (-.23,2.05) and (-.11,1.85) .. (-.11,1.53)
      -- (-.11,-1.68)
      .. controls (-.11,-2.00) and (-.27,-2.19) .. (-.65,-2.19)
      -- (-1.80,-2.19)
      .. controls (-2.15,-2.19) and (-2.34,-1.96) .. (-2.34,-1.65)
      -- cycle;
    \fill[WShade] (.13,-1.36)
      .. controls (.17,-.99) and (.53,-.64) .. (.95,-.28)
      .. controls (1.34,.06) and (1.75,.23) .. (2.04,.17)
      .. controls (2.31,.12) and (2.52,-.06) .. (2.52,-.39)
      -- (2.52,-2.72) -- (.21,-2.72)
      .. controls (.18,-2.43) and (.16,-2.19) .. (.14,-2.00)
      .. controls (.11,-1.78) and (.10,-1.55) .. (.13,-1.36)
      -- cycle;
  }

  \newcommand{\WNarrowShade}{\fill[WShade,rounded corners=11pt] (-2.34,-2.31) rectangle (-.16,2.17);
    \fill[WShade] (.055,-.34)
      .. controls (.19,-.64) and (.24,-.84) .. (.37,-.87)
      -- (.99,-2.32)
      .. controls (1.07,-2.53) and (.98,-2.64) .. (.81,-2.64)
      -- (.31,-2.64)
      .. controls (.14,-2.64) and (.048,-2.55) .. (.048,-2.36)
      .. controls (.063,-1.78) and (.06,-.97) .. (.055,-.34)
      -- cycle;
  }

  \newcommand{\WDrawRays}{\draw[ray] (0,0) -- (\WUpperRay:2.43);
    \draw[ray] (0,0) -- (\WLowerRay:2.43);
  }

  \newcommand{\WPanel}[4]{\begin{tikzpicture}[
      x=1cm,y=1cm,
      axis/.style={WInk,line width=.52pt,
        -{Straight Barb[length=1.5mm,width=1.0mm]}},
      ray/.style={WRay,line width=.68pt,dash pattern=on 3.8pt off 2.5pt},
      cut/.style={WRed,line width=.90pt,line cap=round,decorate,
        decoration={snake,amplitude=.63mm,segment length=3.1mm,post length=.25mm}},
      contour/.style={WBlue,line width=1.10pt,line cap=round,line join=round},
      flow/.style 2 args={postaction={decorate},
        decoration={markings,
          mark=at position ##1 with
            {\arrow{Straight Barb[length=1.7mm,width=1.15mm,line width=.70pt]}},
          mark=at position ##2 with
            {\arrow{Straight Barb[length=1.7mm,width=1.15mm,line width=.70pt]}}
        }},
      cut label/.style={font=\small,text=WRed,inner sep=1.3pt},
      contour label/.style={font=\small,text=WBlue,inner sep=1.3pt},
      every node/.style={inner sep=1.3pt}
    ]
      \def\WLowerRay{#1}
      \def\WUpperRay{#2}
      \path[use as bounding box] (-2.52,-2.33) rectangle (2.52,2.72);
      \begin{scope}[yscale=-1]
        #3
      \end{scope}
      \draw[axis] (-2.13,0) -- (2.30,0);
      \draw[axis] (0,-2.28) -- (0,2.17);

      \draw[cut] (0,\WBranchY) -- (0,\WCutEnd);
      \draw[cut] (0,-\WBranchY) -- (0,-\WCutEnd);
      \foreach \tip in {-\WBranchY,\WBranchY}{
        \draw[WRed,line width=.78pt]
          (-.058,{\tip-.058}) -- (.058,{\tip+.058})
          (-.058,{\tip+.058}) -- (.058,{\tip-.058});
      }
      \node[cut label,anchor=west] at (.13,-.91) {$-i\Delta$};

      \draw[WInk,line width=.51pt] (1.60,1.98) -- (1.60,1.61)
        -- (1.99,1.61);
      \node[text=WInk] at (1.84,1.83) {$\omega$};
      \begin{scope}[yscale=-1]
        #4
      \end{scope}
    \end{tikzpicture}}

  \begin{subfigure}[t]{.43\linewidth}
    \centering
    \resizebox{\linewidth}{!}{\WPanel{-43}{39}{\WStandardShade\WDrawRays}{\node[cut label,anchor=west] at (.13,-.90) {$i\Delta$};
        \draw[contour,flow={.24}{.76}] (-2.06,0) -- (2.23,0);
        \fill[WGreen] (.36,0) circle[radius=1.85pt];
        \node[contour label] at (1.63,.41) {$\mathcal C$};
      }}
    \caption{$\theta=0$, real-axis contour}
    \label{fig:w-contour-real}
  \end{subfigure}\hspace{.055\linewidth}\begin{subfigure}[t]{.43\linewidth}
    \centering
    \resizebox{\linewidth}{!}{\WPanel{-72}{10}{\WStandardShade\WDrawRays}{\node[cut label,anchor=east] at (-.14,-.90) {$i\Delta$};
        \draw[contour,flow={.20}{.76}] (-2.06,0) -- (-.56,0)
          .. controls (-.20,0) and (.07,-.03) .. (.30,-.22)
          .. controls (.58,-.45) and (.79,-.84) .. (.96,-1.26)
          .. controls (1.02,-1.41) and (1.08,-1.62) .. (1.16,-1.84);
        \fill[WGreen] (.96,-1.26) circle[radius=1.85pt];
        \node[contour label] at (1.11,-.44) {$\mathcal C$};
      }}
    \caption{$\theta>0$, saddle rotates}
    \label{fig:w-contour-bent}
  \end{subfigure}
  \par\medskip
  \begin{subfigure}[t]{.43\linewidth}
    \centering
    \resizebox{\linewidth}{!}{\WPanel{-86}{3}{\WLowerCutShade\WDrawRays}{\node[cut label,anchor=east] at (-.14,-.90) {$i\Delta$};
        \node[contour label] at (0.7,-.6) {$\mathcal C$};
        \draw[contour,flow={.20}{.72}] (-2.06,0) -- (-.48,0)
          .. controls (-.28,0) and (-.08,0) .. (.07,-.035)
          .. controls (.26,-.095) and (.31,-.43) .. (.33,-.75)
          .. controls (.35,-1.05) and (.36,-1.34) .. (.36,-1.58)
          -- (.37,-2.29);
        \fill[WGreen] (.36,-1.58) circle[radius=1.85pt];
      }}
    \caption{$\theta\lesssim\frac{\pi}{2}$, saddle is near branch cut}
    \label{fig:w-contour-lower-cut}
  \end{subfigure}\hspace{.055\linewidth}\begin{subfigure}[t]{.43\linewidth}
    \centering
    \resizebox{\linewidth}{!}{\WPanel{-67}{0}{\WNarrowShade
        \draw[ray] (0,0) -- (\WLowerRay:2.74);
      }{\node[cut label,anchor=east] at (-.14,-.90) {$i\Delta$};
        \node[contour label] at (0.7,-.6) {$\mathcal C$};
        \draw[contour,flow={.22}{.76}] (-2.06,0) -- (-.56,0)
          .. controls (-.25,0) and (.02,-.015) .. (.19,-.2)
          .. controls (.33,-.30) and (.38,-.78) .. (.38,-1.39)
          -- (.38,-2.48);
      }}
    \caption{$\theta>\frac{\pi}{2}$, saddle has already vanished}
    \label{fig:w-contour-narrow-sector}
  \end{subfigure}
  \caption{Contour deformation in the complex $\omega$-plane as $u$ rotates, and convergent regions are filled in gray. }
  \label{fig:w-contour-stages}
\end{figure}
\endgroup

Let's consider a saddle analysis of this integral. The saddle point scales as the inverse power of $u$, $w \sim 1/u$, and therefore it rotates counterclockwise with a phase $e^{i \theta}$. However, beyond $\theta = \pi/2$, when $u$ crosses the negative imaginary axis, the saddle point completely disappears. Since we are working with the principal branch logarithm, it is not accurate to say that the saddle point has moved to the next sheet since there is no next sheet. Furthermore, we find that this conclusion is unchanged by the addition of the transseries improvement of the Stirling approximation when Re$[\Delta + i w] <0$. More seriously, however, the integration contour along the imaginary axis on the right loses exponential damping at $\theta = \pi$ and exits the convergent region beyond it. 

This problem is resolved by appealing to a property of the exact $\Gamma$ function. Consider the integral at $\theta = {\pi /2} - \epsilon$ for some small $\epsilon$. The integration contour can be deformed to hug the positive imaginary axis starting at $w = i \Delta$ towards $i\infty$. Since the $\Gamma$ function is a meromorphic function with simple poles at $w = i\Delta + i n$ for $n \in \mathbb{Z}_+$, we are free to multiply the integrand by $e^{-2 \pi m (w - i \Delta)}$ for any $m \in \mathbb{Z}$ without modifying the residues of the integral. Suppose we multiply by $e^{-2 \pi (w - i\Delta)}$. This can be used to relate the integral for different signs of $u$. After continuation to $-2\pi < \mathrm{Re}[u] < 0$, we find
\begin{align}
     G(u) = e^{2 \pi i \Delta }\int_{-\infty}^\infty  \! \dd w  e^{{ w}\left( -\pi - u \right) }  {\Gamma\left[ \Delta \pm i w \right] } = e^{2 \pi i \Delta } G(-u). \label{eq:gammamethod}
\end{align}
This says that the two point function in the ranges $u \in [0,2\pi]$ and $u \in [-2\pi,0]$ differ by an over all phase factor $e^{2\pi i \Delta}$. Hence, the entire problem reflects about the imaginary axis; the saddle of the new integral is in the second $w$ plane quadrant and mirrors its previous behavior. This means the new integral will have a saddle immediately to the left of the cut. See figure \ref{fig:w-contour-sheet-relation}.

\begingroup
\definecolor{RelationInk}{HTML}{26292C}
\definecolor{RelationShade}{HTML}{EFF1EF}
\definecolor{RelationGuide}{HTML}{81878A}
\definecolor{RelationRed}{HTML}{C83F37}
\definecolor{RelationBlue}{HTML}{3275B5}
\definecolor{RelationGreen}{HTML}{438E4A}
\def\RelationTipY{.86}
\def\RelationCutEnd{2.02}
\def\RelationLegX{.31}

\newcommand{\RelationSectors}{\fill[RelationShade] (-2.34,1.59)
    .. controls (-2.34,1.92) and (-2.14,2.05) .. (-1.78,2.05)
    -- (-.57,2.05)
    .. controls (-.23,2.05) and (-.11,1.85) .. (-.11,1.53)
    -- (-.11,-1.68)
    .. controls (-.11,-2.00) and (-.27,-2.19) .. (-.65,-2.19)
    -- (-1.80,-2.19)
    .. controls (-2.15,-2.19) and (-2.34,-1.96) .. (-2.34,-1.65)
    -- cycle;
  \fill[RelationShade] (.13,-1.36)
    .. controls (.17,-.99) and (.53,-.64) .. (.95,-.28)
    .. controls (1.34,.06) and (1.75,.23) .. (2.04,.17)
    .. controls (2.31,.12) and (2.57,-.06) .. (2.57,-.39)
    -- (2.57,-2.56) -- (.20,-2.56)
    .. controls (.18,-2.36) and (.16,-2.15) .. (.14,-2.00)
    .. controls (.11,-1.78) and (.10,-1.55) .. (.13,-1.36)
    -- cycle;
  \draw[guide] (0,0) -- (3:2.43);
  \draw[guide] (0,0) -- (-86:2.43);
}

\newcommand{\WRelationPanel}[3]{\begin{tikzpicture}[
    x=1cm,y=1cm,
    axis/.style={RelationInk,line width=.52pt,
      -{Straight Barb[length=1.5mm,width=1.0mm]}},
    guide/.style={RelationGuide,line width=.68pt,
      dash pattern=on 3.8pt off 2.5pt},
    cut/.style={RelationRed,line width=.90pt,line cap=round,decorate,
      decoration={snake,amplitude=.63mm,segment length=3.1mm,post length=.25mm}},
    cut label/.style={RelationRed,font=\small,inner sep=1.3pt},
    contour/.style={RelationBlue,line width=1.10pt,line cap=round,
      line join=round,postaction={decorate},
      decoration={markings,
        mark=at position .24 with
          {\arrow{Straight Barb[length=1.7mm,width=1.15mm,line width=.70pt]}},
        mark=at position .76 with
          {\arrow{Straight Barb[length=1.7mm,width=1.15mm,line width=.70pt]}}
      }},
    every node/.style={inner sep=1.3pt}
  ]
    \path[use as bounding box] (-2.57,-2.56) rectangle (2.57,2.56);
    \begin{scope}[xscale=#2,yscale=-1]
      \RelationSectors
    \end{scope}
    \draw[axis] (-2.13,0) -- (2.30,0);
    \draw[axis] (0,-2.28) -- (0,2.17);
    \draw[cut] (0,\RelationTipY) -- (0,2.25);
    \draw[cut] (0,-\RelationTipY) -- (0,-\RelationCutEnd);
    \foreach \tip in {-\RelationTipY,\RelationTipY}{
      \draw[RelationRed,line width=.78pt]
        (-.058,{\tip-.058}) -- (.058,{\tip+.058})
        (-.058,{\tip+.058}) -- (.058,{\tip-.058});
    }

    \begin{scope}[yscale=-1]
    \draw[contour] (-\RelationLegX,-2.19) -- (-\RelationLegX,-1.14)
      .. controls (-\RelationLegX,-.86) and (-.18,-.64) .. (0,-.64)
      .. controls (.18,-.64) and (\RelationLegX,-.86) .. (\RelationLegX,-1.14)
      -- (\RelationLegX,-2.19);
    \fill[RelationGreen] ({#2*\RelationLegX},-1.74) circle[radius=1.85pt];
    \end{scope}

    \node[cut label,anchor=west] at (.16,-.91) {$-i\Delta$};
    #3
    \draw[RelationInk,line width=.51pt] (1.60,1.98) -- (1.60,1.61)
      -- (1.99,1.61);
    \node[text=RelationInk] at (1.84,1.83) {$\omega$};
    \node[text=RelationInk] at (1.75,1.19) {$m=#1$};
  \end{tikzpicture}}

\begin{figure}[htbp]
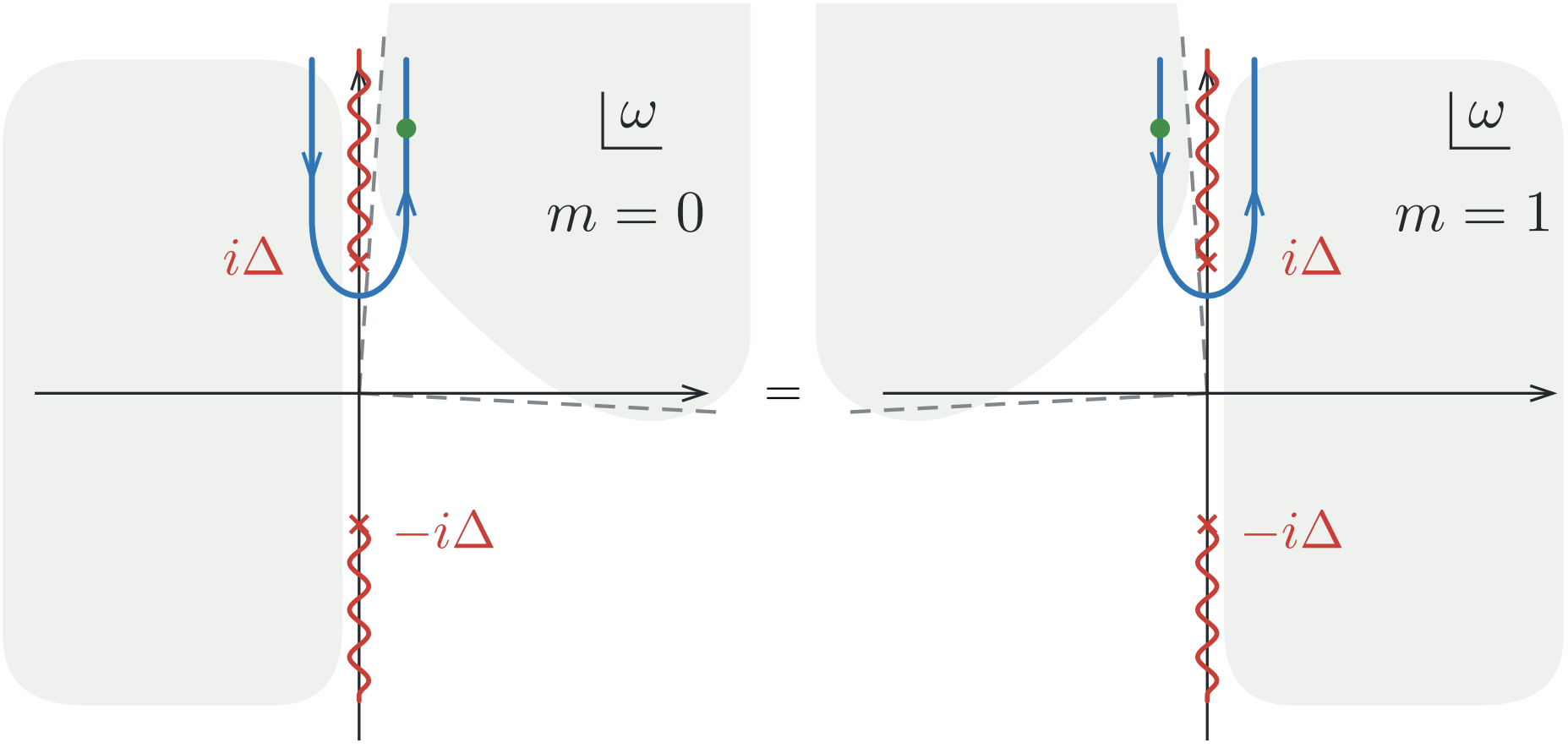

  \centering
  \begin{subfigure}[t]{.405\linewidth}
    \centering
    \(\vcenter{\hbox{\resizebox{\linewidth}{!}{\WRelationPanel{0}{1}{\node[cut label,anchor=east] at (-.43,.90) {$i\Delta$};
      }}}}\)\par
    \caption{Saddle on the outgoing leg}
    \label{fig:w-contour-sheet-zero}
  \end{subfigure}\(\;=\;\)\begin{subfigure}[t]{.405\linewidth}
    \centering
    \(\vcenter{\hbox{\resizebox{\linewidth}{!}{\WRelationPanel{1}{-1}{\node[cut label,anchor=west] at (.43,.90) {$i\Delta$};
      }}}}\)\par
    \caption{Saddle on the incoming leg}
    \label{fig:w-contour-sheet-one}
  \end{subfigure}
  \caption{Shuffle from $m=0$ to $m=1$, transporting the saddle to the other side of the cut. In a branched description, the new saddle can be viewed as coming from the next sheet.}
  \label{fig:w-contour-sheet-relation}
  \label{eq:w-contour-sheet-relation}\end{figure}
\endgroup

This procedure can be justified within the semi-classical limit $\Delta \gg 1$ without appeal to the $\Gamma$ pole argument.  We will see that the analogue of the multiplying by $e^{-2\pi (w - i \Delta)}$ is a relabeling, or a shuffling, of the Stokes saddles in the Stirling approximation. Consider again the integral hugging the imaginary axis. Since the two halves of the contour are in different  Stokes sectors of the $\Gamma$ integral, the two vertical segments on either side of the imaginary axis pick up different non-perturbative contributions
\begin{align}
    \sum_{n_- \le  0}\int_{i \Delta}^{i \infty}  \!  \! \! \!\ \!\!\dd w  \left[  -e^{I[u,w + 0^-] + 2 \pi i n_-(\Delta + i w)} \right] +  \sum_{n_+ \ge  0}\int_{i \Delta}^{i \infty}  \!  \! \! \!\ \!\!\dd w  \left[   e^{I[u,w + 0^+] + 2 \pi i n_+(\Delta + i w)}  \right]
\end{align}
where $e^{I}$ is the original integrand with the $\Gamma$ approximated by Stirling and so
\begin{align}
    I[u,w] \equiv w(\pi - u) + (\Delta-1/2 \pm i w)\ln(\Delta \pm i w) - (\Delta \pm i w).
\end{align}
where the different signs are summed over. The two sums over $n$ represent the infinite saddles that switch on when $\Delta + i w$ crosses a Stokes line in the $\Gamma$ integral representation. The two different Stokes sectors have different signs of the $2\pi i n (\Delta + i w)$ in the exponent. To make contact with the $\Gamma$ method, consider factoring out the expected phase
\begin{gather}
   e^{2 \pi i \Delta } \int_{i \Delta}^{i \infty} \!  \! \! \!\ \!\!\dd w \  e^{-2 \pi w}\left[   \sum_{n_- \le  0}    \left[  -e^{I[u,w + 0^-] + 2 \pi i (n_--1)(\Delta + i w)} \right] + \sum_{n_+ \ge  0}    \left[   e^{I[u,w + 0^+] + 2 \pi i (n_+ - 1)(\Delta + i w)}  \right] \right]. 
\end{gather}
The extra $-2\pi w$ will combine with $I[u,w]$ and produce the term $w(-\pi - u)$ we found in \eqref{eq:gammamethod}. However, the remaining sums do not individually resum to  $\Gamma$'s  because they are off by one Stokes saddle; the first is missing one saddle while the second has a surplus. The resolution is to move the extra saddle from to the other. To see this explicitly, we can separate the extra saddle from the $n_+$ sum to get
\begin{align}
    \sum_{n_+ \ge  0}    \left[   e^{I[u,w + 0^+]  + 2 \pi i (n_+ - 1)(\Delta + i w)}  \right] &= \sum_{\tilde{n}_+ \ge  0}    \left[   e^{I[u,w + 0^+] + 2 \pi i \tilde{n}_+(\Delta + i w)}  \right]  -  e^{I[u,w + 0^-]}
\end{align}
where we used the identity
\begin{align}
    I[w + 0^+] = I[w + 0^-] + 2\pi i \Delta - 2\pi w - i \pi
\end{align}
that follows from using the principal branch logarithm in the Stirling approximation. The $\tilde{n}_+$ sum now has the right Stokes sum. We reach the same conclusion when combining the extra Stokes saddle with the $n_-$ sum
\begin{align}
     \sum_{n_- \le  0}    \left[  -e^{I[u,w + 0^-] + 2 \pi i (n_--1)(\Delta + i w)} \right]  -  e^{I[u,w + 0^-] } =  \sum_{\tilde{n}_- \le  0}    \left[  -e^{I[u,w + 0^-] + 2 \pi i \tilde{n}_-(\Delta + i w)} \right].
\end{align}
This shows that the two terms combine in the right way to reproduce \eqref{eq:gammamethod}. The upshot is that mutiplying the integrand by $e^{-2\pi (w - i \Delta)}$ is realized in the Stirling limit by \emph{shuffling} the Stokes saddles between the integrals on the sides of the imaginary axis. We will make use of this shuffling method for the backreacted correlator in the next subsection.

\subsection{Backreaction at finite $G_N$}\label{sec:2.2}

In the rescaled variables of this section, the probe limit analysis assumed the saddle point hierarchy $s_+^* \sim \beta^{-1} \gg s_-^* \sim \beta \Delta/u$. Therefore, it breaks down when $u \sim \beta^2\Delta \ll \beta$. This is the regime we analyze now. We will compare the limit $u \to 0^+$ to $u \to 0^-$ that is obtained by clockwise rotation of $u$. We are not only interested in the value of the integral, but also in representing it in terms of non-perturbative contributions of analytically continued and  backreacted semi-classical saddles.

\begin{figure}[htbp]
  \centering
  \definecolor{PlaneInk}{HTML}{202020}
  \definecolor{SectorGray}{HTML}{F2F4F5}
  \definecolor{CutRed}{HTML}{C83F37}
  \definecolor{ContourBlue}{HTML}{3275B5}

  \def\AxisEnd{2.75}
  \def\PlotHeight{2.43}
  \def\CutX{1.16}
  \def\CutY{.95}
  \def\BankOffset{.25}
  \def\TailEnd{2.39}
  \def\ToothHeight{.07}
  \pgfmathsetmacro{\ToothPitch}{(\PlotHeight-\CutY)/6}
  \pgfmathsetmacro{\InnerBank}{\CutX-\BankOffset}
  \pgfmathsetmacro{\OuterBank}{\CutX+\BankOffset}
  \pgfmathsetmacro{\LabelX}{\OuterBank+.15}

  \newcommand{\DrawZigzagCut}[2]{\draw[cut] ({#1},{#2*\CutY})
      foreach \tooth in {0,...,5}{
        -- ({#1+\ToothHeight},{#2*(\CutY+(\tooth+.25)*\ToothPitch)})
        -- ({#1-\ToothHeight},{#2*(\CutY+(\tooth+.75)*\ToothPitch)})
        -- ({#1},{#2*(\CutY+(\tooth+1)*\ToothPitch)})
      };
    \draw[CutRed,line width=.75pt,line cap=round]
      ({#1-.055},{#2*\CutY-.055}) -- ({#1+.055},{#2*\CutY+.055})
      ({#1-.055},{#2*\CutY+.055}) -- ({#1+.055},{#2*\CutY-.055});
  }

  \newcommand{\ContourPlane}{\foreach \vsign in {-1,1}{
      \fill[SectorGray] (0,0) --
        (-\PlotHeight,{\vsign*\PlotHeight}) --
        (\PlotHeight,{\vsign*\PlotHeight}) -- cycle;
      \foreach \hsign in {-1,1}{
        \draw[sector edge] (0,0) --
          ({\hsign*\PlotHeight},{\vsign*\PlotHeight});
      }
    }
    \draw[axis] (-\AxisEnd,0) -- (\AxisEnd,0);
    \draw[axis] (0,-\PlotHeight) -- (0,2.57);
    \node[axis label,anchor=north east] at (2.76,-.055) {$\Re s_1$};
    \node[axis label,anchor=south west] at (.035,2.50) {$\Im s_1$};

    \foreach \hsign in {-1,1}{
      \DrawZigzagCut{\hsign*\CutX}{1}
      \DrawZigzagCut{\hsign*\CutX}{-1}
    }
    \node[cut label,anchor=east] at (-\LabelX,\CutY) {$i\Delta-s_2$};
    \node[cut label,anchor=west] at (\LabelX,\CutY) {$i\Delta+s_2$};
    \node[cut label,anchor=east] at (-\LabelX,-\CutY) {$-i\Delta-s_2$};
    \node[cut label,anchor=west] at (\LabelX,-\CutY) {$-i\Delta+s_2$};
  }

  \newcommand{\SOnePanel}[1]{\begin{tikzpicture}[
      x=1cm,y=1cm,
      axis/.style={PlaneInk,line width=.43pt,
        -{Straight Barb[length=1.35mm,width=.9mm]}},
      sector edge/.style={black,line width=.78pt,line cap=round,
        dash pattern=on 4.2pt off 2.65pt},
      cut/.style={CutRed,line width=.68pt,line cap=round,line join=round},
      contour/.style={ContourBlue,line width=.90pt,line cap=round,line join=round},
      flow/.style={postaction={decorate},decoration={markings,
        mark=at position ##1 with {
          \arrow{Straight Barb[length=1.55mm,width=1.05mm,line width=.68pt]}
        }}},
      axis label/.style={font=\scriptsize,text=PlaneInk,inner sep=1.2pt},
      cut label/.style={font=\scriptsize,text=CutRed,inner sep=1.5pt}
    ]
      \path[use as bounding box] (-2.85,-2.83) rectangle (2.85,2.83);
      \ContourPlane
      #1\end{tikzpicture}}

  \(s_2>0\)\par\smallskip
  \begin{subfigure}[t]{.42\linewidth}
    \centering
    \(\vcenter{\hbox{\resizebox{\linewidth}{!}{\SOnePanel{\draw[contour,flow=.52] (-\OuterBank,-\TailEnd) -- (-\OuterBank,-\CutY);
        \draw[contour] (-\OuterBank,-\CutY)
          .. controls (-\OuterBank,-.59) and (-1.14,-.44) .. (-.80,-.32)
          .. controls (-.48,-.207) and (-.26,-.105) .. (0,0)
          .. controls (.26,.105) and (.48,.207) .. (.80,.32)
          .. controls (1.14,.44) and (\OuterBank,.59) .. (\OuterBank,\CutY);
        \draw[contour,flow=.48] (\OuterBank,\CutY) -- (\OuterBank,\TailEnd);
      }}}}\)\par
    \caption{Original contour for $u<0$}
    \label{fig:s1-contour-original}
  \end{subfigure}\(\;=\;\)\begin{subfigure}[t]{.42\linewidth}
    \centering
    \(\vcenter{\hbox{\resizebox{\linewidth}{!}{\SOnePanel{\draw[contour,flow=.34] (0,-\TailEnd) -- (0,0);
        \draw[contour,flow=.66] (0,0) -- (0,\TailEnd);
        \node[font=\small,anchor=west,text=ContourBlue,inner sep=1.2pt] at (.12,.54) {$C$};

        \draw[contour,flow=.50] (\InnerBank,\TailEnd) -- (\InnerBank,\CutY);
        \draw[contour] (\InnerBank,\CutY)
          arc[start angle=180,end angle=360,radius=\BankOffset];
        \draw[contour,flow=.50] (\OuterBank,\CutY) -- (\OuterBank,\TailEnd);

        \draw[contour,flow=.50] (-\OuterBank,-\TailEnd) -- (-\OuterBank,-\CutY);
        \draw[contour] (-\OuterBank,-\CutY)
          arc[start angle=180,end angle=0,radius=\BankOffset];
        \draw[contour,flow=.50] (-\InnerBank,-\CutY) -- (-\InnerBank,-\TailEnd);

        \node[cut label] at (\CutX,.48) {$1$};
        \node[cut label] at (-\CutX,.48) {$2$};
        \node[cut label] at (-\CutX,-.48) {$3$};
        \node[cut label] at (\CutX,-.48) {$4$};
      }}}}\)\par
    \caption{Deformed contours}
    \label{fig:s1-contour-deformed}
  \end{subfigure}
  \caption{Contour deformation in the complex \(s_1\)-plane.}
  \label{fig:s1-integral-contour}
\end{figure}
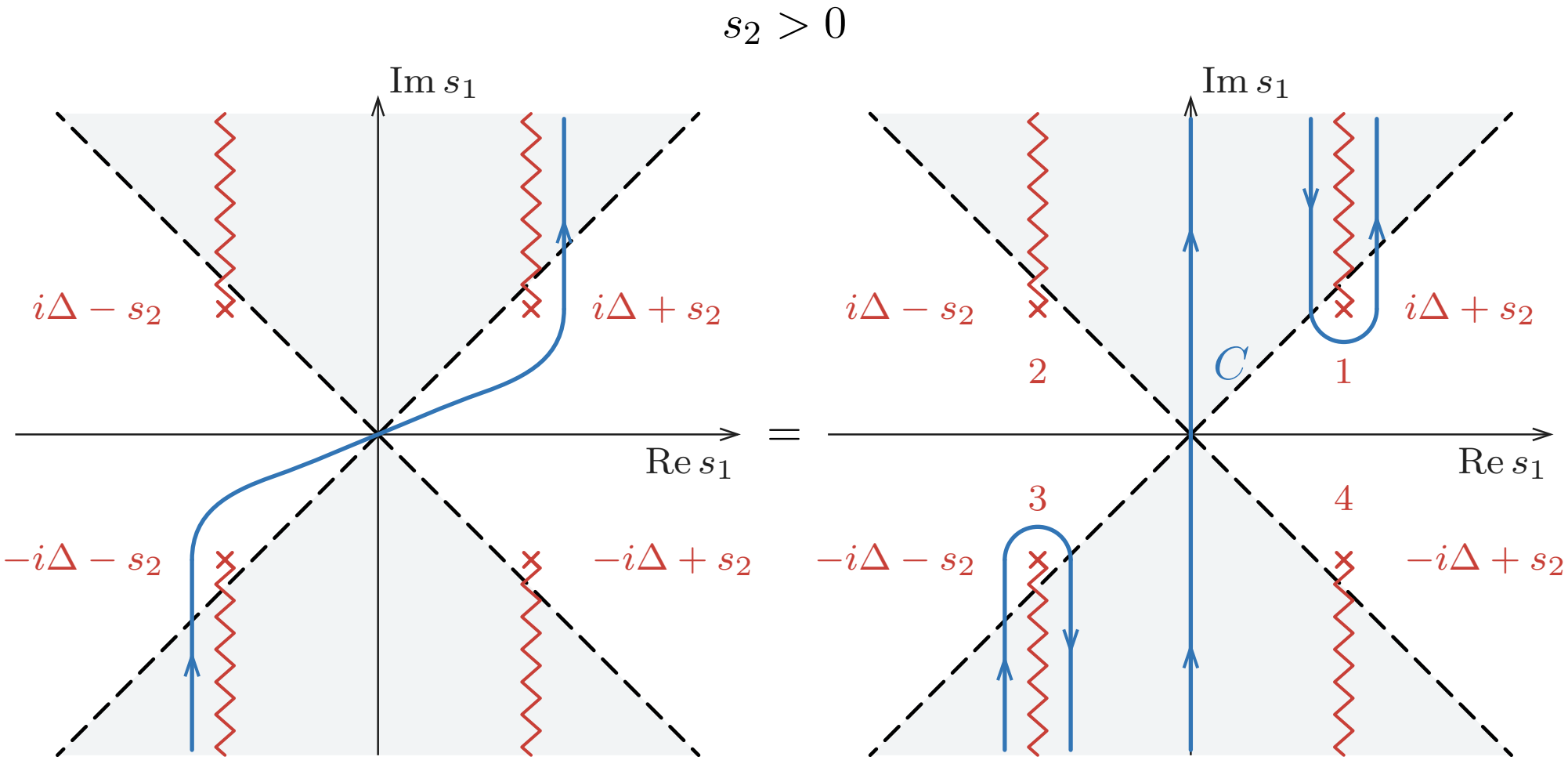

We parameterize this continuation by $u=\epsilon e^{-i\theta}$, with $\epsilon>0$ and $0\le\theta\le\pi$. We will work in the regime $\epsilon \ll \beta^2 \ll \beta \ll \Delta^{-2} \ll 1$. The final ray is $u=-\epsilon-i0$, where $v\equiv\beta-u=\beta+\epsilon$. We first discuss the deformation of the integration contour as we continue $u$. For the reader's convenience, we reproduce the exact two point function here:
\begin{align}
    G(u)  = \! \! \int_{-\infty}^\infty  \! \! \!  \dd s_1 \dd s_2 s_1 s_2  e^{2 \pi s_1 + 2 \pi s_2-{s_1^2 \over 2} u - {s_2^2 \over 2}  (\beta - u)}  {\Gamma\left[ \Delta \pm i s_1 \pm is_2 \right] } \label{eq:reexactcorrelator}
\end{align}
As we rotate the Euclidean time clockwise around the origin to $u=-\epsilon-i0$, the convergent wedge of the $s_1$ integral  makes an counterclockwise $\frac{\pi}{2}$-rotation, dragging the integration contour towards the imaginary axis. The deformed integration contour extends from the bottom left to the top right. We also have the option of breaking the contour into three segments. See figure \ref{fig:s1-integral-contour}.

Let's focus on the $s_1$-integral at fixed $s_2>0$. In the semi-classical limit where $\beta, u \ll 1$ where large values of $s_1$ dominate, we use the Stirling approximation of the $\Gamma$ function to get the exponent
\begin{align}
    S=2\pi s_1-&\frac{u}{2}s_1^2+\left[(\Delta_\pm\pm is_1)-\half\right]\ln(\Delta_\pm\pm is_1)-4\Delta\notag\\
    &+2\pi ni(\Delta_-+is_1)+2\pi mi(\Delta_++is_1)\notag\\
    &+2\pi pi(\Delta_--is_1)+2\pi qi(\Delta_+-is_1)
\end{align}
where  $\Delta_\pm\equiv\Delta\pm is_2$ and $n,m,p,q$ are integers denoting the various $\Gamma$ Stokes sectors. The $\pm$ in $S$ are being sum over.  The saddle points at large $\Delta$ are determined by
\begin{align}
    S'=-u s_1+2\pi\left[1-n-m+p+q\right]+i\ln({{\Delta_\pm+is_1}}) - i \ln ({\Delta_\pm-is_1})=0. \label{eq:exactsaddle}
\end{align}
Let's analyze the behavior of the saddles under analytic continuation of $u$ in the regime where $\epsilon \ll 1$ where we expect $|s_1^*| \gg 1$. Since the log's appearing in \eqref{eq:exactsaddle} are defined using the principal branch, they take different values depending on the path to $|s_1| \to \infty$. In the relevant limits they evaluate to
\begin{align}
    &\sum_{k = \pm} i\ln({{\Delta_k+is_1}}) - i \ln ({\Delta_k-is_1}) \to
     \begin{cases} 
     \mp 2\pi + {4\Delta \over s_1}+...,  \quad s_1 \to \pm \infty, \ \pm (i \infty + s_2^+)  \\
       {4\Delta \over s_1}+...,  \quad s_1 \to  \ \pm (i \infty + s_2^-) 
     \end{cases}
\end{align}
where signs of the limits and the result are correlated.

By $s_2^+$ we mean approaching $s_2$ from above in the real sense, i.e. Re$[s_2]>0$, and from the left otherwise. Then the saddles satisfy
\begin{align}
    0 = -u s_1 +  {2\pi [1 \mp 1 - n - m + p + q  ]} + {4 \Delta \over s_1}.
\end{align}
This equation allows for $s_1^* \sim u^{-1},u^{-1/2}$, depending on which Stokes sectors are activated. Both make an appearance and correspond to very different bulk physics.

We now analyze the saddle as a function of the argument of $u$. In the original physical kinematics where $u \to 0^+$ from the positive real axis, we do not have the $\Gamma$ Stokes phenomenon and the integral is  along the real axis. There is no large negative saddle since the constant term evaluates $4\pi$, forcing positivity. In the opposite direction, however, the constant vanishes and there is a saddle $s_1^* = 2 \sqrt{\Delta}/\sqrt{u}>0$. The $s_2$ integral picks up a single saddle point at $s_2^* \approx 2\pi/\beta$, which is precisely the thermal result. Hence there is minimal backreaction on the $s_2$ boundary. The correlator at these saddle points evaluates to $G(u) \sim u^{-2 \Delta}$ reproducing the expected UV divergence of a conformal operator of dimension $\Delta$. It is interesting that this continues to hold even at finite $C$ in the $u \to 0$ limit{~\cite{Mertens:2017mtv}}.

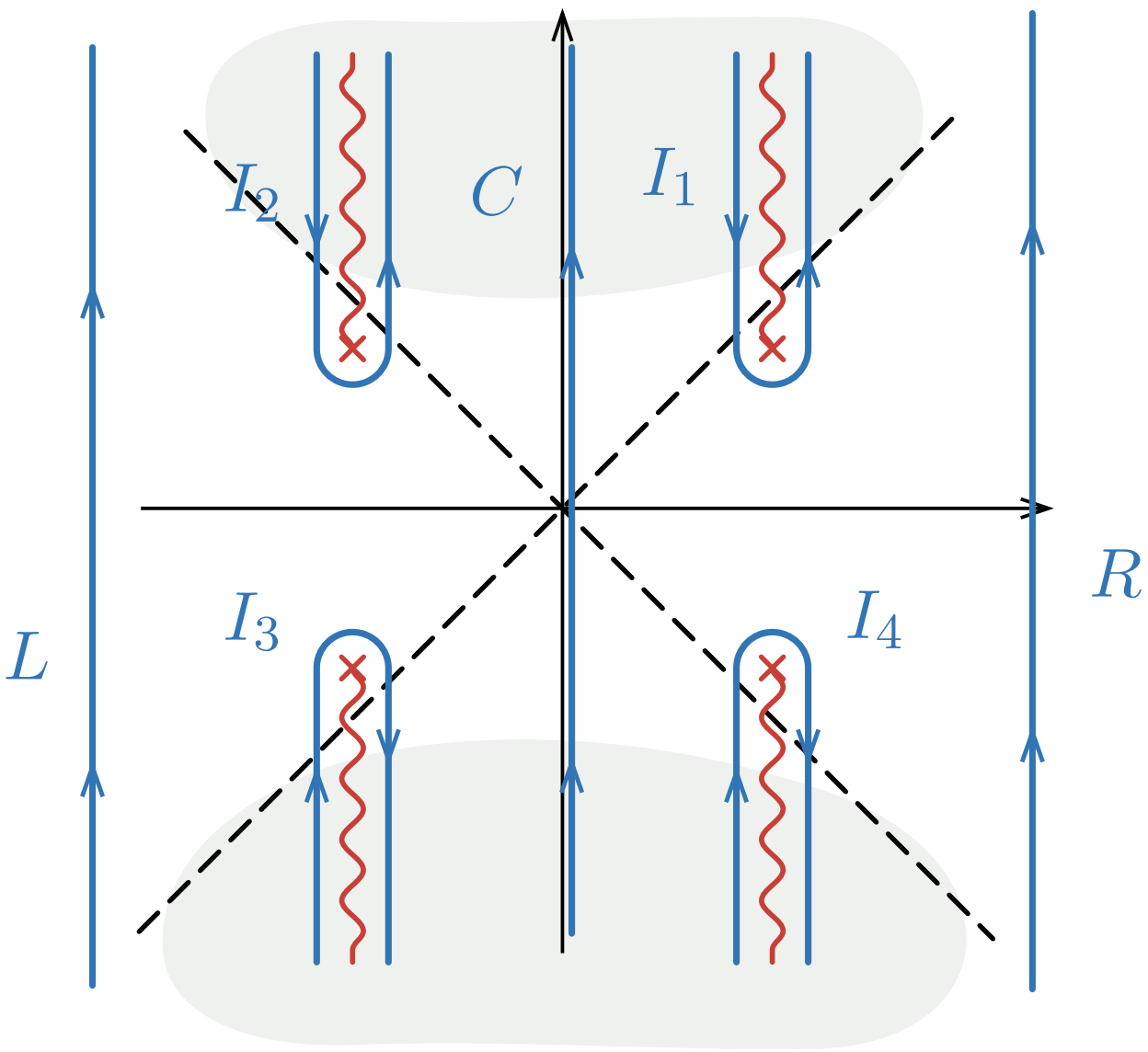
\begin{figure}[htbp]
  \centering
  \definecolor{BanksShade}{HTML}{EFF1EF}
  \definecolor{BanksRed}{HTML}{C83F37}
  \definecolor{BanksBlue}{HTML}{3275B5}

  \resizebox{.55\linewidth}{!}{\begin{tikzpicture}[
      axis/.style={black,line width=.55pt,
        -{Straight Barb[length=1.55mm,width=1.05mm]}},
      diagonal/.style={black,line width=.78pt,line cap=round,
        dash pattern=on 4.2pt off 2.65pt},
      cut/.style={BanksRed,line width=.83pt,line cap=round,decorate,
        decoration={snake,amplitude=.60mm,segment length=3.4mm,
          post length=.2mm}},
      contour/.style={BanksBlue,line width=1.04pt,
        line cap=round,line join=round},
      two arrows/.style 2 args={postaction={decorate},
        decoration={markings,
          mark=at position #1 with
            {\arrow{Straight Barb[length=1.65mm,width=1.15mm,line width=.7pt]}},
          mark=at position #2 with
            {\arrow{Straight Barb[length=1.65mm,width=1.15mm,line width=.7pt]}}
        }},
      contour label/.style={text=BanksBlue,inner sep=1.4pt}
    ]
      \def\BanksCutX{1.17}
      \def\BanksCutY{.89}
      \def\BanksBankOffset{.20}
      \def\BanksLoopEnd{2.53}

      \newcommand{\BanksGrayLobe}{\fill[BanksShade] (-1.99,2.22)
          .. controls (-1.98,2.58) and (-1.55,2.74) .. (-1.04,2.72)
          .. controls (-.31,2.69) and (.53,2.75) .. (1.20,2.74)
          .. controls (1.62,2.75) and (1.98,2.57) .. (2.01,2.21)
          .. controls (2.02,1.83) and (1.70,1.57) .. (1.30,1.43)
          .. controls (.60,1.18) and (-.22,1.10) .. (-.93,1.24)
          .. controls (-1.48,1.37) and (-2.01,1.72) .. (-1.99,2.22)
          -- cycle;
      }
      \BanksGrayLobe
      \begin{scope}[xscale=1.12,yscale=-1.10]
        \BanksGrayLobe
      \end{scope}

      \draw[diagonal] (-2.36,-2.36) -- (2.20,2.20);
      \draw[diagonal] (-2.10,2.10) -- (2.40,-2.40);
      \draw[axis] (-2.35,0) -- (2.74,0);
      \draw[axis] (0,-2.48) -- (0,2.79);

      \newcommand{\DrawBankWrap}[2]{\begin{scope}[shift={(#1,0)},yscale=#2]
          \draw[cut] (0,\BanksCutY) -- (0,\BanksLoopEnd);
          \draw[BanksRed,line width=.78pt,line cap=round]
            (-.062,{\BanksCutY-.062}) -- (.062,{\BanksCutY+.062})
            (-.062,{\BanksCutY+.062}) -- (.062,{\BanksCutY-.062});
          \draw[contour,two arrows={.28}{.72}]
            (-\BanksBankOffset,\BanksLoopEnd) -- (-\BanksBankOffset,\BanksCutY)
            arc[start angle=180,end angle=360,radius=\BanksBankOffset]
            -- (\BanksBankOffset,\BanksLoopEnd);
        \end{scope}}
      \DrawBankWrap{-\BanksCutX}{1}
      \DrawBankWrap{\BanksCutX}{1}
      \DrawBankWrap{-\BanksCutX}{-1}
      \DrawBankWrap{\BanksCutX}{-1}

      \draw[contour,two arrows={.24}{.75}] (-2.62,-2.66) -- (-2.62,2.57);
      \draw[contour,two arrows={.20}{.78}] (.052,-2.37) -- (.052,2.57);
      \draw[contour,two arrows={.27}{.79}] (2.62,-2.68) -- (2.62,2.76);

      \node[contour label,anchor=east] at (-2.80,-.82) {$L$};
      \node[contour label,anchor=east] at (-.16,1.77) {$C$};
      \node[contour label,anchor=west] at (2.88,-.36) {$R$};
      \node[contour label,anchor=east] at (.83,1.85) {$I_1$};
      \node[contour label,anchor=east] at (-1.50,1.76) {$I_2$};
      \node[contour label,anchor=east] at (-1.50,-.63) {$I_3$};
      \node[contour label,anchor=west] at (1.52,-.62) {$I_4$};
    \end{tikzpicture}}
  \caption{Oriented contours \(L,C,R\) and \(I_1,\ldots,I_4\) in the complex
    \(s_1\)-plane.}
  \label{fig:s1-cut-contours}
\end{figure}

Now we discuss what happens as $u$ is rotated clockwise around the origin. The original saddle on the positive real axis rotates counterclockwise at half the speed of $u$ (because of the square root) and it disappears beyond Arg$[u] \approx \pi - s_2\sqrt{\epsilon} /\Delta$ where it hits the vertical line Re$[s_1] = s_2$; a Stokes phenomenon has occurred in the $u$ plane. The saddle equation for the trivial Stokes contribution near the imaginary axis is
\begin{align}
    0 = + \epsilon s_1 +2\pi + {4 \Delta \over s_1}, \label{eq:contsaddle}
\end{align}
where we continued $u\to-\epsilon-i0$. This equation has no solution at large $s_1$ near the imaginary axis. We already saw this behavior in the probe case and, as we did there, we can restore the saddle by implementing a \emph{shuffle}. To do so, we first need to deform the integration contour to hug the vertical cut $s_1 = s_2 + i \Delta$. Define $I_{a}$ as the integration contour that hugs one of the four cuts that start at $z_a(s_1,s_2,\Delta) = 0$, where
\begin{align}
    &z_1 = \Delta + i s_1 - i s_2, \quad z_2 = \Delta + i s_1 + i s_2, \\
    &z_3 = \Delta - i s_1 - i s_2, \quad z_4 = \Delta - i s_1 + i s_2,
\end{align}
where the subscript indicates the quadrant the cut is located in. $I_1,I_2$ are oriented counterclockwise and $I_3,I_4$ are clockwise. Also define ${\cal C}$ as the vertical contour along the imaginary axis between the two pairs of cuts. See figure \ref{fig:s1-cut-contours}.

\begin{figure}[htbp]
  \centering
  \definecolor{BanksShade}{HTML}{EFF1EF}
  \definecolor{BanksRed}{HTML}{C83F37}
  \definecolor{BanksBlue}{HTML}{3275B5}
  \definecolor{MStageGold}{HTML}{BE880E}
  \definecolor{MStageGreen}{HTML}{3D884C}

  \newcommand{\MStageSector}{\fill[BanksShade] (-1.92,2.48)
      -- (1.92,2.48)
      .. controls (2.19,2.48) and (2.23,2.30) .. (2.07,2.10)
      .. controls (1.52,1.44) and (.78,1.11) .. (0,1.11)
      .. controls (-.78,1.11) and (-1.52,1.44) .. (-2.07,2.10)
      .. controls (-2.23,2.30) and (-2.19,2.48) .. (-1.92,2.48)
      -- cycle;
  }

  \newcommand{\MStagePlane}[2]{\begin{tikzpicture}[
      x=.67cm,y=.67cm,
      axis/.style={black,line width=.55pt,
        -{Straight Barb[length=1.5mm,width=1.05mm]}},
      guide/.style={black,line width=.66pt,line cap=round,
        dash pattern=on 4.4pt off 3.0pt},
      cut/.style={BanksRed,line width=.84pt,line cap=round,decorate,
        decoration={snake,amplitude=.48mm,segment length=2.85mm,
          post length=.15mm}},
      branch point/.style={BanksRed,line width=.87pt,line cap=round},
contour/.style={line width=1.13pt,line cap=round,line join=round},
      flow/.style={contour,-{Straight Barb[length=1.65mm,width=1.22mm]}},
      marker label/.style={text=MStageGreen,inner sep=1.5pt,font=\small},
      panel label/.style={inner sep=0pt,font=\small}
    ]
      \path[use as bounding box] (-3.09,-2.81) rectangle (3.09,2.81);
      \begin{scope}
        \clip (0,0) -- (-2.75,2.75) -- (2.75,2.75) -- cycle;
        \MStageSector
      \end{scope}
      \begin{scope}[yscale=-1]
        \clip (0,0) -- (-2.75,2.75) -- (2.75,2.75) -- cycle;
        \MStageSector
      \end{scope}

      \draw[guide] (-2.18,-2.18) -- (2.18,2.18);
      \draw[guide] (-2.18,2.18) -- (2.18,-2.18);
      \draw[axis] (-2.5,0) -- (3.00,0);
      \draw[axis] (0,-2.60) -- (0,2.60);
      \node[panel label,anchor=east] at (2.81,2.60) {$m=#1$};

      \foreach \xx in {-1.16,1.16}{
        \foreach \sign in {-1,1}{
          \pgfmathsetmacro{\cutstart}{\sign*.92}
          \pgfmathsetmacro{\cutend}{\sign*2.38}
          \draw[cut] (\xx,\cutstart) -- (\xx,\cutend);
          \draw[branch point]
            ({\xx-.073},{\cutstart-.073}) -- ({\xx+.073},{\cutstart+.073})
            ({\xx-.073},{\cutstart+.073}) -- ({\xx+.073},{\cutstart-.073});
        }
      }
      #2\end{tikzpicture}}

  \newcommand{\MStageHook}[3]{\begin{scope}[shift={(#1,0)},yscale=#2]
      \draw[contour,#3] (-.195,2.40) -- (-.195,.92)
        arc[start angle=180,end angle=360,radius=.195] -- (.195,2.40);
      \draw[flow,#3] (-.195,1.99) -- (-.195,1.51);
      \draw[flow,#3] (.195,1.25) -- (.195,1.70);
    \end{scope}}
  \newcommand{\MStageUp}[2]{\draw[contour,#2] (#1,-2.40) -- (#1,2.40);
    \draw[flow,#2] (#1,-1.80) -- (#1,-1.33);
    \draw[flow,#2] (#1,1.02) -- (#1,1.49);
  }
  \newcommand{\MStageDot}[2]{\fill[MStageGreen] (#1,#2) circle[radius=1.7pt];
  }
  \newcommand{\MStagePanel}[4]{\begin{subfigure}[t]{.31\linewidth}
      \centering
      \(\vcenter{\hbox{\resizebox{\linewidth}{!}{\MStagePlane{#1}{#4}}}}\)\par
      \caption{#2}\label{#3}
    \end{subfigure}}

  \MStagePanel{0}{Initial contour}{fig:m-contour-start}{\MStageUp{.10}{BanksBlue}
    \MStageHook{1.16}{1}{BanksBlue}
    \MStageHook{-1.16}{-1}{BanksBlue}
    \MStageDot{1.355}{1.95}
    \node[marker label,anchor=west] at (1.75,1.48) {$\frac{1}{\sqrt{u}}$};
  }\hfill\(=\)\hfill\MStagePanel{1}{Shuffled contours with new saddles}{fig:m-contour-equivalent}{\MStageUp{.10}{BanksBlue}
    \MStageHook{1.16}{1}{MStageGold}
    \MStageHook{-1.16}{-1}{BanksBlue}
    \MStageDot{.965}{1.95}
    \node[marker label,anchor=east] at (.84,1.95) {$\frac{1}{\sqrt{u}}$};
    \MStageDot{-.965}{-1.91}
    \node[marker label,anchor=east] at (-.06,-2.00) {$\frac{-1}{\sqrt{u}}$};
    \MStageDot{-1.51}{1.99}
    \node[marker label,anchor=south east] at (-1.50,2.15) {$\frac{2\pi}{u}$};
    \MStageDot{1.51}{-1.99}
    \node[marker label,anchor=west] at (1.66,-2.35) {$-\frac{2\pi}{u}$};
  }\hfill\(\rightsquigarrow\)\hfill\MStagePanel{1}{Deformation to $C$ and \(R\)}{fig:m-contour-right}{\draw[contour,MStageGold] (.04,2.40) -- (.04,-2.40);
    \foreach \yy in {2.22,.62,-.32,-1.83}{
      \draw[flow,MStageGold] (.04,\yy) -- (.04,{\yy-.33});
    }
    \MStageUp{2.50}{MStageGold}
    \MStageHook{1.16}{-1}{MStageGold}
    \node[font=\small,text=MStageGold,anchor=east] at (-.13,1.59) {$C$};
    \node[font=\small,text=MStageGold,anchor=west,inner sep=1.2pt]
      at (2.58,1.59) {$R$};
    \MStageDot{.04}{1.27}
    \node[marker label,anchor=south west] at (.20,1.37) {$\frac{1}{\sqrt{u}}$};
    \MStageDot{.04}{-1.05}
    \node[marker label,anchor=east] at (-.10,-1.40) {$\frac{-1}{\sqrt{u}}$};
    \MStageDot{-2.19}{0}
    \node[marker label,anchor=south east] at (-2.21,.13) {$\frac{2\pi}{u}$};
    \MStageDot{2.50}{0}
    \node[marker label,anchor=south west] at (2.54,.13) {-$\frac{2\pi}{u}$};
  }\par

  \caption{Contour shuffled from \(m=0\) to \(m=1\) and deformed to standard contours. In the third diagram, since the original blue contours do not pick up these saddles, we omit them.}
  \label{fig:m-contour-stages}
\end{figure}
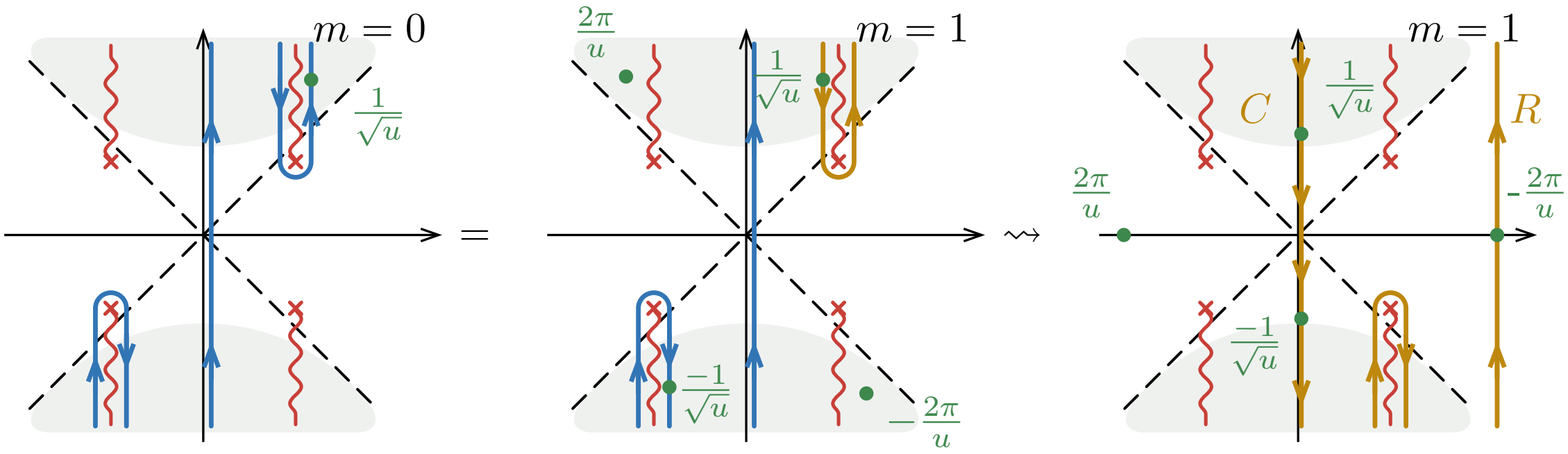

Returning to the missing saddle, consider the contour $I_{1}[g]$  with
\begin{align}
    g[s_1] \equiv s_1 \sinh 2\pi s_1 \, e^{ - u s_1^2/2}\prod_{a=1}^4\Gamma[z_a] \label{eq:g_integrand}
\end{align}
in the exact correlator \eqref{eq:reexactcorrelator}. Implementing a shuffle multiplies the integrand by $W_1 \equiv e^{2\pi i z_1}$ which shifts the saddle equation \eqref{eq:contsaddle} by $-2\pi$ to give $\epsilon s_1 + 4 \Delta/s_1 = 0$, which leads to the saddle $s_1 = \pm i2\sqrt{\Delta/\epsilon}$. As we continue to rotate $u$, the saddle will hit the next cut and disappear, and can be restored with an appropriate shuffle. The upshot is that this saddle contribution  to the two point function goes as $G(u) \sim u^{-2 \Delta}$, and that by implementing the shuffle,  rotating $u \to u e^{-i \theta}$ rotates the correlator by $e^{2i\theta \Delta}$. See figure \ref{fig:m-contour-stages}.

In addition to restoring the original saddle, the shuffled integrand $W_1g$ creates additional saddles that are picked up by a suitable deformation of the integration contour. For large positive $s_1$, the saddle equation is $\epsilon s_1 - 2 \pi = 0$ The leading exponential dependence of the density of states cancels that of the Gamma functions in $g$, while $W_1$ supplies the remaining term $-2\pi s_1$ in the exponent. This generates the second kind of saddle points $s_1^* = 2\pi/\epsilon$ that diverge faster than the original saddle. This saddle is picked up by a vertical contour to the right of all the cuts, which we label as ${\cal R}$. Similar saddles are also present on the negative real axis under shuffling the integrand of the integral along $I_3$ from $g \to W_3 g$, where $W_3 \equiv e^{2\pi i z_3}$. These saddles are picked up by vertical contours to the left of  all the cuts that we label ${\cal L}$. 

\begin{figure}[htbp]
  \centering
  \definecolor{RelShade}{HTML}{EFF1EF}
  \definecolor{RelRed}{HTML}{C83F37}
  \definecolor{RelBlue}{HTML}{1263D6}

  \newcommand{\RelGray}{\fill[RelShade] (-2.23,2.15)
      .. controls (-2.22,2.50) and (-1.77,2.60) .. (-1.34,2.59)
      .. controls (-.62,2.56) and (.68,2.64) .. (1.38,2.59)
      .. controls (1.86,2.57) and (2.25,2.40) .. (2.25,2.09)
      .. controls (2.24,1.75) and (1.73,1.47) .. (1.28,1.33)
      .. controls (.52,1.10) and (-.47,1.08) .. (-1.20,1.30)
      .. controls (-1.78,1.48) and (-2.24,1.78) .. (-2.23,2.15)
      -- cycle;
  }

  \newcommand{\RelPlane}[1]{\begin{tikzpicture}[
      axis/.style={black,line width=.52pt,
        -{Straight Barb[length=1.4mm,width=.95mm]}},
      diag/.style={black,line width=.70pt,line cap=round,
        dash pattern=on 4.2pt off 2.65pt},
      cut/.style={RelRed,line width=.82pt,line cap=round,decorate,
        decoration={snake,amplitude=.57mm,segment length=3.3mm,
          post length=.2mm}},
      pathblue/.style={RelBlue,line width=1.02pt,line cap=round,
        postaction={decorate},decoration={markings,
          mark=at position .28 with
            {\arrow{Straight Barb[length=1.5mm,width=1mm]}},
          mark=at position .72 with
            {\arrow{Straight Barb[length=1.5mm,width=1mm]}}}},
      contour label/.style={text=RelBlue,inner sep=1.3pt},
      branch number/.style={text=RelRed,font=\scriptsize,inner sep=1.3pt}
    ]
      \path[use as bounding box] (-2.90,-2.82) rectangle (2.90,2.82);
      \RelGray
      \begin{scope}[xscale=1.05,yscale=-1.04]
        \RelGray
      \end{scope}

      \draw[diag] (-2.25,-2.25) -- (2.21,2.21);
      \draw[diag] (-2.20,2.20) -- (2.30,-2.30);
      \draw[axis] (-2.36,0) -- (2.59,0);
      \draw[axis] (0,-2.34) -- (0,2.56);

      \foreach \xx/\yy/\sgn in {1/.90/1,-1/.90/1,-1/-.90/-1,1/-.90/-1}{
        \draw[cut] (\xx,\yy) -- (\xx,{\sgn*2.44});
        \draw[RelRed,line width=.76pt,line cap=round]
          ({\xx-.06},{\yy-.06}) -- ({\xx+.06},{\yy+.06})
          ({\xx-.06},{\yy+.06}) -- ({\xx+.06},{\yy-.06});
      }

      \foreach \xx/\yy/\k in {1.40/1.11/1,-1.40/1.11/2,
                               -1.40/-1.02/3,1.40/-1.02/4}{
        \node[branch number] at (\xx,\yy) {$\k$};
      }

      \draw[black,line width=.52pt]
        (2.23,2.68) -- (2.23,2.30) -- (2.66,2.30);
      \node at (2.46,2.52) {$s_1$};
      \node at (2.63,1.82) {$g$};
      #1\end{tikzpicture}}

  \newcommand{\RelWrap}[3]{\begin{scope}[shift={(#1,0)},xscale=#2,yscale=#3]
      \draw[pathblue] (.22,2.42) -- (.22,.90)
        arc[start angle=0,end angle=-180,radius=.22]
        -- (-.22,2.42);
    \end{scope}}

  \newcommand{\RelCentral}{\draw[pathblue] (.062,-2.43) -- (.062,2.49);
    \node[contour label,anchor=west] at (.24,.52) {$C$};
  }

  \newcommand{\RelSubfigure}[3]{\begin{subfigure}[t]{.42\linewidth}
      \centering
      \(\vcenter{\hbox{\resizebox{\linewidth}{!}{\RelPlane{#3}}}}\)\par
      \caption{#1}\label{#2}
    \end{subfigure}}

  \RelSubfigure{Central contour \(C\)}{fig:cr-central}{\RelCentral}\(\;=\;\)\RelSubfigure{Deformation to \(R\)}{fig:cr-deformed}{\draw[pathblue] (2.16,-2.48) -- (2.16,2.46);
    \node[contour label,anchor=west] at (2.31,.67) {$R$};
    \RelWrap{1}{1}{1}\RelWrap{1}{-1}{-1}}\par\medskip

  \RelSubfigure{Central contour \(C\)}{fig:cl-central}{\RelCentral}\(\;=\;\)\RelSubfigure{Deformation to \(L\)}{fig:cl-deformed}{\draw[pathblue] (-2.16,-2.48) -- (-2.16,2.46);
    \node[contour label,anchor=east] at (-2.31,.39) {$L$};
    \RelWrap{-1}{-1}{1}\RelWrap{-1}{1}{-1}}

  \caption{Contour deformations from \(C\) toward \(R\) (top) and \(L\)
    (bottom) in the complex \(s_1\)-plane.}
  \label{fig:s1-contour-relations}
\end{figure}
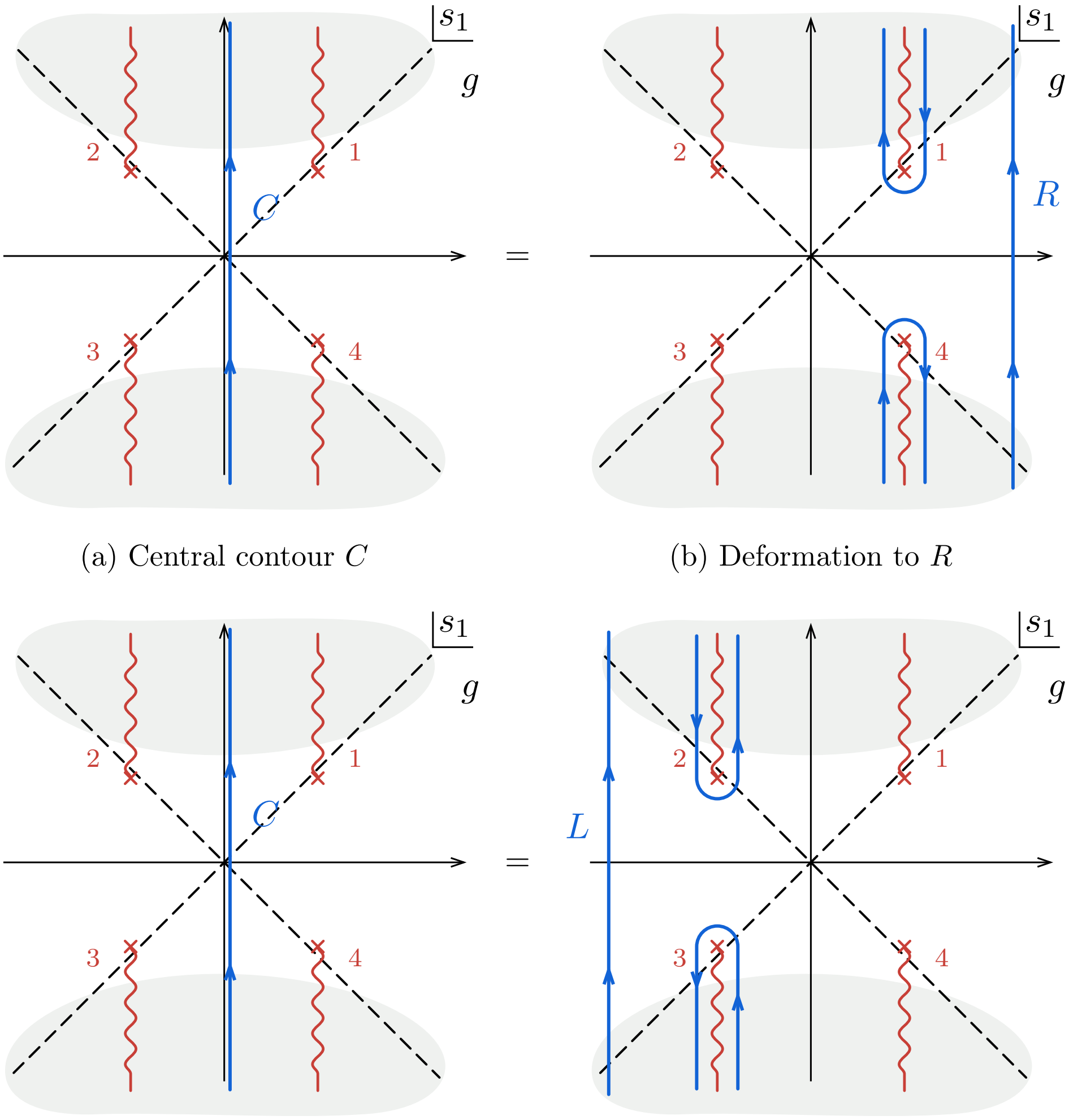

Our goal will be to express the entire integral in terms of the three classes of saddles we encountered: the $\mO(i/\sqrt{\epsilon})$ along the imaginary axis, and the positive and negative $\mO(\pm1/\epsilon)$ saddles on the real axis. This means we need to deform our original contour, ${\cal G} = {\cal C} + I_1 + I_3$, to a linear combination of integrals along ${\cal L}, \ {\cal C}, \ {\cal R}$, all oriented upwards.  We start by writing the correlator as
\begin{align}
    G &= C_0[g] + I_1[g] + I_3[g] \\
    &= C_0[g] + 2 I_3[g]
\end{align}
where $C_n[f] = \int_{\cal C}W_1^n f$ and where we used that $I_3[g] = I_{1}[g]$ due to the symmetry of the problem. Now note that the vertical contours are related to the cut integrals $I_{a}$ by the identities
\begin{align}
    {\cal R} = {\cal C} + I_1 - I_4, \quad {\cal L} = {\cal C} - I_2 + I_3. \label{eq:contouridentities}
\end{align}
Consider the function
\begin{align}
    h \equiv {(1 - W)(1 - \lambda W) \over 1 - \lambda W^2/\chi}g, \quad  \mathrm{where} \quad W \equiv W_1, \ \lambda = e^{-4 \pi s_2}, \ \chi = e^{4 \pi i \Delta}
\end{align}
which satisfies
\begin{align}
    I_1[h] = I_2[h] = 0, \quad I_3[h] = (1 - \chi)I_3[g], \quad I_4[h] = (1 - \chi)I_4[g]
\end{align}
The integrals $I_1$ and $I_2$ vanish because $1 - W = 0$ and $1 - \lambda W = 0$ along the respective contours (or more precisely at the poles of the $\Gamma$ function). The utility of defining the function $h$ is that products of the form $W^kh$ will have the $\mO(1/\epsilon)$ saddles on the real axis. Using the relation between $g$ and $h$, we can express the integral along the imaginary axis as
\begin{align}
    C[g] = {\lambda (1 - \chi) \over \chi (1 - \lambda)}C[h] + {1 - \lambda \chi \over \chi (1 - \lambda)}\sum_{n \ge 1} \lambda^n C[W^n h] - {\chi -\lambda \over \chi (1 - \lambda)} \sum_{n \ge 1} C[W^{-n}h],
\end{align}
where we expanded in $\lambda W$ and $W^{-1}$ since their magnitudes are smaller than one on the imaginary axis. Next we use the identities \eqref{eq:contouridentities} to express these integrals in terms of vertical contours on the left and right. Since the saddles of $W^k h$ are on the positive real axis for $k \ge 0$ and on the negative real axis for $k < 0$, we express the former in terms of ${\cal R}$ contours and the latter using ${\cal L}$. See figure \ref{fig:s1-contour-relations}.

We find
\begin{align}
    C[g] = {\lambda (1 - \chi) \over \chi (1 - \lambda)} \left( R[h] + I_3[g] + I_4[g] \right) + {1 - \lambda \chi \over \chi (1 - \lambda)} \sum_{n \ge 1} \lambda^n R[W^n h] - {\chi -\lambda \over \chi (1 - \lambda)}  \sum_{n \ge 1} L[W^{-n}h].
\end{align}
Similarly, we consider a right vertical integral of $g$ and express it in terms of integrals of $h$. We find
\begin{align}
    R[g] &= R[h] + {1 - \lambda \chi \over \chi (1 - \lambda)} \sum_{n \ge 1} \lambda^n R[W^n h] + {\chi -\lambda \over \chi (1 - \lambda)} \sum_{n \ge 1} R[W^{n}h] 
\end{align}
We then combine $R[g]$ and $C[g]$ using the identities \eqref{eq:contouridentities} to find
\begin{align}
    G[g] = { \chi (1 - \lambda) \over \lambda (1 - \chi) } C[g] + \sum_{n \ge 1}  \left({\chi - \lambda \over \lambda(1 - \chi)} L[W^{-n}h] + {\chi - \lambda \over \chi(1 - \lambda)}\left[1 - {1 - \lambda \chi \over 1 - \chi}\lambda^{n-1} \right]  R[W^n h]\right). \label{eq:incompleteG}
\end{align}
Note we are assuming generic $\Delta$ where $\chi \neq 1$. We are not quite done yet because $C[g]$ does not have saddles along the imaginary axis. We can express it in terms of $C[Wg]$ and $R[W^k h]$ in the following way. Since the integral of $h + (W - 1)g$ along $I_1, I_4$ vanish, the identities \eqref{eq:contouridentities} imply
\begin{align}
    C[h] + C[Wg] - C[g] = R[h + (W-1)g].
\end{align}
Another useful identity is $2C[h] = (1 - \chi)C[g]$ which follows $h(s) + h(-s) = (1 - \chi)g(s)$. Then, by expanding $h$ and solving for $C[g]$, we find
\begin{align}
    C[g] = {2 \over 1 + \chi} \left[ C[Wg] + \lambda R[Wh] - {1 - \lambda \chi \over \chi}\sum_{n \ge2}\lambda^{n-1}R[W^n h]\right].
\end{align}
Incorporating this into \eqref{eq:incompleteG} we find 
\begin{align}
    G[g] = &{2 \chi (1 - \lambda) \over \lambda (1 - \chi^2) } C[W g] + {\chi - \lambda \over \lambda(1 - \chi)}  \sum_{n \ge 1}  L[W^{-n}h] + { \chi + \lambda \over 1 + \chi}   R[W h] \nonumber \\
    & + \sum_{n \ge 2}\left[{\chi - \lambda \over \chi(1 - \lambda)}  -  {(1 - \lambda \chi)\lambda^{n-2} \over 1 - \chi}\left( {\lambda(\chi - \lambda)\over \chi (1 - \lambda)} + {2 (1 - \lambda) \over \chi + 1}\right)\right]  R[W^n h]. \label{eq:completeexactGg}
\end{align}
Up to this point, all manipulations have been exact. To simplify this expression further, we apply the Stirling approximation where the Stokes sector sum switches on only when the argument of the $\Gamma$ function has negative real part:
\begin{align}
    \Gamma(z) = \begin{cases}
        e^{(z - 1/2)\ln z - z} , \quad &\mathrm{Re}[z] > 0 \\
        {\sqrt{2 \pi}e^{(z - 1/2)\ln (-z) - z} \over 2 \sin \pi z}, \quad &\mathrm{Re}[z] <0
    \end{cases}
\end{align}
where the logarithm is defined on the principal branch. The Stokes factor $(1 - e^{2\pi i z})^{-1}$ can be expanded in a power series in either $e^{\pm 2\pi i z}$ depending on the sign of Im$[z]$. Working in the regime where $\epsilon \ll \beta^2 \ll \beta \ll \Delta^{-1} \ll 1$, we can use this approximation to simplify all the $L$ and $R$ terms in \eqref{eq:completeexactGg} to
\begin{align}
    2\pi^2 \int_{\cal R} s_1^{4 \Delta - 1}e^{\epsilon s_1^2/2 } \times  \begin{cases}
        {2W(\chi - W)[\chi^2 - \lambda + \chi (1 - \lambda)W \over \chi (\chi^2 - 1)(1 - W)(1 - \lambda W)]}, &\mathrm{Im}[s_1] > 0, \\
        {2 W[\chi^2 - \lambda + \chi(1 - \lambda)W] \over (\chi^2 - 1)(1 - \lambda W/\chi)}&\mathrm{Im}[s_1] < 0.
    \end{cases} \label{eq:split_Rintegral}
\end{align}
The main idea behind this simplification is to map the $L$ integrals to $R$-type integrals using
\begin{align}
    L[W^{-n}h] = \left( \lambda \over \chi\right)^n \int_{\cal R}W^n h(-s_1).
\end{align}
We will do something similar for the $C$ integral. We first symmetrize the $s_1$ integrand by replacing $W(s_1) \to W(s_1) + W(-s_1)$ and restrict the integral to the positive imaginary axis. Applying Stirling, the integral then simplifies to
\begin{align}
   {2 \chi (1 - \lambda) \over \lambda (1 - \chi^2)} C[Wg] = 2 \pi^2  \int_0^{i \infty} (s_1)^{4 \Delta - 1} e^{\epsilon s_1^2/2} {2 (1 - \lambda) [\chi^2(\lambda^2 W)^{-1} - W^3]  \over (1 - \chi^2)(1 - W)(1 - \lambda W)}.
\end{align}
We next split off a piece of this integral that we will reflect to the negative imaginary axis that will cancel all the negative imaginary contours from the right integrals. We write the $C$ integral as
\begin{align}
    2\pi^2 \int_{\cal C} s_1^{4\Delta - 1} e^{\epsilon s_1^2/2} \times  \begin{cases}
        {2W[1 - \chi^2 \lambda + (1 - \lambda)W ]\over  (1-\chi^2)(1 - \lambda W)}, &\mathrm{Im}[s_1] > 0, \\
        {2 W[\chi^2 - \lambda + \chi(1 - \lambda)W] \over (1- \chi^2)(1 - \lambda W/\chi)}&\mathrm{Im}[s_1] < 0.
    \end{cases}
\end{align}
Now we claim that in the small $\epsilon$ limit, the ``interesting'' part of the Im$s_1<0$ piece of this integral and the $R$ integral in \eqref{eq:split_Rintegral} cancel each other. The argument is that since $\lambda W <1$ in the right half plane, the lower ${\cal C}$ contour can be continuously deformed to any lower semi-infinite contour plus a horizontal connector contour along the real axis. We are going to ignore these connector contributions and comment on them after finishing the calculation. The two positive imaginary piece combine to
\begin{align}
    G[g] \approx 4 \pi^2 \left[  \int_0^{i\infty} \! \! \! \! ds_1 s_1^{4 \Delta - 1} e^{\epsilon s_1^2/2} +  \int_{{\cal R} \cap \mathrm{Im}s_1>0} \! \! \! \! \! \! \! \! \! \! \! \! ds_1 s_1^{4\Delta - 1}e^{\epsilon s_1^2/2} \left[ {1 - \lambda W^2/\chi \over (1 - W)(1 - \lambda W)} - 1\right] \right]. \label{eq:intermeddiate}
\end{align}
The rational factor in the second term can be expanded and the integral becomes a collection of Gaussian integrals on the half-line. Linear shifts in the exponent result in error functions which we approximate in the small $u$ limit with Gaussians. We must take $\epsilon \Delta^2 \ll 1$ to justify this approximation. The remaining $s_2$ integral is also a collection of  Gaussian integrals that work out in a similar way. Writing $u=-\epsilon-i0$ with $\epsilon>0$ and $v=\beta+\epsilon$, the final result is 
\begin{align}
G(-\epsilon-i0) \approx \ &
{e^{2\pi i\Delta}\over \epsilon^{2\Delta}}
+{i\sqrt{2\pi}\over2^{2\Delta}\Gamma(2\Delta)\sqrt{\epsilon}}
\left({\beta\over v}\right)^{3/2}
\sum_{n=1}^{\infty}
\left(\frac{2\pi n}{\epsilon}\right)^{4\Delta-1}\nonumber
\\
&\times\left[
(n+1)e^{2\pi in\Delta}
 e^{\left[ -2\pi^2n^2/\epsilon+2\pi^2(n+1)^2/v-2\pi^2/\beta \right] C}
\right.\nonumber \\
&\hspace{21mm}\left.
-(n-1)e^{2\pi i(n-2)\Delta}
 e^{\left[ -2\pi^2n^2/\epsilon+2\pi^2(n-1)^2/v-2\pi^2/\beta \right] C}
\right],
\label{eq:finalG}
\end{align}
where we have normalized the two point function using
\begin{equation}
\mathcal N_{\beta,\Delta}
=\frac{2^{2\Delta+2}\pi^3\sqrt{2\pi}\,\Gamma(2\Delta)}
{\beta^{3/2}}\,e^{2\pi^2/\beta}.
\label{norm}
\end{equation}
We restored the factor of $C$ in the exponent to emphasize the exponential suppression in $1/G_N$ (or $\phi_r$). All of these non-perturbatively small terms drop out in the large $C$ limit. We will see in the next section that they correspond to backreacted solutions in JT gravity that include multiple timelike-related AAdS exteriors connected through black holes interiors.

Notice that the sum over non-perturbative contributions splits into two families, which we can label as $n \pm 1$. The origin of this split is simple; it comes from splitting the $s_2$ density of states into $e^{\pm 2\pi s_2}$, where the $\pm$ matches onto the family label. Note that the negative exponential piece of the density of states does not contribute a saddle to the $s_1$ integral nor to, say, the JT the thermal partition function. Yet it features in the $s_2$ integral and competes with terms arising from the positive exponential. For a related discussion, see the recent paper \cite{Caminiti:2026efx}.

We briefly comment on the second possible path to evaluating the integrals in \eqref{eq:completeexactGg}. We found that approximating all the integrals by saddle point, including the $s_2$ integral, gives a result that agrees with \eqref{eq:finalG} on the first term, $\epsilon^{-2\Delta}$, and only the exponential terms with $n \ge 5$. The remainder includes terms with the same exponentials as those appearing for $0< n < 5$ in \eqref{eq:finalG}, but with different coefficients. Moreover, we find extra exponential terms with powers that don't fit the pattern in the sum. In the first method, all the contributions came from half-Gaussian integrals that were evaluated to one loop. We suspect there exists a third method that makes the first calculation more manifestly a sum over saddles.

It is somewhat surprising that the leading term reproduces the probe answer.  It also comes with the phase that indicates Lorentzian evolution. The $\epsilon \to 0^+$ divergence is similar to a coincident UV divergence that is {\emph not} smoothed out by a backreaction. We will see in the next section that this has something to do with the contour defining the complex spacetime.

We emphasize that this result is only an approximation to the exact two point function, and in fact not a very good one at sufficiently high order in the non-perturbative expansion. We focus on terms that arise as saddle points of the integral in order to match with the bulk solutions as we discuss in the next section. In particular, we tried to include all terms of the general form $e^{-2\pi^2 k^2/\epsilon} / \epsilon^{4 \Delta - 1/2}$. For instance, we dropped the connector contributions discussed above \eqref{eq:intermeddiate} since, while they contain terms of similar non-perturbative order, their polynomial coefficient comes with strictly weaker divergences than $\epsilon^{-4 \Delta + 1/2}$. Another reason for focusing on the terms presented in \eqref{eq:finalG} is the simplicity and symmetry of the result which was not fine tuned to appear as such.

Another interesting property of this continuation is the appearance of a natural boundary in the complex $u$ plane. At large values of $n$, the sum takes the form
\begin{align}
    \sum_n n^{4\Delta} e^{-{2\pi^2 n^2  \beta\over \epsilon (\beta + \epsilon)}}.
    \label{eq:natural-boundary-series}
\end{align}
\begin{figure}[H]
  \centering
  \resizebox{.5\linewidth}{!}{\definecolor{NaturalInk}{HTML}{26292C}
\definecolor{NaturalRed}{HTML}{C83F37}
\definecolor{NaturalBlue}{HTML}{3275B5}
\begin{tikzpicture}[
  x=3.35cm,y=3.35cm,
  axis/.style={NaturalInk,line width=.55pt,
    -{Straight Barb[length=1.55mm,width=1.05mm]}},
  boundary/.style={NaturalRed,line width=1.0pt,line cap=round},
  continuation/.style={NaturalBlue,line width=1.0pt,line cap=round,
    -{Straight Barb[length=1.7mm,width=1.12mm]}},
  every node/.style={font=\small,inner sep=2pt}
]
  \path[use as bounding box] (-1.04,-1.01) rectangle (.98,1.10);
  \def\NBRadius{0.34}
  \pgfmathsetmacro{\NBXHit}{(1-sqrt(1+8*\NBRadius*\NBRadius))/4}
  \pgfmathsetmacro{\NBYHit}{sqrt(\NBRadius*\NBRadius-\NBXHit*\NBXHit)}
  \pgfmathsetmacro{\NBStopAngle}{atan2(\NBYHit,\NBXHit)-360+4}

  \draw[boundary,dash pattern=on 3.3pt off 3.2pt]
    plot[domain=-.94:0,variable=\t,samples=90,smooth]
      ({(1-sqrt(1+4*\t*\t))/2},{\t});
  \draw[boundary]
    plot[domain=0:.94,variable=\t,samples=90,smooth]
      ({(1-sqrt(1+4*\t*\t))/2},{\t});

  \draw[axis] (-.94,0) -- (.86,0);
  \draw[axis] (0,-.97) -- (0,1.00);
  \node[anchor=west,text=NaturalInk] at (.86,.035) {$\Re u$};
  \node[anchor=south west,text=NaturalInk] at (.025,1.00) {$\Im u$};

  \draw[continuation]
    plot[domain=0:\NBStopAngle,variable=\t,samples=140,smooth]
      ({\NBRadius*cos(\t)},{\NBRadius*sin(\t)});
  \fill[NaturalBlue] (\NBRadius,0) circle[radius=1.9pt];
  \node[anchor=south west,text=NaturalBlue] at (\NBRadius,.025) {$\epsilon>0$};
  \draw[NaturalInk,fill=white,line width=.65pt] (0,0) circle[radius=1.7pt];
  \node[anchor=south west,text=NaturalInk] at (.025,.025) {$0$};
  \node[text=NaturalRed,align=center] at (-.73,.67) {natural\\boundary};
\end{tikzpicture}
  }
  \caption{A natural boundary appears along the locus where $|e^{2\pi^2\beta/[u(\beta-u)]}|=1$. This obstructs further clockwise rotation of $u$. The dashed curve eventually obstructs the counterclockwise rotation of $u$.}
  \label{fig:natural-boundary}
\end{figure}
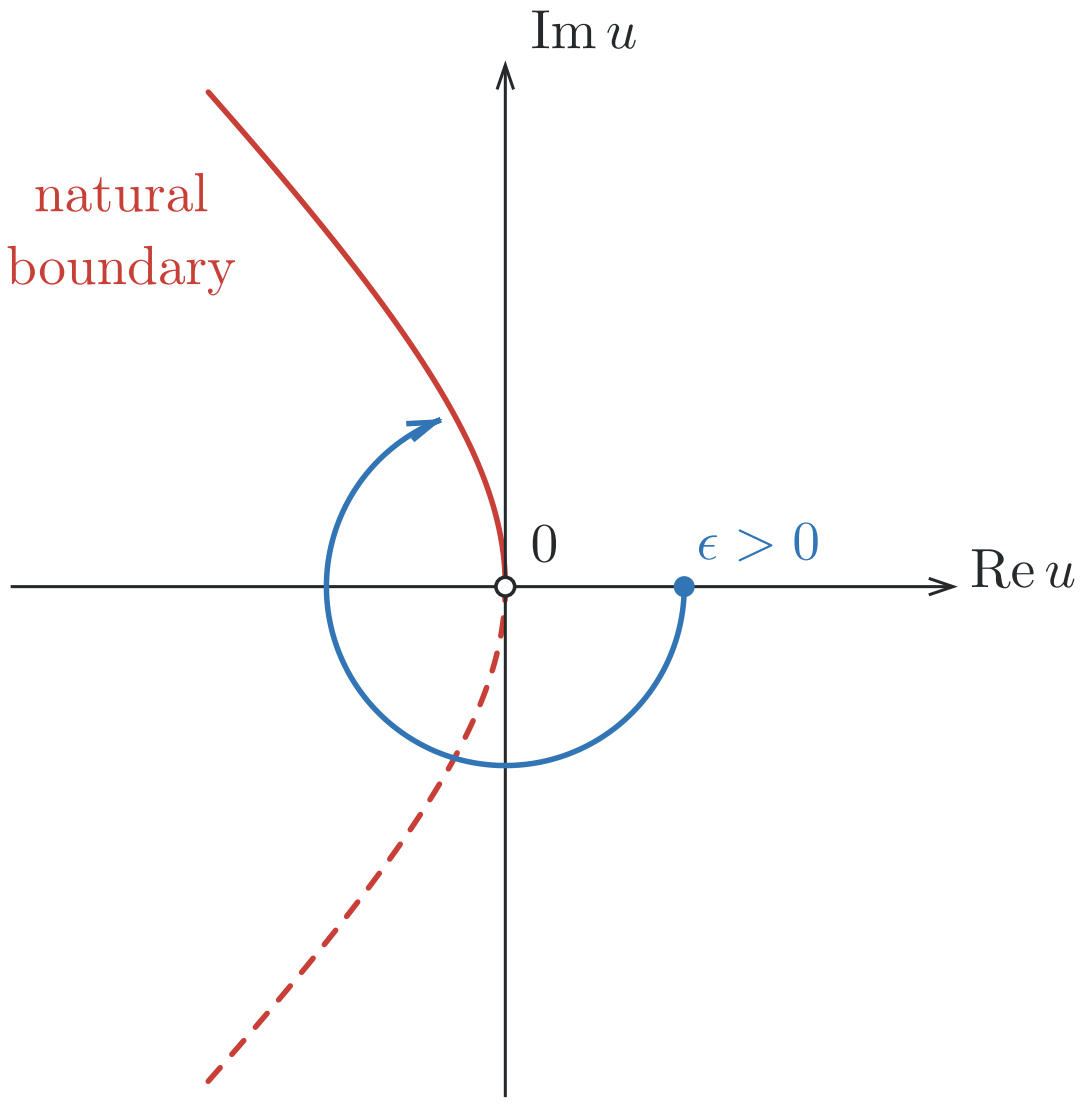
This is a lacunary series because the exponent grows quadratically with $n$. By Fabry's Gap theorem, this  sum will have a natural boundary at $|e^{- {2 \pi^2 \beta \over \epsilon (\beta + \epsilon)}}| = 1$. See figure~\ref{fig:natural-boundary}. See also appendix \ref{app A} for a different derivation of this effect from the exact JT disk two point function. Recall that in the probe calculation, additional powers of the phase factor $e^{2\pi i \Delta}$ are generated by additional rotations of $u$ around the origin, while here it appears obstructed. However, the result \eqref{eq:finalG} shows that the $-\pi$ rotation of $u$  already generates arbitrary positive integer powers of the phase. In the next section, we connect those contributions with spacetimes containing a similar number of timelike-related asymptotic regions.

\section{The gravitational description}

{\bf \flushleft Setup:} In this section, we will find the JT gravitational descriptions of the contributions appearing in \eqref{eq:finalG} of the continued correlator. We consider the Euclidean JT action{~\cite{Jackiw:1984je,Teitelboim:1983ux,Maldacena:2016upp}}
\begin{align}
    I = -{1 \over 16 \pi G_N} \int \phi (R + 2) - {1 \over 8 \pi G_N} \phi_b \int  (K-1) + m \int_\gamma ds.
\end{align}
The dilaton integration contour is parallel to the imaginary axis and localizes the metric to hyperbolic space{~\cite{Saad:2019lba}}. The last term in the action is the world line action of a massive particle propagating hyperbolic space. We are interested in worldlines $\gamma$ that anchor to the boundary. On shell, this worldline describes a geodesic. This action comes with a pair of boundary conditions
\begin{align}
    g_{\tau \tau} = {1 \over \delta^2}, \quad \phi = \phi_b =  {\phi_r \over \delta}, \label{eq:JT_bcs}
\end{align}
where $g_{\tau \tau}$ is the boundary induced metric and $\delta$ is a UV cutoff that is eventually taken to zero{~\cite{Maldacena:2016upp}}.

The matter particle contributes to the stress energy tensor in Einstein's equation through a delta function source across its worldline. This energy modifies the continuity conditions of the dilaton across the worldline{~\cite{Goel:2018ubv}}. We work in ``global'' gauge,
\begin{align}
    ds^2  = d\chi^2 + \cosh^2 \chi d\eta^2, 
\end{align}
where the asymptotic boundary is approached along $\chi \to \pm \infty, \forall \eta$ and $\chi = 0, \eta \to \pm \infty$. We pick the matter geodesic to be $\chi = 0$.

\begin{figure}[!htbp]
  \centering
  \definecolor{GlobalInk}{HTML}{26292C}
  \definecolor{GlobalChi}{HTML}{C83F37}
  \definecolor{GlobalEta}{HTML}{D39A14}
  \sectionthreelayoutmark{\resizebox{.50\linewidth}{!}{\begin{tikzpicture}[
      rim/.style={GlobalInk,line width=.95pt},
      meridian/.style={GlobalInk,line width=.66pt,line cap=round},
      latitude/.style={GlobalEta,line width=1.08pt,line cap=round},
      centerline/.style={GlobalChi,line width=1.14pt,line cap=round},
      pointer/.style={GlobalInk,line width=.68pt,line cap=round,
        -{Straight Barb[length=1.65mm,width=1.08mm]}},
      every node/.style={text=GlobalInk,inner sep=2pt}
    ]
      \def\GlobalRadius{2.15}
      \coordinate (north) at (0,\GlobalRadius);
      \coordinate (south) at (0,-\GlobalRadius);

      \foreach \meridianWidth in {.45,1.23,1.74}{
        \draw[meridian] (north)
          arc[start angle=90,end angle=-90,
              x radius=\meridianWidth cm,y radius=\GlobalRadius cm];
        \draw[meridian] (north)
          arc[start angle=90,end angle=270,
              x radius=\meridianWidth cm,y radius=\GlobalRadius cm];
      }

      \foreach \edgeHeight/\midHeight in {.88/.56,1.66/1.12,2.08/1.81}{
        \pgfmathsetmacro{\edgeX}{sqrt(\GlobalRadius^2-\edgeHeight^2)}
        \pgfmathsetmacro{\controlX}{\edgeX/3}
        \pgfmathsetmacro{\controlY}{(4*\midHeight-\edgeHeight)/3}
        \foreach \side in {-1,1}{
          \begin{scope}[yscale=\side]
            \draw[latitude] (-\edgeX,\edgeHeight)
              .. controls (-\controlX,\controlY) and (\controlX,\controlY)
              .. (\edgeX,\edgeHeight);
          \end{scope}
        }
      }
      \draw[latitude] (-\GlobalRadius,0) -- (\GlobalRadius,0);
      \draw[rim] (0,0) circle[radius=\GlobalRadius];
      \draw[centerline] (south) -- (north);

      \node[text=GlobalChi,anchor=south] at (0,2.24) {$\chi=0$};

      \draw[pointer] (-1.50,-.095) -- (-2.05,-.095);
      \draw[pointer] (1.50,-.095) -- (2.05,-.095);
      \node[anchor=east] at (-2.26,-.07) {$\chi\to-\infty$};
      \node[anchor=west] at ( 2.26,-.07) {$\chi\to+\infty$};

      \draw[pointer] (2.63,.73) .. controls (2.22,.74) and (1.80,.39) .. (1.53,.03);
      \node[anchor=west] at (2.66,.73) {$\eta=0$};

      \draw[pointer] (2.18,1.57) .. controls (2.09,1.80) and (1.91,2.00) .. (1.65,2.19);
      \node[anchor=west] at (2.19,2.06) {$\eta\to+\infty$};
      \draw[pointer] (2.18,-1.57) .. controls (2.09,-1.80) and (1.91,-2.00) .. (1.65,-2.19);
      \node[anchor=west] at (2.19,-2.06) {$\eta\to-\infty$};
    \end{tikzpicture}}}
  \caption{Global coordinates \((\chi,\eta)\) on the Euclidean disk.}
  \label{fig:global-coordinate}
\end{figure}
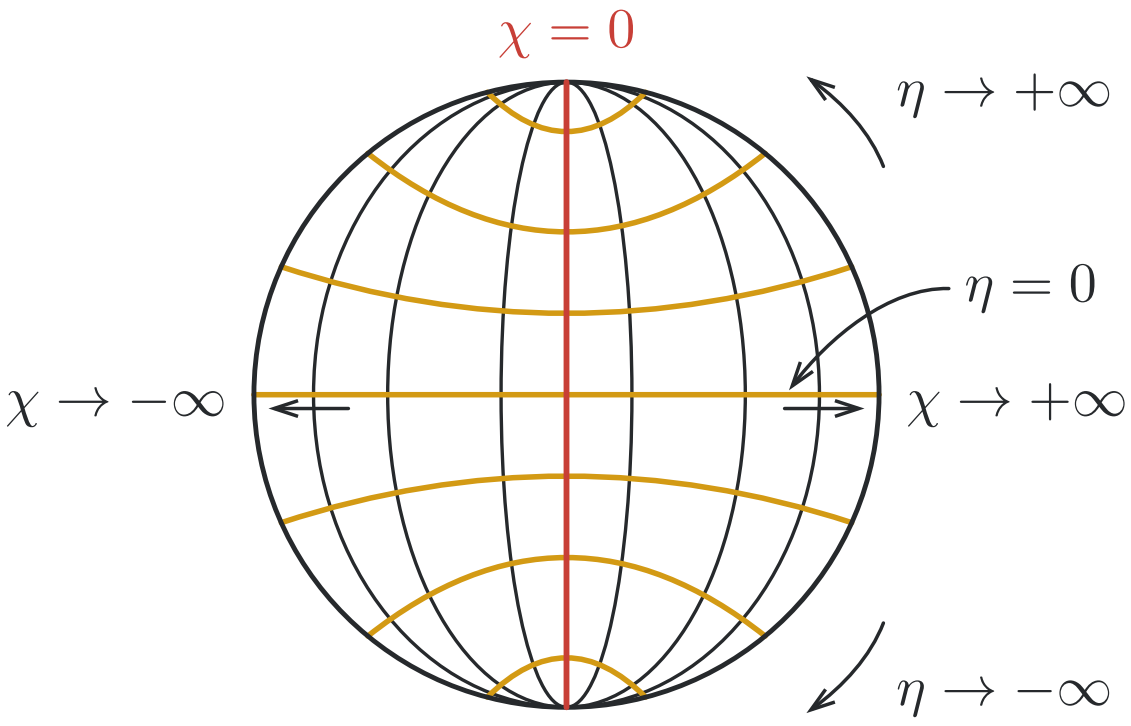
 Then the continuity conditions are
\begin{align}
    \phi_1|_{\chi \to 0^+} = \phi_2|_{\chi \to 0^+}, \quad \partial_\chi \phi_1|_{\chi \to 0^+}  = \partial_\chi \phi_2|_{\chi \to 0^-} - 8 \pi G_N m.
\end{align}
We use the labels $1,2$ to label the right and left sides of the matter, respectively. The continuity and boundary conditions on the dilaton fix it to be
\begin{align}
    \phi_i = \phi_r \left( Q \cosh \chi \cosh \eta - a_i \sinh \chi\right) \label{eq:dilaton_global}
\end{align}
where $a_1 - a_2 = m$. Both $Q,a_i$ will be determined below. Note that we absorbed $8\pi G_N/\phi_r$ into $m$. Also, to connect with the previous section one identifies $m = \Delta$.

It will be convenient to express the solutions in two separate Rindler gauges adapted to each side of the matter. The metric and dilaton have the form
\begin{align}
    ds^2 = d\rho_i^2 + \sinh^2 \rho_i d\alpha_i^2, \quad \alpha_i = s_i \tau_i, \quad \phi_i = \phi_r s_i \cosh \rho_i
\end{align}
where $s_i = \sqrt{2E_i}$ and $E_i$ is the ADM energy measured at boundary $i$. This parameter sets the rate of change of the coordinate angle $\alpha_i$  per physical boundary time $\tau_i$. This gauge makes manifest that vacuum JT solutions, in this case away from the matter, are simply SL$_2$ transformations of thermal solutions{~\cite{Yang:2018gdb}}. The two gauges are related through
\begin{align}
    \cosh \rho_i &= \cosh \lambda_i \cosh \chi \cosh \eta - \sinh \lambda_i \sinh \chi, \\
    \sinh \rho_i \cos \alpha_i &= - \sinh \lambda_i \cosh \chi \cosh \eta + \cosh \lambda_i \sinh \chi, \\
    \sinh \rho_i \sin \alpha_i &= \cosh \chi \sinh \eta
\end{align}
where $\lambda_i$ is the boost of the individual thermal circles from the origin (it behaves like a boost in embedding coordinates). The dilaton parameters in global gauge come out to be
\begin{gather}
    a_1 = {s_2^2 - s_1^2 + m^2 \over 2 m}, \quad a_2 = {s_2^2 - s_1^2 - m^2 \over 2 m}, \quad Q^2 = a_1^2 + s_1^2 = a_2^2 + s_2^2.
\end{gather}
The boost and opening angles $\theta_i$ are determined by the energies on the two sides as well as the matter mass. The opening angles are those between operator insertions along the circular boundary. They satisfy
\begin{align}
    a_1 = - {s_1 \over \tan \theta_1/2}, \quad a_2 =  {s_2 \over \tan \theta_2/2}, \quad Q = {s_1 \over \sin \theta_1/2} = {s_2 \over \sin \theta_2/2}. \label{eq:aaQ2}
\end{align}
where $\theta_1 \equiv s_1 u$ and $\theta_2 \equiv s_2 (\beta - u) \equiv s_2 v$.

{\bf \flushleft Energies and opening angles of solutions:} The equations of motion above allow for multiple solutions depending on branch choices. In a general solution,  the opening angles can be expressed in terms of the energies $s_i$ and the mass $m$ as
\begin{align}
    \theta_1 &= 2\pi (1 - n) -2 \arctan{s_1 + s_2 \over m} - 2\arctan{s_1 - s_2 \over m} \label{eq:opening_solution_1} \\
    \theta_2 &= 2\pi k - 2\arctan{s_1 + s_2 \over m} + 2\arctan{s_1 - s_2 \over m} \label{eq:opening_solution_2} 
\end{align}
for integers $n,k$ and where the $\arctan$'s are defined on their principal branch. For solutions connected by analytic continuation to a solution with positive real $s_i$, the common $Q$ appearing in\eqref{eq:aaQ2} requires $n + k$ to be odd. This condition was satisfied by all the saddles that were picked up by the integration contour of the previous section. We will index solutions with $(n,k)_j$, using $j$ in case there are degeneracies. Note that this equation is precisely the saddle equation \eqref{eq:exactsaddle} but with a different branch choice.

We start with the case of $(0,1)$. This covers the usual Euclidean problem with $u > 0$. {The backreacted two-circle geometry and its heavy-operator saddle equations were described in~\cite{Goel:2018ubv,Lam:2018pvp}.} 
In the small $u$ limit, where we expect $s_1 \gg s_2 > 0$, both arctan's approach $\pi/2$, and therefore we expect $\theta_1 \equiv  s_1 u \ll \theta_2 \equiv s_2 (\beta - u) \approx 2\pi$. The remaining equations fix $s_i$ to 
\begin{align}
    s_1 \approx +\sqrt{4 m \over u},  \quad s_2 \approx {2 \pi \over \beta}.
\end{align}
This matches onto the solution in  section \ref{sec:2.2} with $m = \Delta$. 

For the continued ray $u=-\epsilon-i0$ with $\epsilon>0$ and $v=\beta+\epsilon$, we search for a solution with large positive imaginary $s_1$. Assuming $s_2>0$, the principal arctan behaves as $\arctan[+ i \infty \pm s_2] = \pm\pi/2$. To obtain the same solution we found in the previous section \ref{sec:2.2}, we need to pick $n,k$ so as to remove the $2\pi$ in the $\theta_1$ equation and maintains a total $2\pi$ in the $\theta_2$ equation. This is achieved by the branch choice $(1,2)_{\scriptscriptstyle{\sqrt{u}}}$, where we used the label $\sqrt{u}$ to distinguish it from a different case below. This  picks out the solution 
\begin{align}
    s_1 \approx + i \sqrt{4 m/\epsilon}, \quad s_2 \approx {2\pi/\beta}
\end{align}
This reproduces the solution below \eqref{eq:g_integrand}. The opening angles are then $\theta_1 \approx - i \sqrt{4 m \epsilon}$ and $\theta_2 \approx 2\pi$.

The last family we consider is where $s \sim 1/\epsilon$. These are captured by $(n,n + 1)$ for $n \ge 1$ and $(n, n-1)$ for $n \ge 2$. We label the $n = 1$ case as $(1,2)_{u}$ since we already encountered one solution above. On this ray, in the small-$\epsilon$ limit, the solutions take the form 
\begin{align}
    s_1  =  {2 \pi n \over \epsilon} - {2 m \over \pi n} + \mO(\epsilon), \quad s_2 = {2 \pi k \over v} + \mO(\epsilon^2).
\end{align}
The opening angles are $\theta_1 \approx -2\pi n$ and $\theta_2 \approx 2\pi (n \pm 1)$.

{\bf \flushleft Constraints on the spacetime:}
Here we derive constraints on the geometric description of the solutions above. The technique is to analyze the dilaton profile along the boundary and matter particles to deduce their trajectories in AdS$_2$. The boundary particle will teach us about the embedding of the asymptotic boundary in hyperbolic space while the matter particle will teach us something about the interior. We set $\phi_r \to 1$ and restore it later by taking $(Q,a_i) \to \phi_r(Q,a_i)$

We start with the boundary particle. We use the dilaton boundary condition at infinity \eqref{eq:JT_bcs} to determine the boundary trajectory. Recall there are two ways of approaching the boundary. One is by keeping  $\eta$ fixed and taking $|\chi| \to \infty$, which determines the $\chi$ coordinate location of the boundary as a function $\eta$,
\begin{align}
    \chi_{b_1} = + \ln {2 \delta^{-1} \over Q \cosh \eta - a_1}, \quad \chi_{b_2} = - \ln {2 \delta^{-1} \over Q \cosh \eta + a_2}.
\end{align}
where we used the dilaton expression \eqref{eq:dilaton_global}. In the figures below we will plot the renormalized coordinate defined by $\widehat{\chi}_1 \equiv \chi_{b_1} - \ln 2 /\delta $ and $\widehat{\chi}_2 \equiv \chi_{b_2} + \ln 2 /\delta $.
Another path to the boundary is to take $|\eta| \to \infty$ at $\chi = 0$, i.e. by going along the matter particle. This determines the values of global time at the two endpoints of the matter worldline to be
\begin{align}
    e^{\pm\eta_\pm} = {2 \delta^{-1} \over Q}. 
\end{align}
For real trajectories, these endpoints completely fix the path. In what follows, we show that the path is forced to be complex to reproduce some of the properties of the saddles above. Therefore, we need to determine the path in the complex $\eta$ plane.

One constraint is that the paths must reproduce the opening angles in \eqref{eq:opening_solution_1} and \eqref{eq:opening_solution_2}. Agreement between the global and Rindler metrics along the boundary implies
\begin{align}
    {d\alpha_1 \over d\eta} = {s_1 \over Q \cosh \eta - a_1}, \quad  {d\alpha_2 \over d\eta} = -{s_2 \over Q \cosh \eta + a_2}.
\end{align}
Since the opening angles satisfy $\theta_1 = \alpha_1(\eta_+) - \alpha_1(\eta_-)$ and $\theta_2 = \alpha_2(\eta_-) - \alpha_2(\eta_+)$ we have
\begin{align}
    \theta_1&  = \int_{\eta_-}^{\eta_+} {s_1d\eta \over Q\cosh \eta - a_1}= 2 \pi a + \delta \theta_1, \label{eq:theta1_int} \\ \theta_2 &= \int_{\eta_-}^{\eta_+} {s_2d\eta \over Q\cosh \eta + a_2}=  2 \pi b + \delta \theta_2. \label{eq:theta2_int}
\end{align}
where, because we are working at small $|u|$, $\delta \theta_i \ll 2\pi$ and $a,b$ are integers.

Another constraint comes from requiring the onshell action reproduce the phase factors  $e^{2\pi i \Delta k}$  appearing in \eqref{eq:finalG}. These hint at possible Lorentzian, or even complex, regions in the space. They  are generated by the matter action given by the length along the curve, written as
\begin{align}
    L_\mathrm{Ren} \equiv \int_{\lambda_1}^{\lambda_2} \sqrt{\left(d\eta \over d\lambda\right)^2} d\lambda - L_\infty
\end{align}
where the path is parameterized as $\eta(\lambda)$ and where we renormalize the length by subtracting $L_\infty$ from the near boundary region. Since we know the dilaton along the curve, it is convenient to use the dilaton as a parameter. Then we have
\begin{align}
   L_\mathrm{Ren} = \int_{\phi_1}^{\phi_2} {1 \over \sqrt{\phi^2 - \phi_r^2Q^2}} d\phi - L_\infty.
\end{align}
Note that this is the geodesic length in AdS$_2$ we saw earlier in \eqref{eq:geodesic}. The turning points are $\phi = \pm\phi_rQ$: the positive one is outside of the black hole and also serves as the turning point in the Euclidean problem, while the negative one is behind the inner horizon. The length between these turning points in Lorentzian signature is $i \pi$, $i$ because it is Lorentzian{~\cite{ahmad2026continuingpastinnerhorizon}}. Therefore a phase of $e^{-2 \pi i \Delta k}$ corresponds to $2k$ future directed bounces between the Lorentzian turning points.

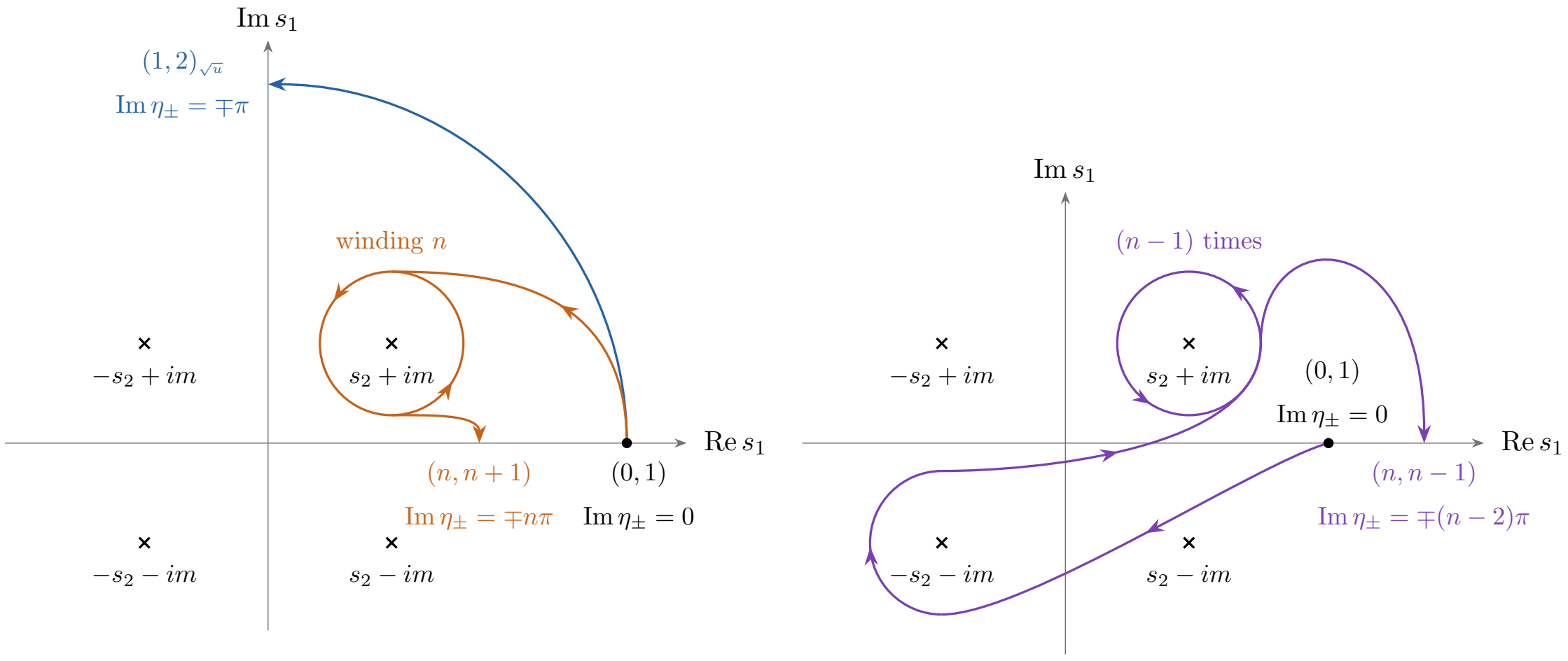
\begin{figure}[!htbp]
\centering

\definecolor{outerblue}{HTML}{2563A6}
\definecolor{looporange}{HTML}{C76318}
\definecolor{contourpurple}{HTML}{7B3FB5}

\def\planeaxes#1#2{\draw[axis] (-3.3,0) -- (5.25,0)
    node[right=3pt,black] {$\operatorname{Re}s_1$};
  \draw[axis] (0,#1) -- (0,#2)
    node[above,black] {$\operatorname{Im}s_1$};
}

\def\branchpoints{\foreach \x/\y/\lab in {
    -1.55/1.25/{-s_2+im},
     1.55/1.25/{s_2+im},
    -1.55/-1.25/{-s_2-im},
     1.55/-1.25/{s_2-im}
  }{
    \draw[line width=.9pt]
      (\x-.065,\y-.065) -- (\x+.065,\y+.065)
      (\x-.065,\y+.065) -- (\x+.065,\y-.065);
    \node[below=5pt,font=\small] at (\x,\y) {$\lab$};
  }
}

\sectionthreelayoutmark{\resizebox{.98\linewidth}{!}{\begin{tikzpicture}[
  x=1.1cm,y=1.1cm,
  >=Stealth,
  axis/.style={->,thin,black!55},
  route/.style={line width=.9pt},
  midwayarrow/.style={
    postaction={decorate},
    decoration={
      markings,
      mark=at position .48 with{\arrow{Stealth}}
    }
  },
  looparrows/.style={
    postaction={decorate},
    decoration={
      markings,
      mark=at position .15 with{\arrow{Stealth}},
      mark=at position .66 with{\arrow{Stealth}}
    }
  },
  endpoint/.style={
    align=center,
    inner sep=2pt,
    font=\small
  }
]

\begin{scope}
  \planeaxes{-2.35}{5.05}
  \branchpoints

  \draw[route,outerblue,->]
    (4.5,0)
    arc[start angle=0,end angle=90,radius=4.5];

  \node[endpoint,outerblue,anchor=east] at (-.16,4.5)
    {$(1,2)_{\scriptscriptstyle\sqrt{u}}$\\[4pt]
     $\operatorname{Im}\eta_\pm=\mp\pi$};

  \draw[route,looporange,midwayarrow]
    (4.5,0)
    .. controls (4.5,2.0) and (2.8,2.15)
    .. (1.55,2.15);

  \draw[route,looporange,looparrows]
    (1.55,2.15)
    arc[start angle=90,end angle=450,radius=.9];

  \node[font=\small,text=looporange] at (1.55,2.52)
    {winding $n$};

  \draw[route,looporange,->]
    (1.55,.35)
    .. controls (2.0,.35) and (2.65,.37)
    .. (2.65,0);

  \node[endpoint,looporange,anchor=north] at (2.65,-.16)
    {$(n,n+1)$\\[4pt]
     $\operatorname{Im}\eta_\pm=\mp n\pi$};

  \fill (4.5,0) circle[radius=2pt];

  \node[endpoint,anchor=north] at (4.65,-.16)
    {$(0,1)$\\[4pt]
     $\operatorname{Im}\eta_\pm=0$};
\end{scope}

\begin{scope}[xshift=11cm]
  \planeaxes{-2.65}{3.15}
  \branchpoints

  \draw[route,contourpurple,midwayarrow]
    (3.3,0)
    .. controls (2.4,-.25) and (-.5,-2.15)
    .. (-1.55,-2.15);

  \draw[route,contourpurple,midwayarrow]
    (-1.55,-2.15)
    arc[start angle=-90,end angle=-270,radius=.9];

  \draw[route,contourpurple,midwayarrow]
    (-1.55,-.35)
    .. controls (-.4,-.35) and (2.45,-.1)
    .. (2.45,1.25);

  \draw[route,contourpurple,looparrows]
    (2.45,1.25)
    arc[start angle=0,end angle=360,radius=.9];

  \node[font=\small,text=contourpurple] at (1.55,2.52)
    {$(n-1)$ times};

  \draw[route,contourpurple,->]
    (2.45,1.25)
    .. controls (2.45,2.8) and (4.5,2.8)
    .. (4.5,0);

  \node[endpoint,contourpurple,anchor=north] at (4.5,-.16)
    {$(n,n-1)$\\[4pt]
     $\operatorname{Im}\eta_\pm=\mp(n-2)\pi$};

  \fill (3.3,0) circle[radius=2pt];

  \node[endpoint,anchor=south] at (3.35,.12)
    {$(0,1)$\\[4pt]
     $\operatorname{Im}\eta_\pm=0$};
\end{scope}

\end{tikzpicture}}}
\caption{Different solutions are connected by continuations around branch points. This figure shows how to obtain a class of solutions starting from $(0,1)$ Euclidean space solution.} 
\label{fig:solution_continuation}
\end{figure}

The final constraint we place on the contour is that it is the analytic continuation of the $(0,1)$ contour, namely that of the Euclidean disk. To see that this possible, consider the equations of motion recast in logarithms
\begin{align}
    &us_1 = 2\pi (1-n) - i \ln {A_{++} A_{--} \over A_{+-}A_{-+}}, \\
    &(\beta - u)s_2 = 2\pi k - i \ln {A_{++}A_{-+}\over A_{+-}A_{--}} .
\end{align}
where $A_{\pm\pm} \equiv s_2 \pm s_1 \pm i m$. The integers $n,k$ can be shifted to new  values by appropriate $2\pi$ rotations of $A_{\pm \pm}$ around zero. The effects of these rotations on the contour follow from the location of the poles of \eqref{eq:theta1_int} and $\eqref{eq:theta2_int}$,
\begin{align}
    \eta^{(1)}_{\theta_1} = -\eta^{(2)}_{\theta_1} = &{1 \over 2}\ln {A_{++} A_{--} \over A_{+-}A_{-+}}  + i \pi n+ 2\pi i l,\\
     \eta^{(1)}_{\theta_2} = - \eta^{(1)}_{\theta_2}  =  &i \pi(1 - k) - {1 \over 2}\ln {A_{++} A_{-+} \over A_{+-}A_{--}}+ 2\pi i k,
\end{align}
for any integer $l$. And finally the endpoints are
\begin{align}
    \eta_\pm = \mp {1 \over 2}\ln  \left[ A_{++}A_{--}A_{+-}A_{-+}\right] + ...
\end{align}
plus terms that don't depend on $s_{1,2}$. The last two expressions show that rotations of $A_{\pm \pm}$ can change the shape of the contour. Figure \ref{fig:solution_continuation} summarizes the paths in the $s_1$ plane.

{\bf \flushleft The spacetime description:} Now we implement the constraints to assign a spacetime interpretation to each solution. The task is to find an analytic continuation to determine the appropriate $\eta$ contour. This is summarized in figure \ref{fig:solution_continuation}. The profiles of $\chi_{b_1},\chi_{b_2}$ along this contour determine the locations of the boundaries on either side of the matter particle, while the dilaton at the matter particle $\phi = \phi_r Q \cosh \eta$ determines the particle's trajectory. We will think of these three numbers as specifying the three locations on a ``Cauchy slice'' at global time $\eta$.\footnote{This is an interpretation. These will be complex spacetimes so the appropriate choice of slicing is unclear.}

\FloatBarrier
\Needspace{12\baselineskip}
\subsection*{\centering \underline{\bf   $\bf (0,1)$}}
We start with the ordinary Euclidean correlator with $u > 0$. The $\eta$ contour is simply the entire real axis:
\begin{figure}[H]
\centering
\definecolor{contourblue}{HTML}{2563A6}

\sectionthreelayoutmark{\resizebox{.52\linewidth}{!}{\begin{tikzpicture}[
  x=1cm,y=.8cm,
  >=Stealth,
  axis/.style={->,thin,black!50},
  polelabel/.style={
    anchor=west,
    font=\small,
    inner sep=2pt
  },
  contour/.style={
    contourblue,
    line width=1.1pt,
    postaction={decorate},
    decoration={
      markings,
      mark=at position .26 with{\arrow{Stealth}},
      mark=at position .74 with{\arrow{Stealth}}
    }
  }
]

\draw[axis] (-3.7,0) -- (3.7,0)
  node[right,black] {$\operatorname{Re}\eta$};

\draw[axis] (0,-3.05) -- (0,3.05)
  node[above,black] {$\operatorname{Im}\eta$};

\draw[contour] (-3,0) -- (3,0);

\fill[contourblue]
  (-3,0) circle[radius=1.6pt]
  (3,0) circle[radius=1.6pt];

\node[below=5pt,text=contourblue] at (-3,0)
  {$\eta_-$};
\node[below=5pt,text=contourblue] at (3,0)
  {$\eta_+$};
\node[above=5pt,text=contourblue] at (-1.55,0)
  {$\mathcal C_{(0,1)}$};

\foreach \y in {
  2.501966466,.468988804,-.468988804,-2.501966466
}{
  \draw[black,line width=.9pt]
    (-.06,\y-.075) -- (.06,\y+.075)
    (-.06,\y+.075) -- (.06,\y-.075);
}

\node[polelabel] at (.18,2.501966466)
  {$\eta^{+}_{\theta_1},\,\mathrm{Res}=-i$};

\node[polelabel] at (.18,.468988804)
  {$\eta^{+}_{\theta_2},\,\mathrm{Res}=-i$};

\node[polelabel] at (.18,-.468988804)
  {$\eta^{-}_{\theta_2},\,\mathrm{Res}=+i$};

\node[polelabel] at (.18,-2.501966466)
  {$\eta^{-}_{\theta_1},\,\mathrm{Res}=+i$};

\end{tikzpicture}}}
\caption{$\eta$ contour for $(0,1)$}
\end{figure}
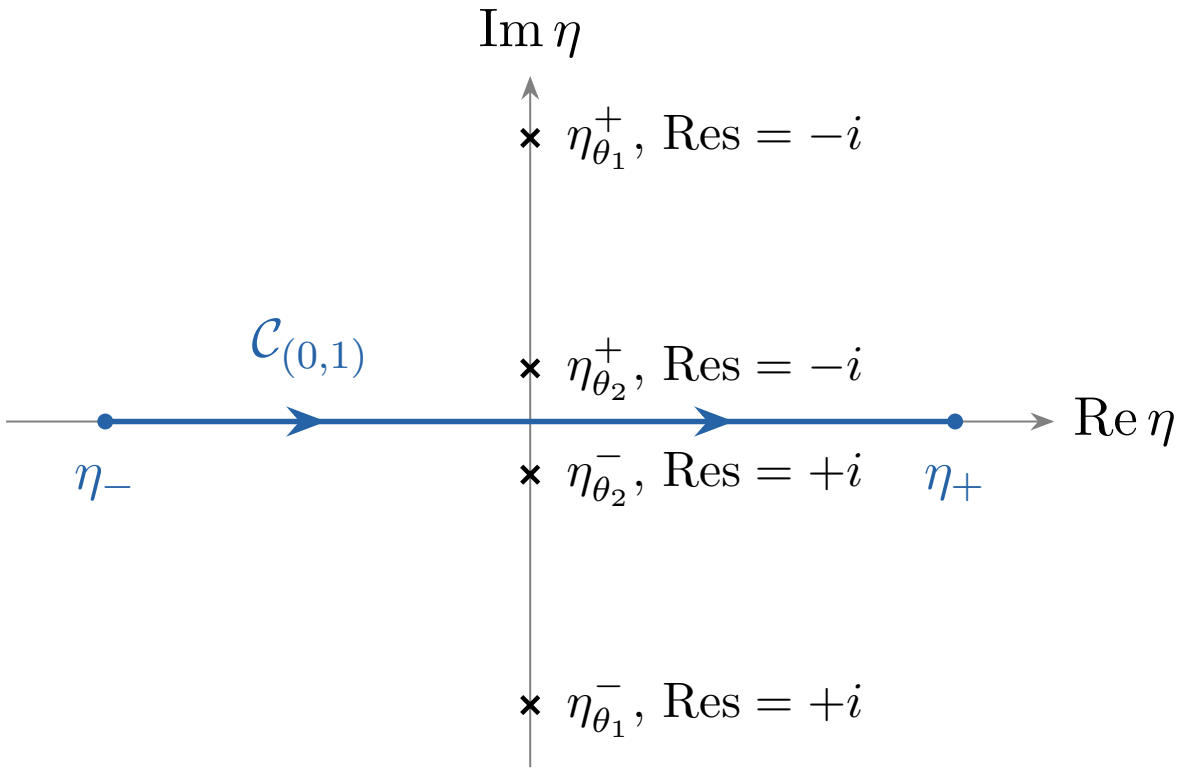\par

Hence, both the dilaton and the trajectory of the boundary particle remain real. The dilaton also has a minimum positive value at the turning point.

\FloatBarrier
\Needspace{12\baselineskip}
\subsection*{\centering \underline{\bf $\bf (1,2)_{\scriptscriptstyle{\sqrt{u}}}$}}
As we rotate $u$ by $-\pi$, the $(0,1)$ saddle rotates to the $(1,2)_{\sqrt{u}}$ saddle. We now discuss its spacetime interpretation. Its $\eta$ contour is
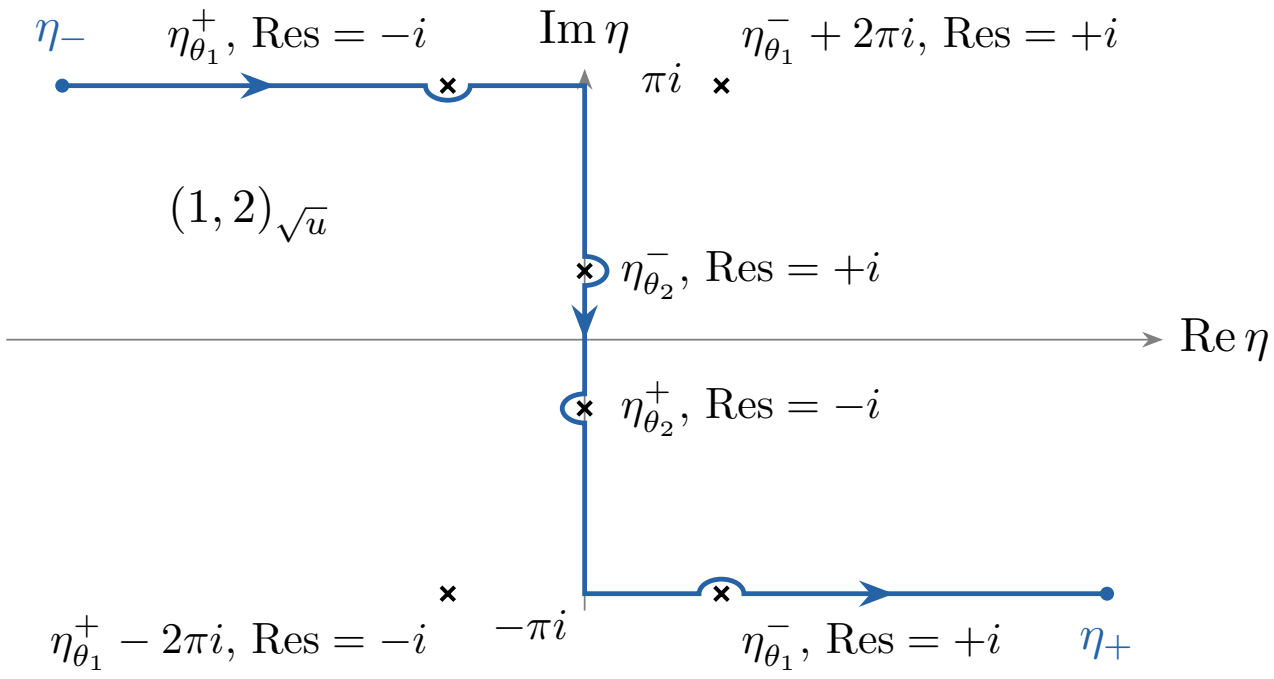
\begin{figure}[H]
\centering
\definecolor{contourblue}{HTML}{2563A6}

\def\EtaAxes{\draw[axis] (-4.65,0) -- (4.65,0)
    node[right,black] {$\operatorname{Re}\eta$};
  \draw[axis] (0,-3.35) -- (0,3.35)
    node[above,black] {$\operatorname{Im}\eta$};
  \node[anchor=west,font=\small] at (.32,{\Pi+.10})
    {$\pi i$};
  \node[below left,font=\small] at (0,-\Pi)
    {$-\pi i$};
}

\def\EtaEnds{\fill[contourblue]
    (-4.2,\Pi) circle[radius=1.6pt]
    (4.2,-\Pi) circle[radius=1.6pt];
  \node[above=4pt,text=contourblue] at (-4.2,\Pi)
    {$\eta_-$};
  \node[below=4pt,text=contourblue] at (4.2,-\Pi)
    {$\eta_+$};
}

\def\EtaPole#1#2{\draw[black,line width=.9pt]
    ({#1-.055},{#2-.085}) -- ({#1+.055},{#2+.085})
    ({#1-.055},{#2+.085}) -- ({#1+.055},{#2-.085});
}

\sectionthreelayoutmark{\resizebox{.56\linewidth}{!}{\begin{tikzpicture}[
  x=1cm,y=.65cm,
  >=Stealth,
  axis/.style={->,thin,black!50},
  polelabel/.style={font=\small,inner sep=1pt},
  contour/.style={
    contourblue,line width=1.1pt,
    postaction={decorate},
    decoration={
      markings,
      mark=at position .13 with{\arrow{Stealth}},
      mark=at position .50 with{\arrow{Stealth}},
      mark=at position .87 with{\arrow{Stealth}}
    }
  }
]
\def\Pi{3.141592654}
\def\r{.18}

\begin{scope}
  \def\h{1.1}
  \def\b{.85}
  \EtaAxes

  \node at (-2.7,1.55) {$(1,2)_{\sqrt{u}}$};

  \draw[contour]
    (-4.2,\Pi) -- ({-\h-\r},\Pi)
    arc[start angle=180,end angle=360,radius=\r]
    -- (0,\Pi) -- (0,{\b+\r})
    arc[start angle=90,end angle=-90,radius=\r]
    -- (0,{-\b+\r})
    arc[start angle=90,end angle=270,radius=\r]
    -- (0,-\Pi) -- ({\h-\r},-\Pi)
    arc[start angle=180,end angle=0,radius=\r]
    -- (4.2,-\Pi);

  \foreach \x/\y in {
    -\h/\Pi,\h/\Pi,-\h/-\Pi,\h/-\Pi,0/\b,0/-\b
  }{
    \EtaPole{\x}{\y}
  }

  \node[polelabel,anchor=south east]
    at ({-\h-.12},{\Pi+.20})
    {$\eta^+_{\theta_1},\,\mathrm{Res}=-i$};

  \node[polelabel,anchor=south west]
    at ({\h+.12},{\Pi+.20})
    {$\eta^-_{\theta_1}+2\pi i,\,\mathrm{Res}=+i$};

  \node[polelabel,anchor=north east]
    at ({-\h-.12},{-\Pi-.20})
    {$\eta^+_{\theta_1}-2\pi i,\,\mathrm{Res}=-i$};

  \node[polelabel,anchor=north west]
    at ({\h+.12},{-\Pi-.20})
    {$\eta^-_{\theta_1},\,\mathrm{Res}=+i$};

  \node[polelabel,anchor=west] at (.25,\b)
    {$\eta^-_{\theta_2},\,\mathrm{Res}=+i$};

  \node[polelabel,anchor=west] at (.25,-\b)
    {$\eta^+_{\theta_2},\,\mathrm{Res}=-i$};

  \EtaEnds
\end{scope}

\end{tikzpicture}}}
\caption{$\eta$ contour for the $(1,2)_{\sqrt{u}}$ case.}
\end{figure}
{\flushleft The contour's descent by $2\pi i$ is responsible for the phase $e^{2\pi i \Delta}$, representing the negative Lorentzian time evolution of the particle. Note that rotating $u$ by $+\pi$ generates positive Lorentzian evolution. We plot the thermal coordinate angles $\alpha_{i}$ and the global spatial coordinate $\chi_{b_i}$ (more precisely, the renormalized coordinate $\widehat{\chi}_i$) for the boundary particles:}
\begin{figure}[H]
\centering
    \sectionthreeprofilepair{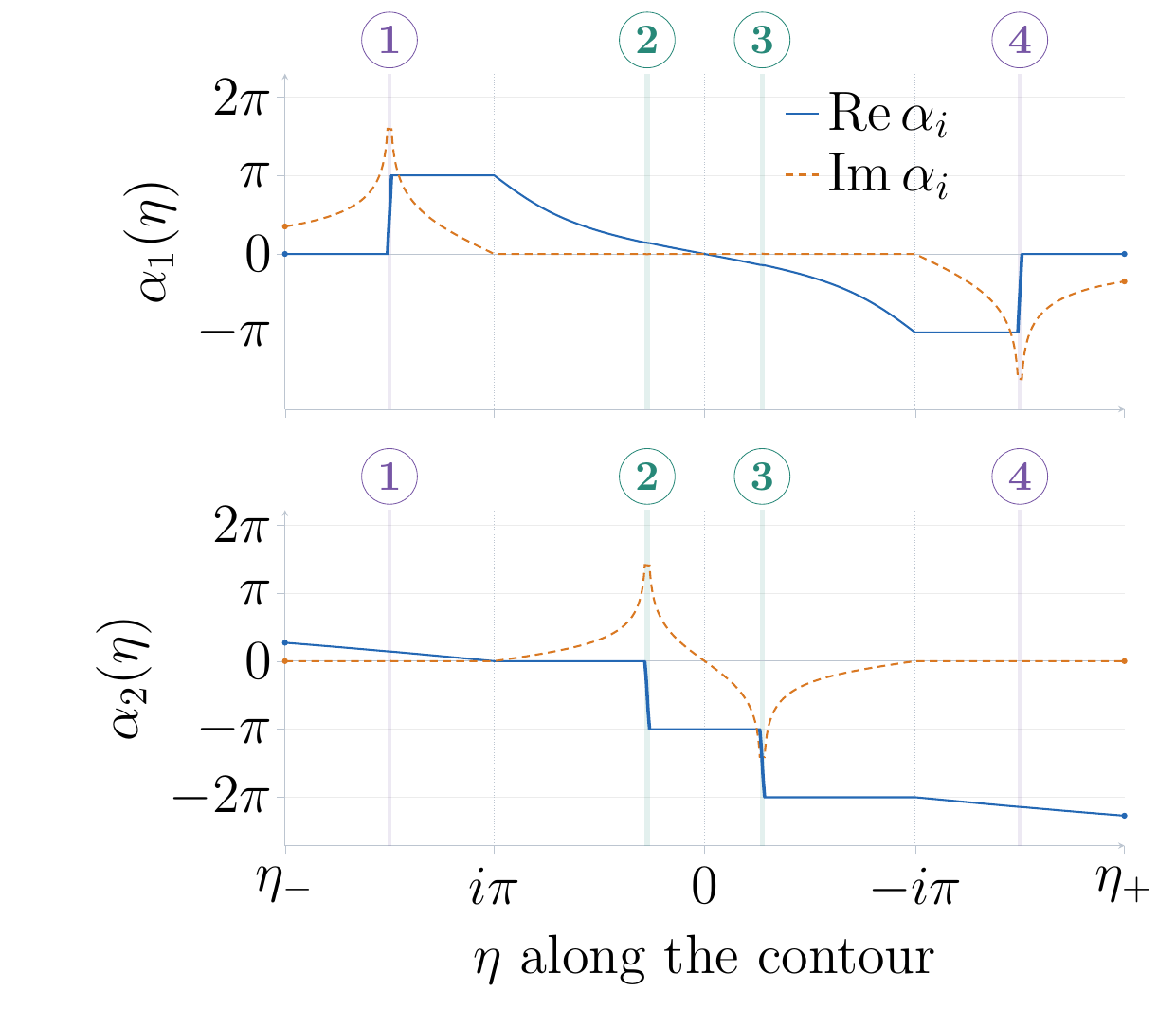}{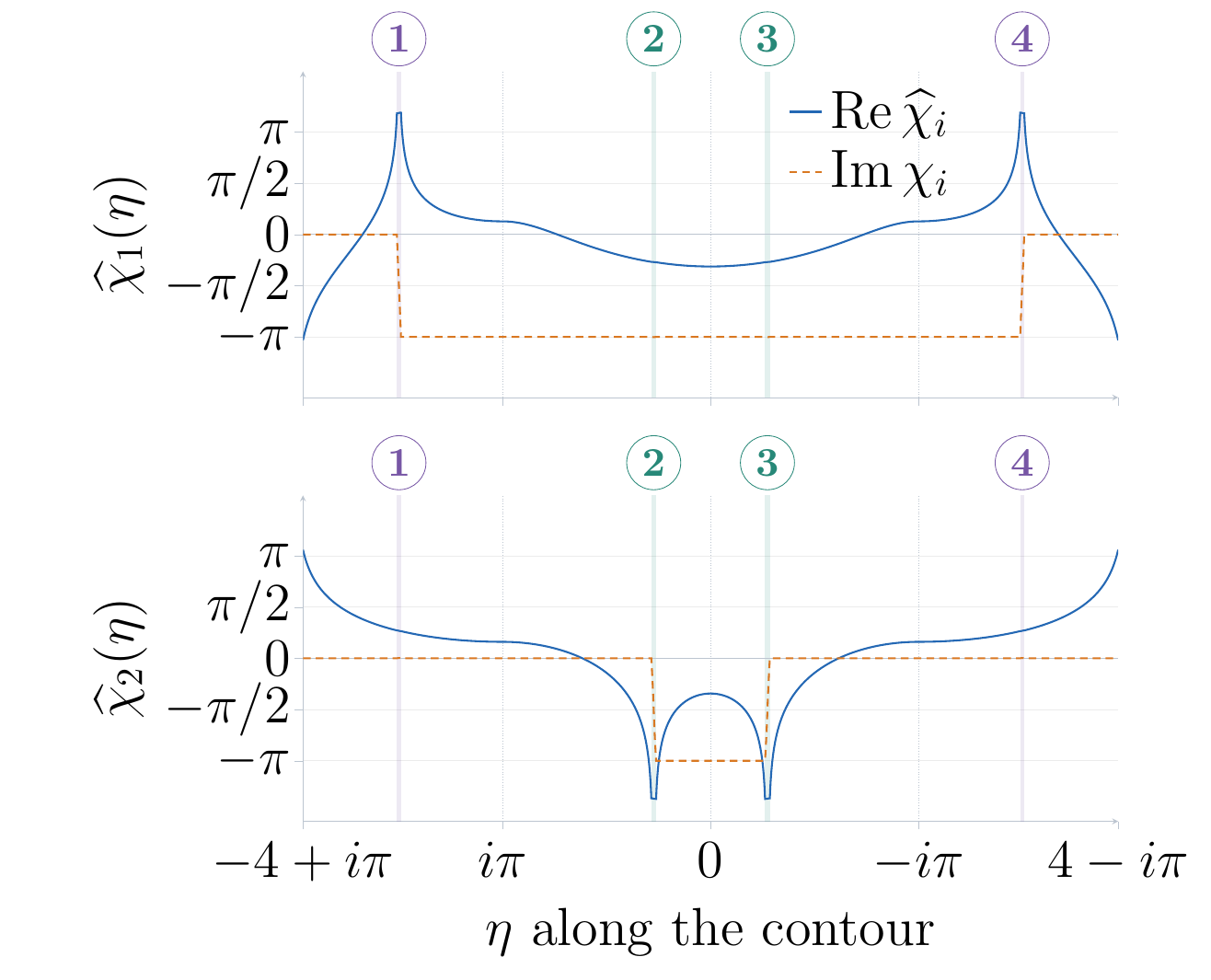}
    \caption{The profiles of the thermal angles $\alpha_1$(top left), $\alpha_2$(bottom left), and global spatial coordinates $\widehat{\chi}_{1}$(top right) and  $\widehat{\chi}_{2}$(bottom right). The numbered shaded regions correspond to the four poles encountered by the contour in the numbered order.}
    \label{fig:alpha_chi_su}
\end{figure}
{\flushleft Both $\alpha_i$ and $\widehat{\chi}_{i}$ diverge logarithmically at their associated poles. The shaded regions are the detours around them. A diverging $\chi_{b_i}$ means the boundary particle approaches the asymptotic AdS boundary. The figure shows that after the detour it retreats from it.}

The spacetime signature depends on the orientation of the $\eta$ contour; it is Euclidean in the horizontal segments, Lorentzian in the vertical ones, and complex along the detours. This naively conflicts with the fact that $\dot{\alpha}_1$ is imaginary on both horizontal contours. The resolution of this discrepancy is to consider the solution in thermal coordinates
\begin{align}
    d\rho^2 + \sinh^2\rho \, d\alpha_1^2, \quad \phi = \phi_r s_1 \cosh \rho
\end{align}
and to recall that $s_1$ is imaginary. Therefore to maintain the dilaton boundary condition, the boundary must be at $\rho \to i \pi/2 + \infty$, where we have $g_{\alpha_1 \alpha_1} < 0$.  Therefore, $g_{\alpha_1 \alpha_1} d\alpha^2_1 >0$ along imaginary the $\alpha_1$ axis. On the other boundary, both $s_2$ and $\dot{\alpha}_2$ are real. The structure of spacetime we deduce is shown in figure \ref{fig:spacetime_su}:
\begin{figure}[!htbp]
\centering
    \sectionthreelayoutmark{\includegraphics[width=.70\linewidth]{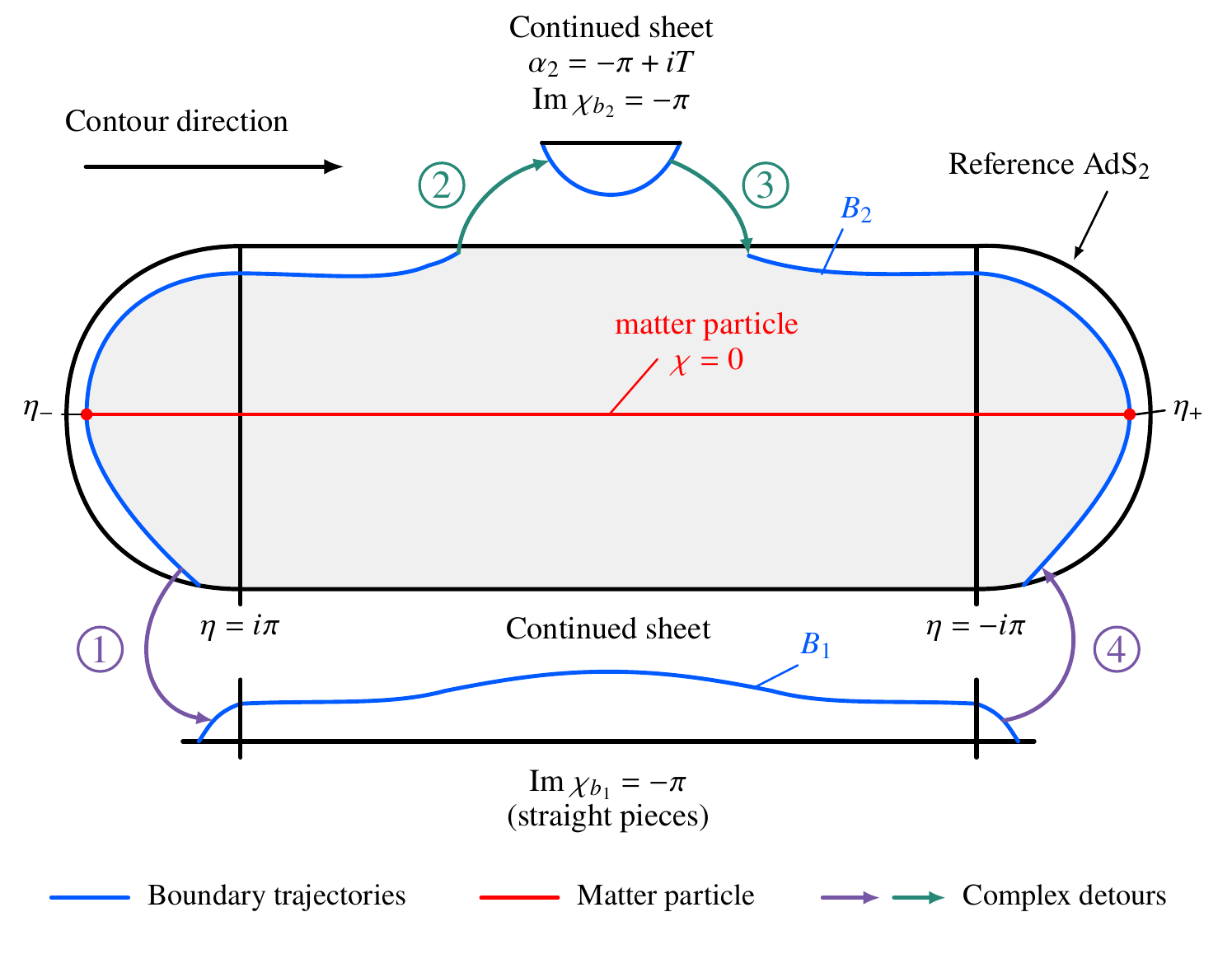}}
    \caption{The spacetime interpretation of the $(1,2)_{\sqrt{u}}$ solution. The numbered arrows correspond to the numbered shaded regions in figure \ref{fig:alpha_chi_su}. The boundary particles are shown to jump between sheets.}
    \label{fig:spacetime_su}
\end{figure}

{\flushleft Another consequence of the imaginary $s_1$ is that the energy is negative, therefore the boundary particle trajectory behaves like one side of the eternal traversable wormhole \cite{Maldacena:2018lmt}. This remains true on any sheet.}

We see no indication that the matter particle  also jumps to the other sheets. This is informed by the dilaton profile along the matter particle which looks like:
\FloatBarrier
\begin{figure}[H]
\centering
    \sectionthreelayoutmark{\includegraphics[height=.30\linewidth]{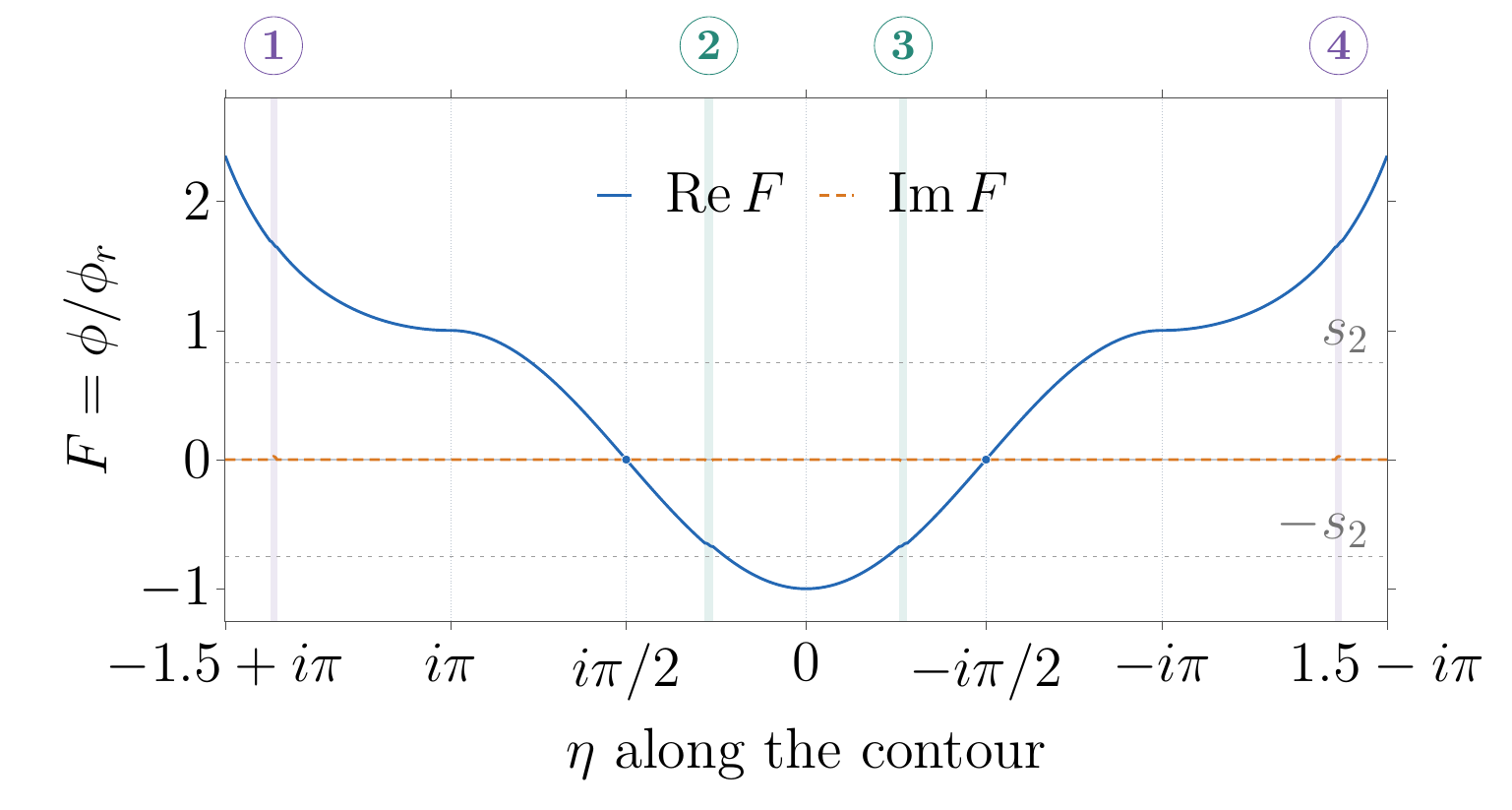}}
    \caption{The profile of the normalized dilaton along the matter particle dips below it's $s_2$ outer and inner horizon values (dashed horizontal lines), and can go arbitrarily negative at the turning point.}
    \label{fig:dilaton_su}
\end{figure}
{\flushleft There is temporary complexification along the detours, but the dilaton profile goes back to the expected profile from standard JT black holes and their continuations. We also see that the dilaton value at the turning point can go arbitrarily negative as $u$ approaches  $0^-$.} More explicitly, the dilaton at the minimum goes as $\phi = -2 \phi_r/|u|$. Also, we should emphasize that we do not have a physical principle that picks out our chosen $\eta$ contour from those that are homologous to it, and the particle's trajectory can look very different for different choices.

\FloatBarrier
\Needspace{12\baselineskip}
\subsection*{\centering \underline{\bf $\bf  (n,n+1)$:}}
The spacetime interpretation of the $(n,n+1)$ family is less exotic than the previous case. We will analyze two representatives of this class. We will focus here on $(1,2)_u$ and place in  appendix \ref{app:large_figs} the figures describing the $(3,4)$ case. The $\eta$ contour of $(1,2)_u$ is
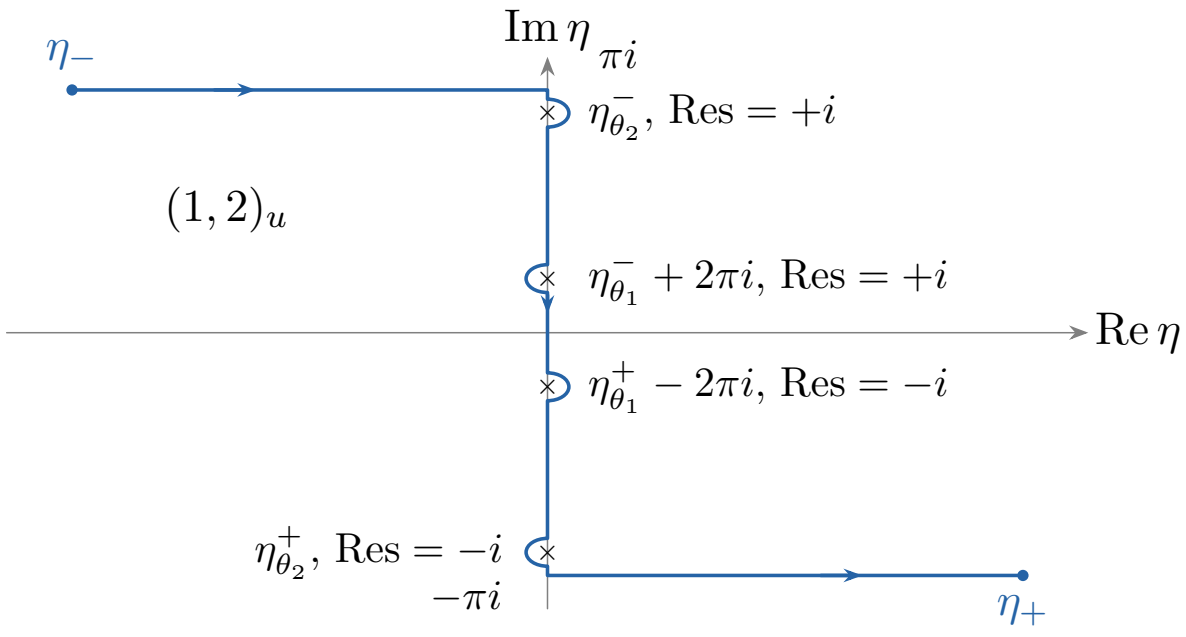
\begin{figure}[H]
\centering
\sectionthreelayoutmark{\resizebox{.56\linewidth}{!}{\begingroup\def\etaFigureScale{1}\definecolor{contourblue}{HTML}{2563A6}\begin{tikzpicture}[x=1cm,y=0.65cm,>=Stealth,
  line cap=round,line join=round,
  axis/.style={->,black!50,line width=.36pt},
  contour/.style={contourblue,line width=.85pt},
  direction/.style={contourblue,line width=.85pt,-{Stealth[length=4.5pt,width=3.2pt]}},
  pole/.style={font=\fontsize{6}{7}\selectfont,inner sep=0pt},
  polelabel/.style={font=\small,inner sep=.7pt},
  every node/.style={inner sep=1.5pt}]
\begin{scope}[scale=\etaFigureScale,transform shape]
\draw[axis] (-4.55,0) -- (4.55,0) node[right,black] {$\operatorname{Re}\eta$};
\draw[axis] (0,-3.5715926535898) -- (0,3.5715926535898) node[above,black] {$\operatorname{Im}\eta$};
\node[anchor=west,font=\small] at (0.37,3.6015926535898) {$\pi i$};
\node[anchor=east,font=\small] at (-0.32,-3.4215926535898) {$-\pi i$};
\node[] at (-2.7,1.6) {$(1,2)_u$};
\draw[contour] (-4,3.1415926535898)
  -- (0,3.1415926535898)
  -- (0,3.0215926535898)
  arc[start angle=90,end angle=-90,radius=0.18]
  -- (0,0.88)
  arc[start angle=90,end angle=270,radius=0.18]
  -- (0,-0.52)
  arc[start angle=90,end angle=-90,radius=0.18]
  -- (0,-2.6615926535898)
  arc[start angle=90,end angle=270,radius=0.18]
  -- (0,-3.1415926535898)
  -- (4,-3.1415926535898);
\draw[direction] (-2.8,3.1415926535898) -- (-2.45,3.1415926535898);
\draw[direction] (2.3,-3.1415926535898) -- (2.65,-3.1415926535898);
\draw[direction] (0,0.49) -- (0,0.24);
\node[pole] at (0,2.8415926535898) {$\times$};
\node[polelabel,anchor=west] at (0.31,2.8415926535898) {$\eta_{\theta_2}^{-},\,\mathrm{Res}=+i$};
\node[pole] at (0,0.7) {$\times$};
\node[polelabel,anchor=west] at (0.31,0.7) {$\eta_{\theta_1}^{-}+2\pi i,\,\mathrm{Res}=+i$};
\node[pole] at (0,-0.7) {$\times$};
\node[polelabel,anchor=west] at (0.31,-0.7) {$\eta_{\theta_1}^{+}-2\pi i,\,\mathrm{Res}=-i$};
\node[pole] at (0,-2.8415926535898) {$\times$};
\node[polelabel,anchor=east] at (-0.34,-2.8415926535898) {$\eta_{\theta_2}^{+},\,\mathrm{Res}=-i$};
\fill[contourblue] (-4,3.1415926535898) circle[radius=1.35pt];
\node[above=3pt,text=contourblue] at (-4,3.1415926535898) {$\eta_-$};
\fill[contourblue] (4,-3.1415926535898) circle[radius=1.35pt];
\node[below=3pt,text=contourblue] at (4,-3.1415926535898) {$\eta_+$};
\end{scope}
\path let \p1=(current bounding box.west), \p2=(current bounding box.east),
          \n1={max(abs(\x1),abs(\x2))} in (-\n1,0) -- (\n1,0);
\end{tikzpicture}\endgroup}}
\caption{The $\eta$ contour for the $(1,2)_u$ saddle.}
\label{fig:eta-12u}
\end{figure}

{\flushleft We checked that this contour arises from the continuation described in figure \ref{fig:solution_continuation}.} A new feature here is that all the poles/branch points are along the imaginary axis, which means they all occur in Lorentzian time. The profiles of the thermal angles and boundary coordinate along this contour are
\begin{figure}[H]
\centering
    \sectionthreeprofilepair{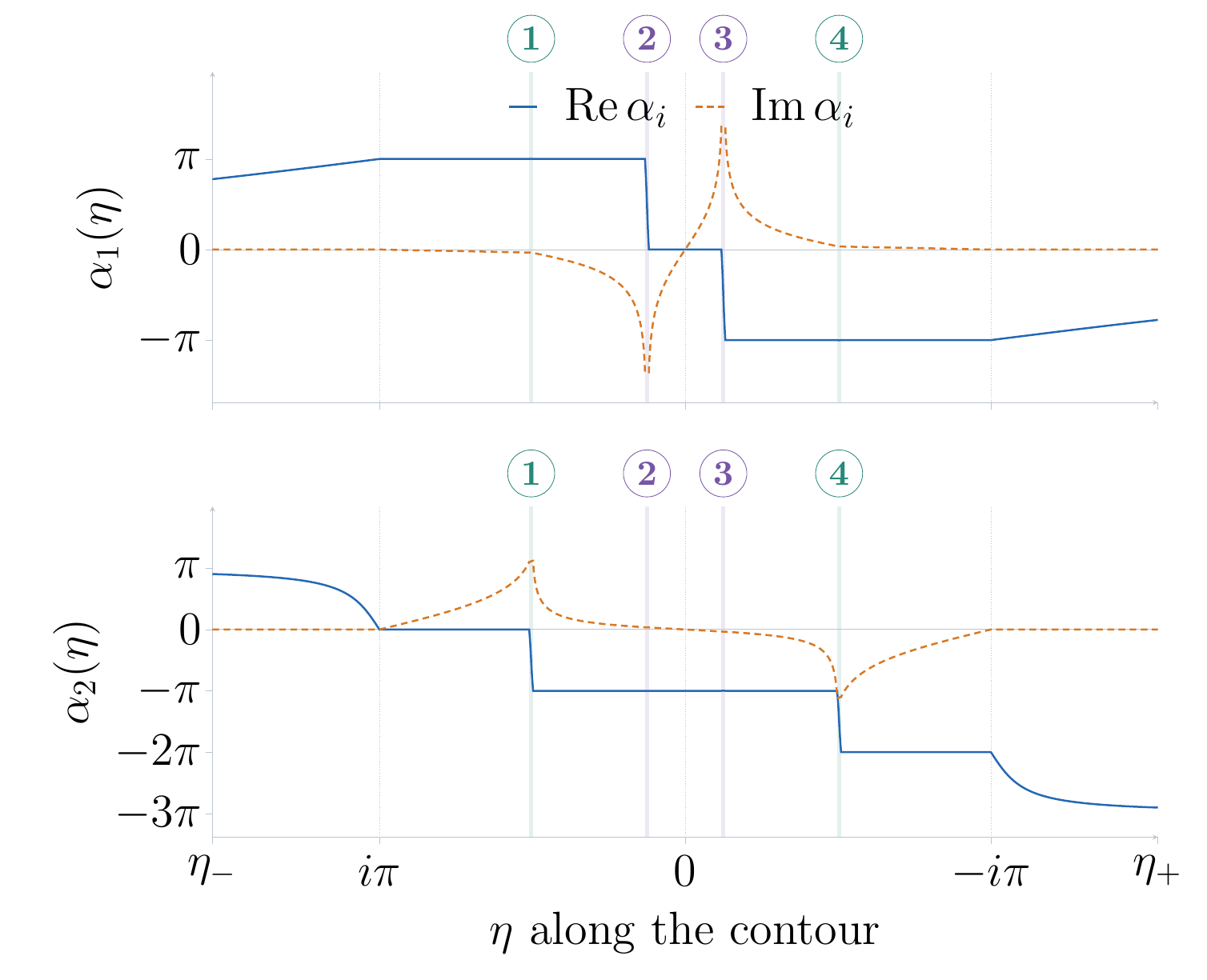}{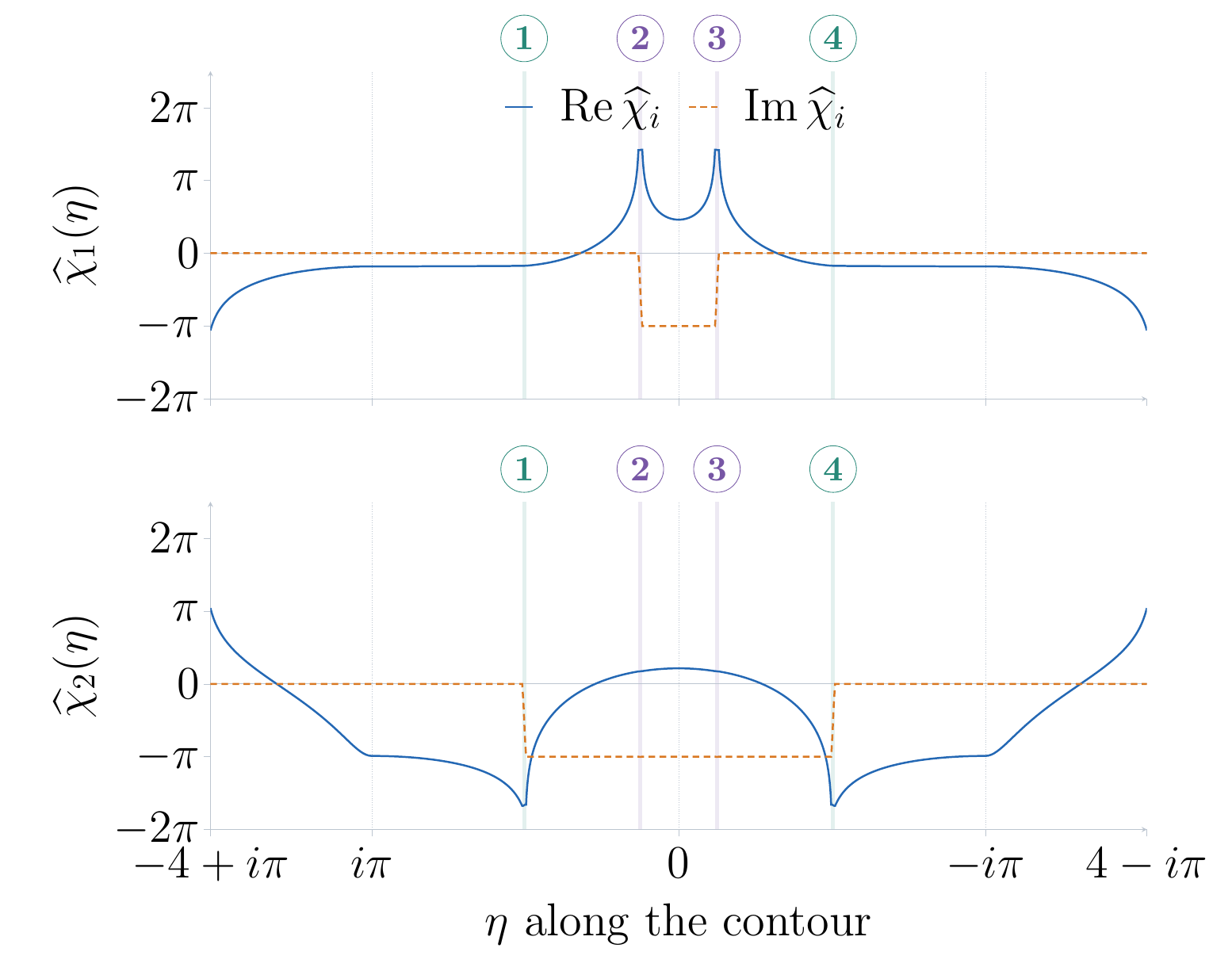}
    \caption{The profile plots of $\alpha_1$(top left), $\alpha_2$(bottom left), and global spatial coordinates $\widehat{\chi}_{1}$(top right) and  $\widehat{\chi}_{2}$(bottom right). The numbers represent the order along the $\eta$ contour.}
    \label{fig:alpha_chi_12}
\end{figure}

{\flushleft In all regions, we find that the boundary trajectory is the same as a thermal state.} The resulting spacetime picture is

{\flushleft The particle accumulates its phase throughout the evolution with no cancellations since Im$[\eta]$ monotically decreases along the contour.} Similar to the previous case, the particle can get arbitrarily close to $\phi \to -\infty$. The profile of the dilaton is
\begin{figure}[H]
\centering
    \sectionthreelayoutmark{\includegraphics[height=.30\linewidth]{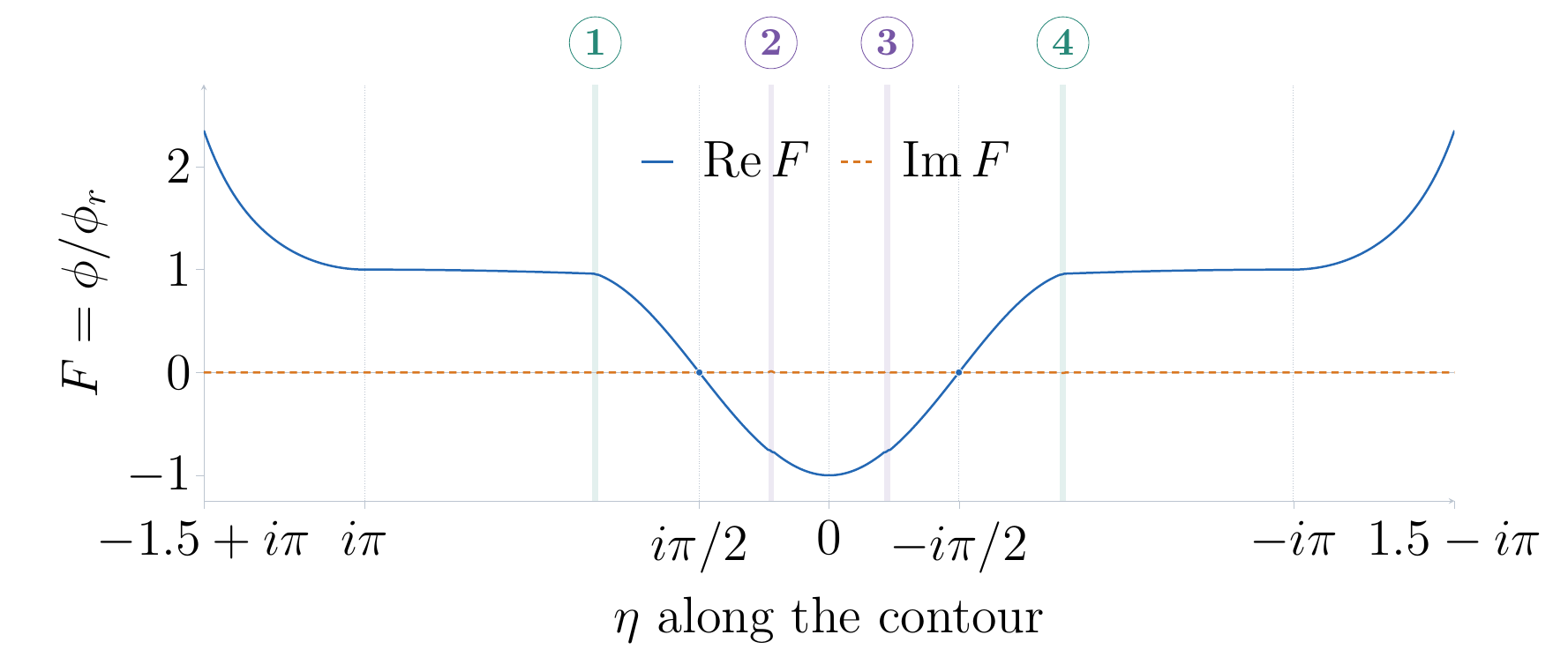}}
    \caption{The dilaton profile along the particle for $(1,2)_u$.}
    \label{fig:dilaton_12}
\end{figure}

{\flushleft The dilaton at the turning point diverges faster than} in the $(1,2)_{\sqrt{u}}$ case and goes like $\phi \sim -1/|u|^2$.

\FloatBarrier
\Needspace{12\baselineskip}
\subsection*{\centering \underline{\bf  $\bf (n,n-1)$:}}

This family of solutions is where the saddle of the $s_2$ integral is supported by the negative exponential in the density of states. We focus here on the case of $(2,1)$ and present some figures for $(3,2)$ in appendix \ref{app:large_figs}. A novel feature is that the $\eta$ contour develops folds:
\begin{figure}[H]
\centering
\sectionthreelayoutmark{\resizebox{.56\linewidth}{!}{\begingroup\def\etaFigureScale{1}\definecolor{contourblue}{HTML}{2563A6}\begin{tikzpicture}[x=1cm,y=0.74cm,>=Stealth,
  line cap=round,line join=round,
  axis/.style={->,black!50,line width=.36pt},
  contour/.style={contourblue,line width=.85pt},
  direction/.style={contourblue,line width=.85pt,-{Stealth[length=4.5pt,width=3.2pt]}},
  pole/.style={font=\fontsize{6}{7}\selectfont,inner sep=0pt},
  polelabel/.style={font=\small,inner sep=.7pt},
  every node/.style={inner sep=1.5pt}]
\begin{scope}[scale=\etaFigureScale,transform shape]
\draw[axis] (-4.55,0) -- (4.55,0) node[right,black] {$\operatorname{Re}\eta$};
\draw[axis] (0,-3.1615926535898) -- (0,3.1615926535898) node[above,black] {$\operatorname{Im}\eta$};
\node[] at (-2.7,1.44) {$(2,1)$};
\draw[contour] (-4,0)
  -- (-0.18,0)
  -- (-0.18,0.09)
  arc[start angle=-90,end angle=-270,radius=0.21]
  -- (-0.18,2.2015926535898)
  arc[start angle=-126.86989764584,end angle=-461.53695903282,radius=0.3]
  -- (-0.06,0.43)
  arc[start angle=90,end angle=270,radius=0.13]
  -- (-0.06,0)
  -- (0.06,0)
  -- (0.06,-0.17)
  arc[start angle=450,end angle=270,radius=0.13]
  -- (0.06,-2.1476538844558)
  arc[start angle=-281.53695903282,end angle=53.130102354156,radius=0.3]
  -- (0.18,-0.51)
  arc[start angle=-90,end angle=90,radius=0.21]
  -- (0.18,-0)
  -- (4,0);
\draw[direction] (-2.8,0) -- (-2.45,0);
\draw[direction] (2.3,-0) -- (2.65,-0);
\draw[direction] (0.18,-1.13) -- (0.18,-1.47);
\draw[direction] (0.06,-1.91) -- (0.06,-1.57);
\draw[direction] (-0.18,1.13) -- (-0.18,1.47);
\draw[direction] (-0.06,1.91) -- (-0.06,1.57);
\node[pole] at (0,2.4415926535898) {$\times$};
\node[polelabel,anchor=west] at (0.55,2.4415926535898) {$\eta_{\theta_1}^{+}-2\pi i,\,\mathrm{Res}=-i$};
\node[pole] at (0,0.3) {$\times$};
\node[polelabel,anchor=west] at (0.55,0.47) {$\eta_{\theta_2}^{+},\,\mathrm{Res}=-i$};
\node[pole] at (0,-0.3) {$\times$};
\node[polelabel,anchor=west] at (0.55,-0.47) {$\eta_{\theta_2}^{-},\,\mathrm{Res}=+i$};
\node[pole] at (0,-2.4415926535898) {$\times$};
\node[polelabel,anchor=west] at (0.55,-2.4415926535898) {$\eta_{\theta_1}^{-}+2\pi i,\,\mathrm{Res}=+i$};
\fill[contourblue] (-4,0) circle[radius=1.35pt];
\node[above=3pt,text=contourblue] at (-4,0) {$\eta_-$};
\fill[contourblue] (4,0) circle[radius=1.35pt];
\node[below=3pt,text=contourblue] at (4,0) {$\eta_+$};
\end{scope}
\path let \p1=(current bounding box.west), \p2=(current bounding box.east),
          \n1={max(abs(\x1),abs(\x2))} in (-\n1,0) -- (\n1,0);
\end{tikzpicture}\endgroup}}
\caption{The $\eta$ contour for the $(2,1)$ saddle.}
\label{fig:eta-21}
\end{figure}
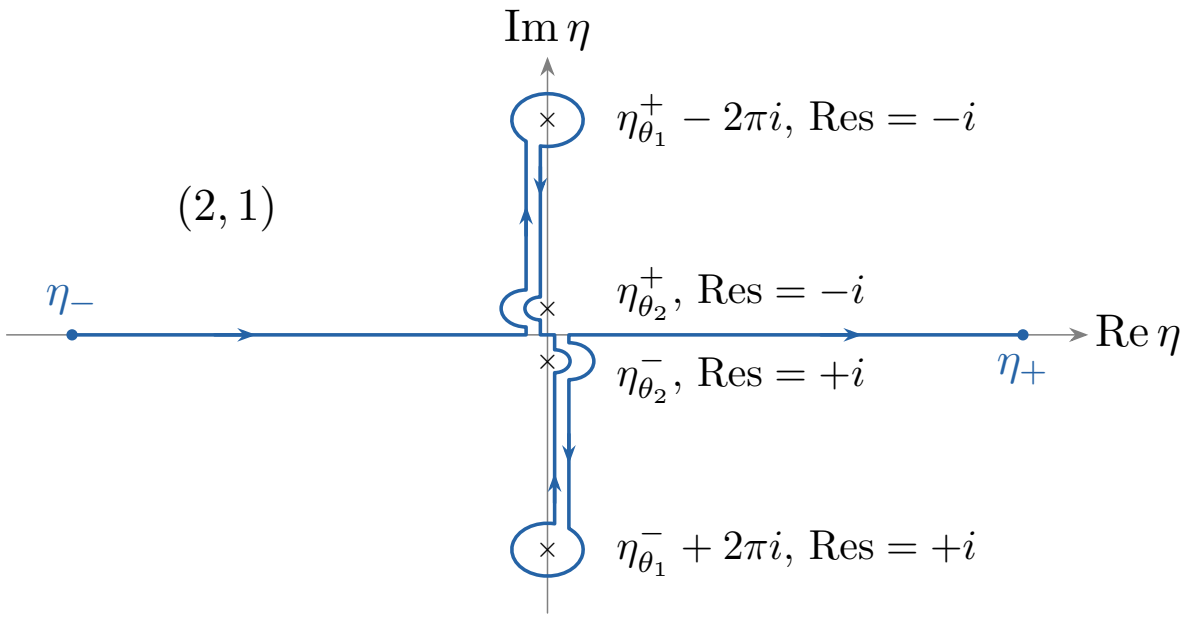

{\flushleft We} take the vertical part of the contour to be right on the imaginary axis, modulo the detours. This contour is homologous to the disconnected contour comprised of the real line plus the two pole contributions at $\eta^\pm_{\theta_1} \mp2\pi i$. We keep it connected to preserve the ``disk topology'' of the solution. The thermal angles and boundary coordinates along the connected contour are:
\begin{figure}[H]
\centering
    \sectionthreeprofilepair{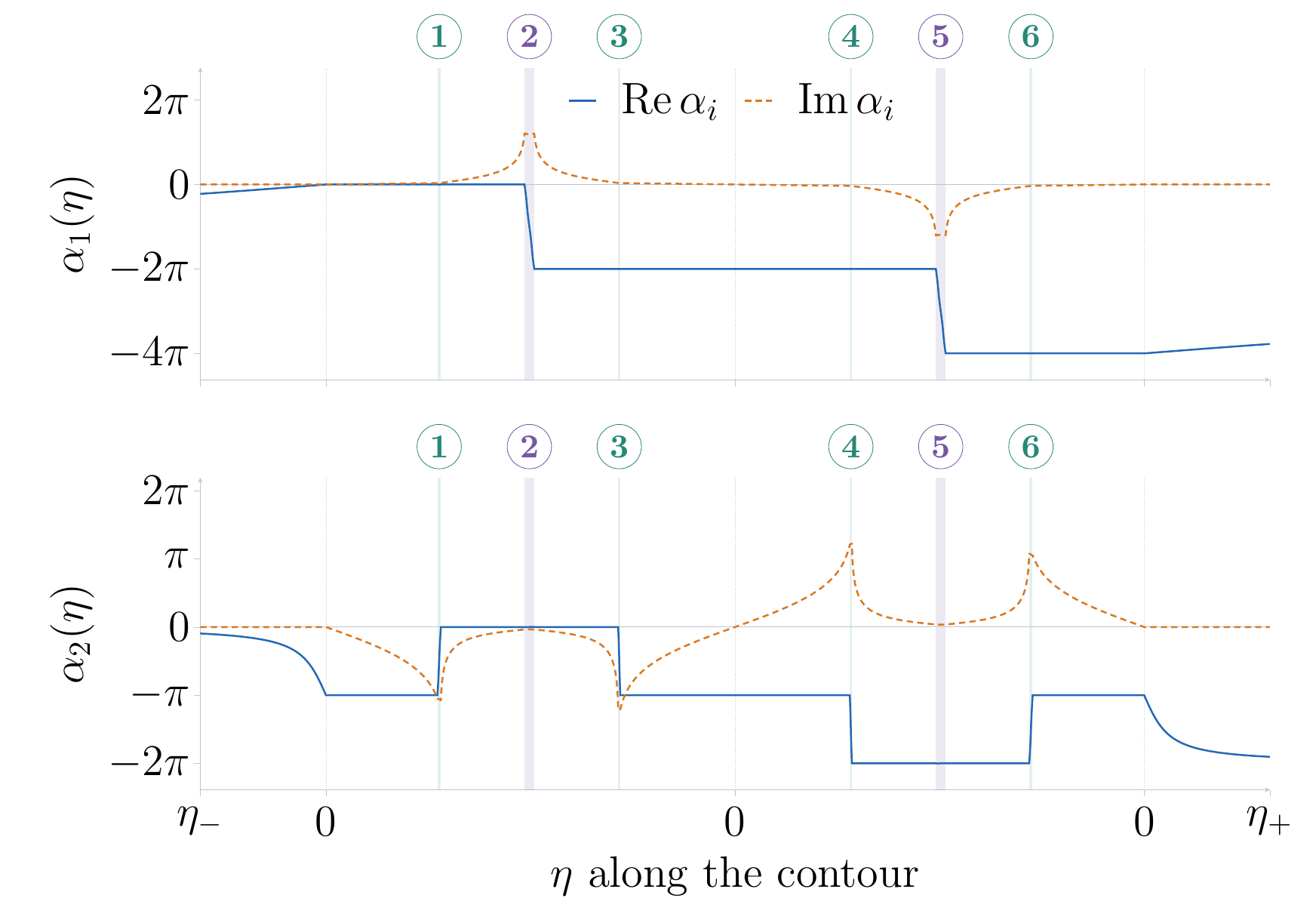}{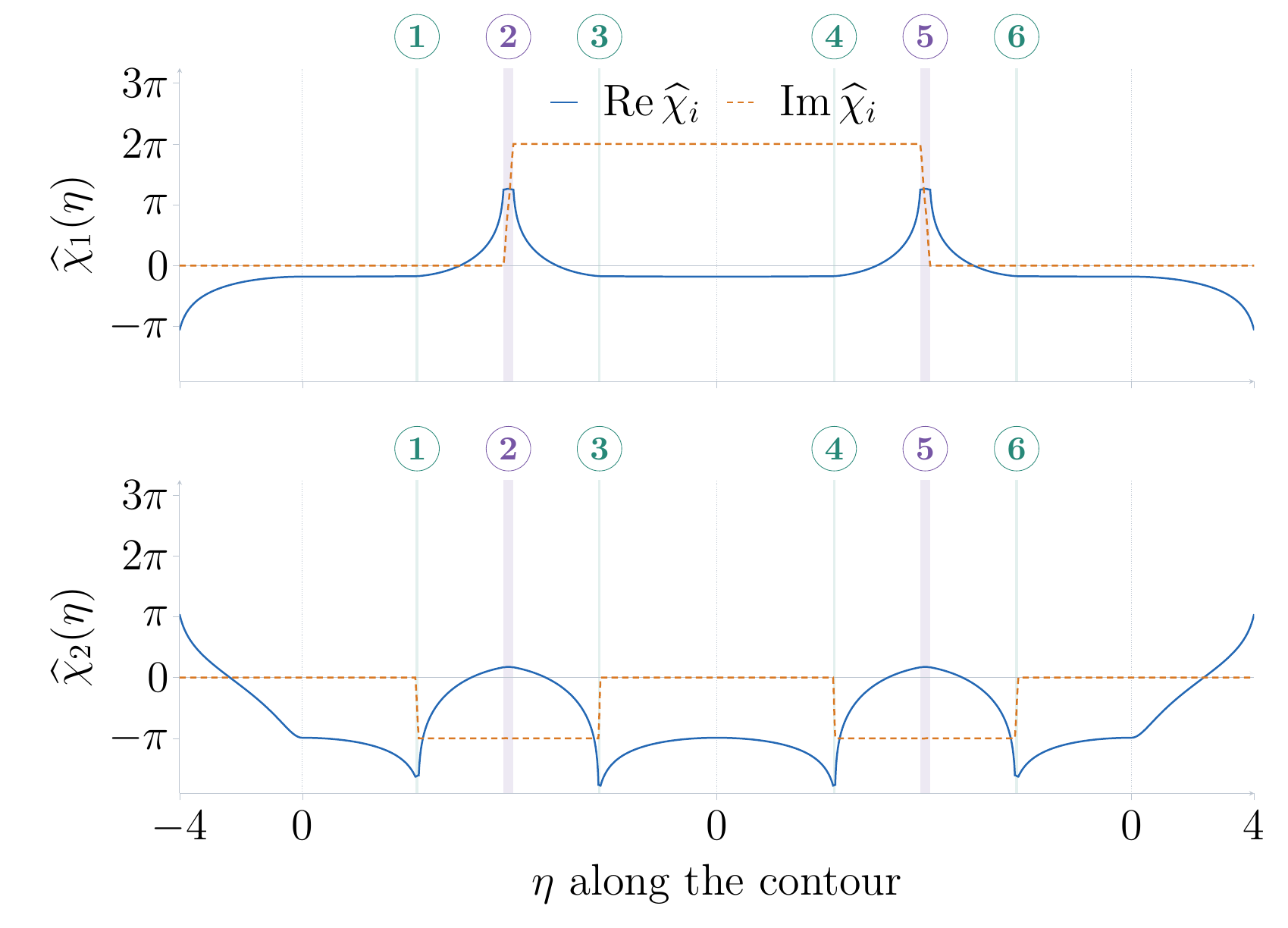}
    \caption{The angles $\alpha_1$, $\alpha_2$ and boundary particle coordinates $\widehat{\chi}_{1}$, $\widehat{\chi}_{2}$ for $(2,1)$.}
    \label{fig:alpha_chi_21}
\end{figure}

{\flushleft The} backtracking manifests in the behavior of $\alpha_2$ where the imaginary contributions from the complex detours cancel. The spacetime picture we assign is
\begin{figure}[H]
\centering
    \sectionthreelayoutmark{\includegraphics[width=.70\linewidth]{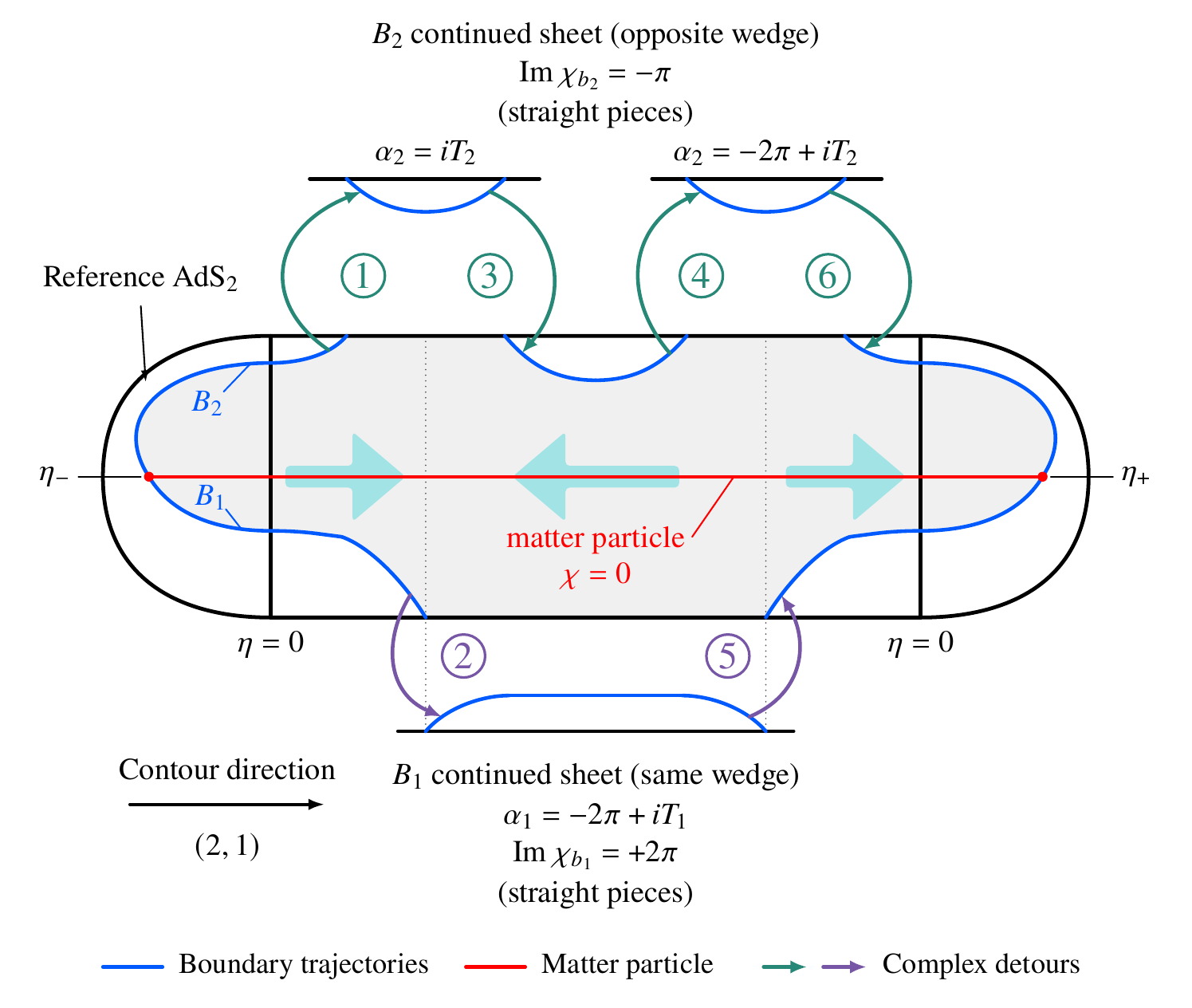}}
    \caption{The spacetime description of $(2,1)$.}
    \label{fig:spacetime_21}
\end{figure}

{\flushleft The} arrows indicate the behavior of the Lorentzian time flow in the bulk as a result of the backtracking in the contour. The cumulative Lorentzian time experienced by the particle completely cancels, and hence the no phase is generated.

Finally, the dilaton profile is
\begin{figure}[H]
\centering
    \sectionthreelayoutmark{\includegraphics[height=.30\linewidth]{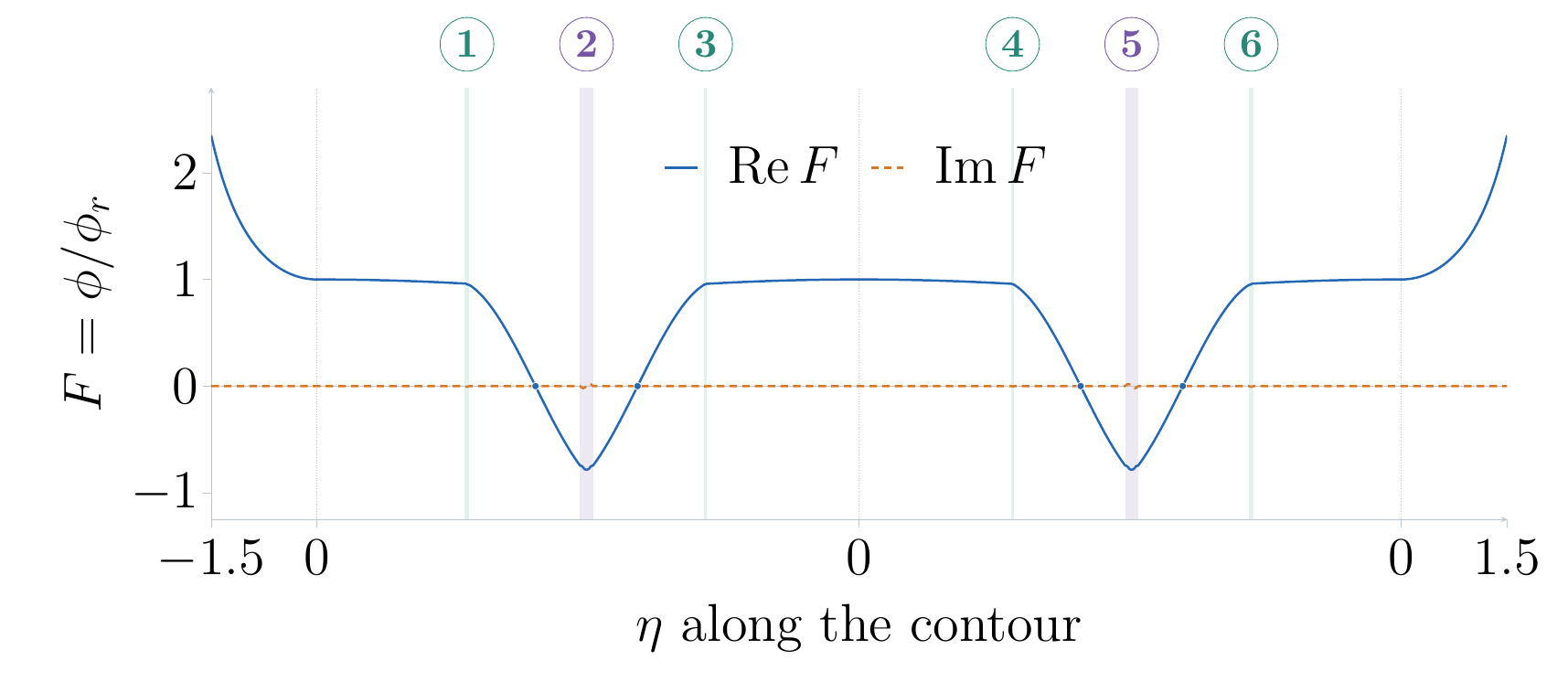}}
    \caption{The dilaton profile of $(2,1)$ along the matter particle.}
    \label{fig:dilaton_21}
\end{figure}

{\flushleft The descent} and ascent of each dip represent the backtracking, one going forwards in time and the other backwards in time.

\FloatBarrier \Needspace{12\baselineskip}
\section{Discussion}

In this paper we analyzed the analytic continuation of the exact Euclidean  disk-level two point function $G_\Delta(u)$ in JT gravity, where $u$ is the Euclidean time separation and $\Delta$ is the boundary operator dimension. We focused on the clockwise continuation to $u=-\epsilon-i0$ with $\epsilon>0$ and $v=\beta+\epsilon$, going around the coincident singularity at $u=0$. We worked in the limit where $\epsilon$ is the smallest scale in the problem, as well as $\epsilon \ll \beta^2/C \ll \beta \ll C\Delta^{-2} \ll C $  regime where $\beta$ is the inverse temperature and $C \sim {\phi_r/G_N}$ is the Schwarzian coupling. We found that the continued correlator retains the UV conformal contribution and picks up an infinite set of non-perturbative terms. We also found that the presence of these terms creates a natural boundary in the complex $u$ space that bounds the analytic extension of the correlator. All but one of these non-perturbative terms come with a phase factor $e^{2\pi i \Delta k}$ with some integer $k$. We matched each contribution to a complex solution in JT gravity where the boundary particle extends into complex regions and connects the separate timelike related asymptotic boundaries of JT black holes. In these solutions, the phase factor $e^{2\pi i \Delta k}$ is generated by  Lorentzian excursions of the matter particle through the black hole interiors. One series of non-perturbative contributions, including the one without a phase factor, arise from  the negative exponential in the JT density of states.\\

We end with some comments and observations:

{\bf \flushleft Probes of the complex regions}: It might be possible to directly probe the complex spacetime regions if we consider an analytically continued higher point function instead. For example, we can consider $\langle  \tilde{\mO}(u_1) \tilde{\mO}(u_2) \mO(u) \mO(0) \rangle_\beta$, then rotate $u$ around the origin so that the complex boundary particle contour is generated, and finally use $u_{1,2}$ to push the operators along this trajectory. 

{\bf \flushleft Implications for the No Transmission Principle:} Spacetimes with timelike related asymptotic exteriors, such as those in JT, BTZ, or RN black holes, were argued to be in conflict with AdS/CFT in \cite{Engelhardt:2015gla,Engelhardt:2016kqb}.\footnote{In this paradigm, the paradox can be resolved by the instability of the inner horizon.} These works proposed a ``No Transmission Principle'' based on the decoupling of the boundary systems defined on the separate asymptotic regions. This decoupling conflicts with the existence of bulk timelike paths that connect the boundary systems.

In this work, we saw that such problematic  spacetimes actually contribute to the analytically continued correlator. An obvious way in which our proposal avoids the objections of \cite{Engelhardt:2015gla,Engelhardt:2016kqb} is that the asymptotic boundaries are not actually separate, but are part of a single boundary in a complexified spacetime. Moreover, these contributions should be understood in a similar way to the double-cone: they contribute to a boundary ``calculable'' and not a contribution to a causal experimental process in which an observer witnesses the separate boundaries.

{\bf \flushleft Higher topologies:} It would be interesting to compute the higher-topology corrections to this analytically continued correlator. Such contributions to the thermal correlator and  their connection to the information problem in the two point function were analyzed in \cite{Saad:2019pqd}. A simple way of incorporating some wormhole effects is to replace the product of the density of states with their ensemble average, which knows about the statistics of the JT matrix integral \cite{Saad:2019lba,Saad:2019pqd}.

We hope to return to these problems in future work.

\section*{Acknowledgments}

We would like to thank Shadi Ali Ahmad, David Kolchmeyer, Juan Maldacena, and Stephen Shenker for discussions. We used AI for figures and some computations.

\appendix

\section{Essential singularities and the natural boundary}
\label{app A}

We show in detail how sums of essential-singularity contributions of the form $\sum_{m\ge1} e^{\frac{2\pi^2m^2}{u}}$ arise when we analytically continue $u$ to the negative real axis near the origin, approaching from below. We consider the cases of $\Delta = 1$ and  generic $\Delta$. We start with the $\Delta=1$ case. Consider the identities 
\begin{align}
    \Gamma(1\pm is)=\frac{\pi s}{\sinh{\pi s}}
\end{align}
and 
\begin{align}
    \int_0^\infty \dd\omega\,
    e^{-0\omega}
    \tanh\frac{\omega}{2}\sin(\omega y)
    =\frac{\pi}{\sinh(\pi y)}
\end{align}
the two-point function can be recast as 
\begin{align}
    G_1(u,v)
        =
        \frac{1}{4\pi^3}
        (\partial_u-\partial_v)
        \int_0^\infty d\omega\,
        \tanh\frac{\omega}{2}\,
        \tilde{I}_u(\omega)I_v(\omega)
\end{align}
where 
\begin{align}
        I_v(\omega)
        &=
        \int_0^\infty \dd x\,
        x e^{-vx^2/2}
        \cosh(\pi x)\sin(\omega x),
        \\
        \tilde{I}_u(\omega)
        &=
        \int_0^\infty \dd x\,
        x e^{-ux^2/2}
        \sinh(\pi x)\cos(\omega x).
    \end{align}
which can both be computed as derivatives of Gaussian integrals, giving the same Gaussian factors $e^{-\frac{\omega^2}{2u}}$ and $e^{-\frac{\omega^2}{2v}}$. After rotating $u$ and collecting the pole contributions, we again decompose the two-point function into two pieces $G_1(u)=G_{1,\text{res
}}(u)+G_{1,\text{contour}}(u)$, and the essential singularity sums constitute the residue part:
\begin{align}
     G_{1,\mathrm{res}}(u)
            ={}
            -\frac{\pi}{2Z_{\rm JT}(uv)^{3/2}}&
            \sum_{n=1}^\infty
            n(n+1)q^{n^2}
            \notag\\
            \times
            \Bigg[
                &\left(
        \frac{2\pi^2n^2}{u^2}
        -\frac{2\pi^2(n+1)^2}{v^2}
        +\frac{3}{2u}
        -\frac{3}{2v}\right)
                e^{2\pi^2(2n+1)/v}\notag\\
                &+\left(\frac{2\pi^2n^2}{v^2}
        -\frac{2\pi^2(n+1)^2}{u^2}
        -\frac{3}{2u}
        +\frac{3}{2v}\right)
                e^{2\pi^2(2n+1)/u}
            \Bigg]
\end{align}
Note that the leading behavior is $G_{1,\text{res}}(u=-\epsilon)\sim\frac{i}{\epsilon^{7/2}}\sum_ne^{-\frac{2\pi^2n^2}{\epsilon}}(1+\order{\epsilon})$, where again the $i$ comes from the universal factor $1/u^{\frac{3}{2}}$. The generalization to half-integer and integer cases $\Delta=j\in\frac{\mathbb{Z}}{2}$ is straightforward. The recurrence relation of the Gamma function implies the following relation between two-point functions:
\begin{align}
     G_{j+1}(u,v\equiv\beta-u)
        =
        \frac{1}
        {(2j)(2j+1)}\left((\partial_u-\partial_v)^2
        -j^2(\partial_u+\partial_v)
        +\frac{j^4}{4}\right)
        G_j(u,v)
\end{align}
where we view $v=\beta-u$ as an independent variable. Applying this differential operator repeatedly gives the general behavior of the residue part
\begin{align}
    G_{j,\mathrm{res}}(u)
            ={}&
            -\frac{\pi}{2Z_{\rm JT}(uv)^{3/2}}
            \sum_{n=1}^\infty
            n(n+1)q^{n^2}
            \\
            &\times
            \left[
                \mathcal A^j_n(u,v)
                e^{2\pi^2(2n+1)/v}
                +
                \mathcal B^j_n(u,v)
                e^{2\pi^2(2n+1)/u}\right]
\end{align}
where $\mathcal{A}$ and $\mathcal{B}$ are polynomials in $\frac{1}{u}$ and $\frac{1}{v}$ of degree $d=4j-2$, since each time one takes the derivative a $1/u^4$ drops down from the exponential. In other words, near the origin, the leading behavior is $G_{j,\text{res}}(u=-\epsilon)\sim\frac{i}{\epsilon^{4j-\half}}\sum_n(\eta _j)^ne^{-\frac{2\pi^2n^2}{\epsilon}}(1+\order{\epsilon}),\ \ \ \eta_j=e^{2\pi ji}$. Clearly, there is still a natural boundary, and these imaginary essential-singularity contributions play important roles.

For generic $\Delta$, the calculation is more involved. We use Zhenbin Yang's mixed $(\theta,s)$ representation, which resolves the quadratic dependence on $s_1$ by introducing an auxiliary variable $\theta_1$
\begin{align}
    e^{-\frac{u}{2}s_1^2}=\frac{1}{\sqrt{2\pi u}}\int_\mathbb{R}\dd \theta_1e^{-\frac{\theta_1^2}{2u}+i\theta_1s_1}
\end{align}
and apply Fourier transforms to the four Gamma functions
\begin{align}
    \Gamma(\Delta\pm iy)=\frac{\Gamma(2\Delta)}{2^{2\Delta}}\int_\mathbb{R}\dd \tau\frac{e^{iy\tau}}{\left[\cosh{\frac{\tau}{2}}\right]^{2\Delta}}
\end{align}
we have 
\begin{align}
    G_{\Delta}(u)&=\frac{\Gamma(2\Delta)^2}{2^{4\Delta+2}\mathcal{N}_{\beta,\Delta}}\int_\mathbb{R}\dd s_2\rho(s_2)\int_\mathbb{R}\frac{\dd \theta_1}{\sqrt{2\pi u}}e^{-\frac{\theta_1^2}{2u}}\int_\mathbb{R}\dd\tau_1\dd\tau_2\int_\mathbb{R}\dd s_1\rho(s_1)e^{i\theta_1s_1+i\tau_1s_++i\tau_2s_-}\notag\\
&\qquad\qquad\qquad\qquad\qquad\qquad\qquad\qquad\qquad\qquad\quad\times\frac{1}{\left(\cosh{\frac{\tau_1}{2}}\cosh{\frac{\tau_2}{2}}\right)^{2\Delta}}\\
&\equiv\frac{\Gamma(2\Delta)^2}{2^{4\Delta+1}\mathcal{N}_{\beta,\Delta}}\int_\mathbb{R}\dd s_2\rho(s_2)\int_0^{+\infty}\frac{\dd \theta_1}{\sqrt{2\pi u}}e^{-\frac{\theta_1^2}{2u}}J_\Delta(\theta_1,s_2)
\end{align}
We change the limits because the integrand is even in $\theta_1$. To get $J_\Delta$, we first evaluate the $s_1$ integral without the density of states, then analytically continue and differentiate. Define
\begin{align}
    K_\Delta(\theta_1,s_2)&=\int\dd^2\tau\int_\mathbb{R}\dd s_1e^{i\theta_1s_1+i\tau_1s_++i\tau_2s_-}
    \frac{1}{\left(\cosh{\frac{\tau_1}{2}}\cosh{\frac{\tau_2}{2}}\right)^{2\Delta}}\\
    &=\int\dd^2\tau e^{i(\tau_1-\tau_2 )s_2}2\pi\delta(\theta_1+\tau_1+\tau_2)
    \frac{1}{\left(\cosh{\frac{\tau_1}{2}}\cosh{\frac{\tau_2}{2}}\right)^{2\Delta}}\\
    &=2\pi\int\dd\tau_1 e^{i(2\tau_1+\theta_1 )s_2}
    \frac{1}{\left(\cosh{\frac{\tau_1}{2}}\cosh{\frac{\tau_1+\theta_1}{2}}\right)^{2\Delta}}
\end{align}
Changing variables to $y=\frac{e^{\tau+\theta_1}}{1+e^{\tau+\theta_1}}$ gives an integral representation of the hypergeometric function:
\begin{align}
    K_\Delta&=2\pi2^{4\Delta}
e^{-(\Delta+is)\theta_1}
\int_0^1\dd y\,
y^{2\Delta+2is-1}
(1-y)^{2\Delta-2is-1}
\left[
1-(1-e^{-\theta_1})y
\right]^{-2\Delta}.\\
&=\frac{
2\pi2^{4\Delta}
\Gamma(2\Delta+2is)\Gamma(2\Delta-2is)
}{
\Gamma(4\Delta)
}
e^{-(\Delta+is)\theta_1}
{}_2F_1\!\left(
2\Delta,2\Delta+2is;
4\Delta;1-e^{-\theta_1}
\right).
\end{align}
Then, using the relation $\rho(s_1)=\frac{s_1}{2}(e^{2\pi s_1}-e^{-2\pi s_1})$ we could compute
\begin{align}
J_\Delta(s_1,\theta_2)=\frac{1}{2i}\big[\partial_{\theta_1} K_\Delta(\theta_1-2\pi i,s_2)-\partial_{\theta_1} K_\Delta(\theta_1+2\pi i,s_2)\big]
\end{align}
Now as we analytically continue $u\to-\epsilon-i0$, as before, the integral contour will rotate clockwise, pointing down to infinity. Along this contour $\theta_1$ goes to different sheets of hypergeometric functions. For example, when $\theta_1=\epsilon-i\rho$, the argument of the ${}_2F_1$ function is $1-e^{-\theta_1}=1-e^{-\epsilon+i\rho}$, which circles around $1$ counterclockwise with radius $e^{-\epsilon}<1$. Using the connection formula for the hypergeometric functions:
\begin{align}
    {}_2F_1(a,b;c;z)
&=
\frac{\Gamma(c)\Gamma(c-a-b)}
     {\Gamma(c-a)\Gamma(c-b)}
{}_2F_1\!\left(
a,b;\,a+b-c+1;\,1-z
\right)
\nonumber\\
&\quad+
\frac{\Gamma(c)\Gamma(a+b-c)}
     {\Gamma(a)\Gamma(b)}
(1-z)^{c-a-b}
{}_2F_1\!\left(
c-a,c-b;\,c-a-b+1;\,1-z
\right).
\end{align}
and its inverse we can conclude that on all but the first sheet, the hypergeometric function has a branch point $\sim z^{1-c}$ (or pole) at $z=0$. For instance, take the special case ${}_2F_1(1,1;2;z)=-\frac{\ln{(1-z)}}{z}$: on the first sheet $z\to0$ limit is smooth ${}_2F_1\to1$; but if we rotate around $z=1$ counterclockwise $n$ times, then ${}_2F_1(1,1;2;z)=-\frac{\ln{(1-z)}+2\pi in}{z}\sim-\frac{2\pi in}{z},\quad z\to 0$ has a pole at the origin. Therefore we have branch points at $e^{-\theta_1}=1$ or equivalently $\theta_1=2\pi in, \ \  n\in\mathbb{Z}\backslash\{0\}$, near which $K_\Delta\sim z^{1-4\Delta}$. As we rotate $u$, the contour sweeps across those branch cuts below the real axis, similar to the previous cases, picking up contributions from contours encircling them.

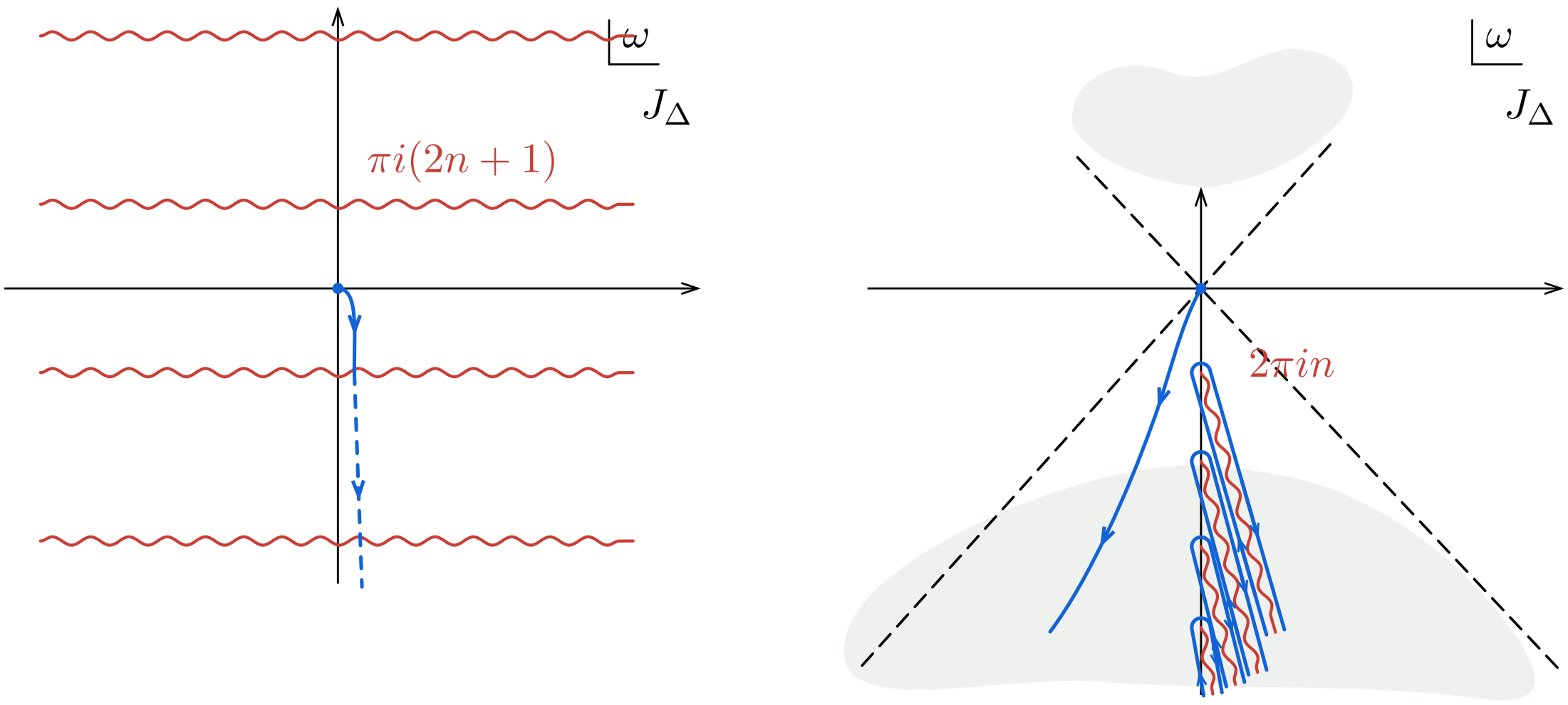
\begin{figure}[htbp]
  \centering
  \definecolor{SheetRed}{HTML}{C83F37}
  \definecolor{SheetBlue}{HTML}{1263D6}
  \definecolor{SheetGray}{HTML}{EFF1EF}

  \newcommand{\HangingCut}[3]{\begin{scope}[shift={(0,#1)},rotate=#2]
      \draw[branch cut] (0,0) -- (0,-#3);
      \draw[blue contour] (-.085,-#3) -- (-.085,0)
        arc[start angle=180,end angle=0,radius=.085]
        -- (.085,-#3);
      \draw[blue contour,tip] (-.085,{-.85*#3}) -- (-.085,{-.62*#3});
      \draw[blue contour,tip] (.085,{-.42*#3}) -- (.085,{-.65*#3});
    \end{scope}}

  \newcommand{\SheetPanel}[4]{\begin{tikzpicture}[
      axis/.style={black,line width=.53pt,
        -{Straight Barb[length=1.5mm,width=1mm]}},
      guide/.style={black,line width=.68pt,line cap=round,
        dash pattern=on 4.2pt off 2.65pt},
      branch cut/.style={SheetRed,line width=.79pt,line cap=round,
        decorate,decoration={snake,amplitude=.38mm,
          segment length=3.5mm,post length=.2mm}},
      blue contour/.style={SheetBlue,line width=.94pt,
        line cap=round,line join=round},
      tip/.style={-{Straight Barb[length=1.10mm,width=.80mm,line width=.60pt]}},
      downward arrow/.style={postaction={decorate},decoration={markings,
        mark=at position .60 with
          {\arrow{Straight Barb[length=1.40mm,width=1mm]}}}},
      two arrows/.style={postaction={decorate},decoration={markings,
        mark=at position .34 with
          {\arrow{Straight Barb[length=1.40mm,width=1mm]}},
        mark=at position .74 with
          {\arrow{Straight Barb[length=1.40mm,width=1mm]}}}}
    ]
      \path[use as bounding box] (-3.38,-3.95) rectangle (3.62,2.82);
      #3\draw[axis] (-3.05,0) -- (3.32,0);
      \draw[axis] (0,#1) -- (0,#2);
      \draw[black,line width=.52pt]
        (2.48,2.46) -- (2.48,2.05) -- (2.94,2.05);
      \node at (2.73,2.29) {$\omega$};
      \node at (3.01,1.66) {$J_\Delta$};
      #4\end{tikzpicture}}

  \begin{subfigure}[t]{.47\linewidth}
    \centering
    \resizebox{\linewidth}{!}{\SheetPanel{-2.70}{2.58}{}{\foreach \cy in {-2.31,-.77,.77,2.31}{
          \draw[branch cut] (-2.72,\cy) -- (2.70,\cy);
        }
        \node[anchor=west,text=SheetRed] at (.13,1.16)
          {$\pi i(2n+1)$};
        \draw[blue contour,downward arrow] (0,0)
          .. controls (.19,0) and (.15,-.39) .. (.15,-.77);
        \draw[blue contour,dashed,downward arrow]
          (.15,-.77) -- (.22,-2.73);
        \fill[SheetBlue] (0,0) circle[radius=1.45pt];
      }}
    \caption{Horizontal cuts and contour continuation}
    \label{fig:horizontal-sheet-cuts}
  \end{subfigure}\hfill\begin{subfigure}[t]{.47\linewidth}
    \centering
    \resizebox{\linewidth}{!}{\SheetPanel{-3.72}{.93}{\fill[SheetGray] (-1.17,1.48)
          .. controls (-1.25,1.92) and (-.72,2.16) .. (-.29,1.98)
          .. controls (.12,1.82) and (.40,2.14) .. (.81,2.19)
          .. controls (1.35,2.18) and (1.52,1.87) .. (1.29,1.55)
          .. controls (.93,1.14) and (.40,.95) .. (0,.92)
          .. controls (-.56,1.0) and (-1.01,1.18) .. (-1.17,1.48)
          -- cycle;
        \fill[SheetGray] (-3.25,-3.43)
          .. controls (-3.38,-2.90) and (-2.63,-2.40) .. (-1.74,-2.01)
          .. controls (-.88,-1.68) and (-.20,-1.52) .. (.55,-1.68)
          .. controls (1.50,-1.79) and (2.35,-2.42) .. (2.88,-3.18)
          .. controls (3.24,-3.70) and (3.0,-3.82) .. (2.53,-3.75)
          .. controls (1.44,-3.60) and (.06,-3.68) .. (-.88,-3.60)
          .. controls (-1.77,-3.52) and (-3.05,-3.90) .. (-3.25,-3.43)
          -- cycle;
        \draw[guide] (-3.10,-3.45) -- (1.22,1.36);
        \draw[guide] (-1.13,1.20) -- (3.27,-3.48);
      }{\HangingCut{-.77}{16}{2.47}
        \HangingCut{-1.58}{15}{2.00}
        \HangingCut{-2.36}{14}{1.30}
        \HangingCut{-3.10}{10}{.62}
        \node[anchor=west,text=SheetRed] at (.30,-.68) {$2\pi i n$};
        \draw[blue contour,two arrows] (0,0)
          .. controls (-.20,-.35) and (-.29,-.83) .. (-.45,-1.25)
          .. controls (-.66,-1.84) and (-1.02,-2.66) .. (-1.38,-3.14);
        \fill[SheetBlue] (0,0) circle[radius=1.45pt];
      }}
    \caption{Branch cuts on other sheets}
    \label{fig:hanging-sheet-cuts}
  \end{subfigure}

  \caption{Branch cuts of \(J_\Delta\) in the \(\omega\)-plane.
    In (b), the blue contours turn around the tips of the slanted
    cuts and run along their banks.}
  \label{fig:jdelta-branch-cut-contours}
\end{figure}

For the $n$th contribution, set $\theta=-2\pi in+\zeta$ and approximate to first order at small $u$:
\begin{align}
    J_\Delta(-2\pi in+\zeta,s_2)\simeq2\pi^2 2^{4\Delta}\eta_\Delta^{n+1}d_n(s_2)\zeta^{-4\Delta}[1+\order{\zeta}],\qquad n\ge1
\end{align}
where $\eta_\Delta=e^{2\pi i\Delta}$ is the familiar phase factor, and the coefficient $d_n$ has the form
\begin{align}
    d_n(s_2)=\frac{
\sinh(2\pi(n+1)s_2)
-
\eta_\Delta^{-2}\sinh(2\pi(n-1)s_2)
}{
\sinh(2\pi s_2)
}.
\end{align}
now the integral over $\theta_1$ simplifies to 
\begin{equation}
    \begin{aligned}
\int_{\mathcal{C}_n}\frac{\dd \theta_1}{\sqrt{2\pi u}}e^{-\frac{\theta_1^2}{2u}}J_\Delta(\theta_1,s_2)\simeq 2\pi^2 2^{4\Delta}\eta_\Delta^{n+1}&d_n(s_2)\frac{e^\frac{2\pi n^2}{u}}{\sqrt{2\pi u}}\underbrace{\int_{\mathcal{C}_n}\dd \zeta \zeta^{-4\Delta}e^{\frac{2\pi in}{u}\zeta}}_{I_n}\notag
\\&+\text{sub-leading corrections}
\end{aligned}
\end{equation}
Choose the branch $-\frac{\pi}{2}<\arg\zeta<\frac{3\pi}{2}$, so that the cut points downward. Setting $\zeta=-ir$, we obtain \footnote{In this derivation we throw away the little circle around the branch point, which requires $0<4\Delta<1$. However, the last answer is obviously valid for any value of $\Delta>0$.}
\begin{align}
I_n={}&
-i e^{-\frac{3\pi i}{2}4\Delta}
\int_\infty^0dr\,r^{-4\Delta}e^{\frac{2\pi n}{u} r}-
i e^{\frac{\pi i}{2}4\Delta}
\int_0^\infty dr\,r^{-4\Delta}e^{\frac{2\pi n}{u} r}
\\
={}&
i\left(e^{-\frac{3\pi i}{2}4\Delta}-e^{\frac{\pi i}{2}4\Delta}\right)
\left(\frac{2\pi n}{-u}\right)^{4\Delta-1}\Gamma(1-4\Delta)
\\
={}&
2\eta_\Delta^{-1}\sin(4\pi\Delta)
\Gamma(1-4\Delta)\left(\frac{2\pi n}{-u}\right)^{4\Delta-1}=\frac{2\pi\eta_\Delta^{-1}}{\Gamma(4\Delta)}\left(\frac{2\pi n}{-u}\right)^{4\Delta-1}
\end{align}
Finally, performing the Gaussian integral over $s_2$ in $d_n(s_2)$ gives additional $e^{\frac{2\pi^2m^2}{v}}$ pieces. Combining these contributions gives 
\begin{align}
    G_{\Delta,n}(u=-\epsilon,v)\simeq&
\frac{i\pi (2\pi^2)^{2\Delta-1}}
{2Z_{\rm JT}\Gamma(2\Delta)v^{3/2}}\,
\epsilon^{1/2-4\Delta}
\eta_\Delta^n n^{4\Delta-1}q^{n^2}
\\
&\times
\left[
(n+1)e^{2\pi^2(2n+1)/v}
-
\eta_\Delta^{-2}(n-1)e^{2\pi^2(1-2n)/v}
\right].
\end{align}
Summing over positive $n$ and shifting $n\to n+1$ in the second sum again gives the universal leading contribution:
\begin{equation}
\begin{aligned}
G_{\Delta,{\rm cuts}}
\simeq{}&
\frac{i\pi (2\pi^2)^{2\Delta-1}}
{2Z_{\rm JT}\Gamma(2\Delta)v^{3/2}}\,
\frac{1}{\epsilon^{4\Delta-\half}}
\sum_{n=1}^{\infty}
(\eta_\Delta)^{n}n(n+1)q^{n^2}
\\
&\quad\times
\left[
n^{4\Delta-2}e^{2\pi^2(2n+1)/v}-\eta_\Delta^{-1}(n+1)^{4\Delta-2}e^{2\pi^2(2n+1)/u}
\right].
\end{aligned}
\end{equation}
which agrees with previous results by taking $\Delta\in\frac{\mathbb{Z}}{2}$. To conclude, for all $\Delta>0$, the two-point function contains essential-singularity terms that lead to a natural boundary for analytic continuation in $u$, since normal piece in $G_\Delta=G_{\Delta,\rm contour}+G_{\Delta,\rm cuts/res}$ is always finite and could remove the divergence from residue sums, under a hypothetical analytic continuation across the natural boundary.

\section{Oversized figures}\label{app:large_figs}

\subsection{$\bf (3,4)$}

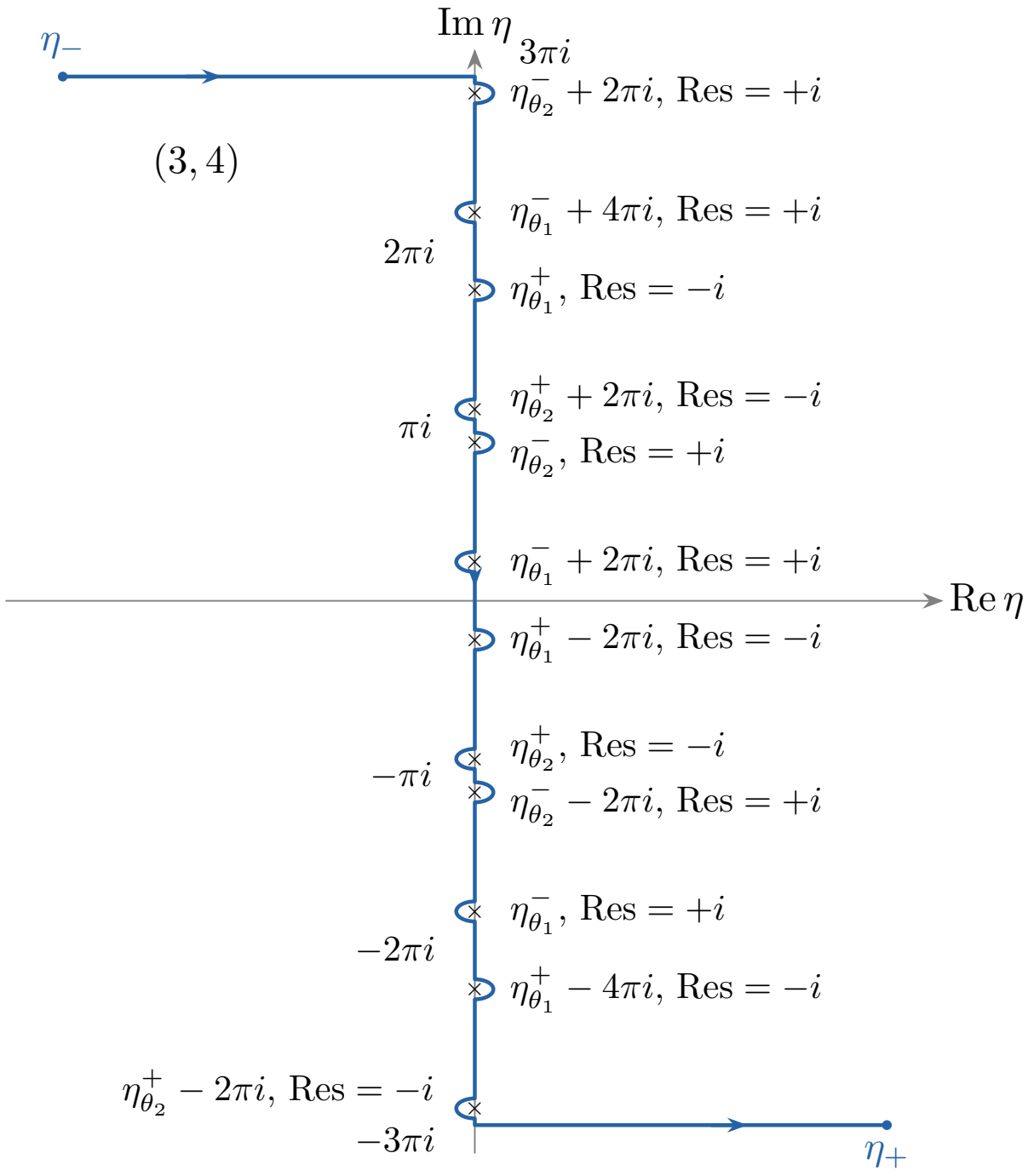
\begin{figure}[H]
\centering
\begingroup\def\etaFigureScale{0.8}\definecolor{contourblue}{HTML}{2563A6}\begin{tikzpicture}[x=1cm,y=0.54cm,>=Stealth,
  line cap=round,line join=round,
  axis/.style={->,black!50,line width=.36pt},
  contour/.style={contourblue,line width=.85pt},
  direction/.style={contourblue,line width=.85pt,-{Stealth[length=4.5pt,width=3.2pt]}},
  pole/.style={font=\fontsize{6}{7}\selectfont,inner sep=0pt},
  polelabel/.style={font=\small,inner sep=.7pt},
  every node/.style={inner sep=1.5pt}]
\begin{scope}[scale=\etaFigureScale,transform shape]
\draw[axis] (-4.55,0) -- (4.55,0) node[right,black] {$\operatorname{Re}\eta$};
\draw[axis] (0,-9.9247779607694) -- (0,9.9247779607694) node[above,black] {$\operatorname{Im}\eta$};
\node[anchor=west,font=\small] at (0.37,9.8847779607694) {$3\pi i$};
\node[anchor=east,font=\small] at (-0.32,6.2831853071796) {$2\pi i$};
\node[anchor=east,font=\small] at (-0.35,3.1415926535898) {$\pi i$};
\node[anchor=east,font=\small] at (-0.35,-3.1415926535898) {$-\pi i$};
\node[anchor=east,font=\small] at (-0.32,-6.2831853071796) {$-2\pi i$};
\node[anchor=east,font=\small] at (-0.32,-9.7047779607694) {$-3\pi i$};
\node[] at (-2.7,7.8747779607694) {$(3,4)$};
\draw[contour] (-4,9.4247779607694)
  -- (0,9.4247779607694)
  -- (0,9.3047779607694)
  arc[start angle=90,end angle=-90,radius=0.18]
  -- (0,7.1631853071796)
  arc[start angle=90,end angle=270,radius=0.18]
  -- (0,5.7631853071796)
  arc[start angle=90,end angle=-90,radius=0.18]
  -- (0,3.6215926535898)
  arc[start angle=90,end angle=270,radius=0.18]
  -- (0,3.0215926535898)
  arc[start angle=90,end angle=-90,radius=0.18]
  -- (0,0.88)
  arc[start angle=90,end angle=270,radius=0.18]
  -- (0,-0.52)
  arc[start angle=90,end angle=-90,radius=0.18]
  -- (0,-2.6615926535898)
  arc[start angle=90,end angle=270,radius=0.18]
  -- (0,-3.2615926535898)
  arc[start angle=90,end angle=-90,radius=0.18]
  -- (0,-5.4031853071796)
  arc[start angle=90,end angle=270,radius=0.18]
  -- (0,-6.8031853071796)
  arc[start angle=90,end angle=-90,radius=0.18]
  -- (0,-8.9447779607694)
  arc[start angle=90,end angle=270,radius=0.18]
  -- (0,-9.4247779607694)
  -- (4,-9.4247779607694);
\draw[direction] (-2.8,9.4247779607694) -- (-2.45,9.4247779607694);
\draw[direction] (2.3,-9.4247779607694) -- (2.65,-9.4247779607694);
\draw[direction] (0,0.49) -- (0,0.24);
\node[pole] at (0,9.1247779607694) {$\times$};
\node[polelabel,anchor=west] at (0.31,9.1247779607694) {$\eta_{\theta_2}^{-}+2\pi i,\,\mathrm{Res}=+i$};
\node[pole] at (0,6.9831853071796) {$\times$};
\node[polelabel,anchor=west] at (0.31,6.9831853071796) {$\eta_{\theta_1}^{-}+4\pi i,\,\mathrm{Res}=+i$};
\node[pole] at (0,5.5831853071796) {$\times$};
\node[polelabel,anchor=west] at (0.31,5.5831853071796) {$\eta_{\theta_1}^{+},\,\mathrm{Res}=-i$};
\node[pole] at (0,3.4415926535898) {$\times$};
\node[polelabel,anchor=west] at (0.31,3.6415926535898) {$\eta_{\theta_2}^{+}+2\pi i,\,\mathrm{Res}=-i$};
\node[pole] at (0,2.8415926535898) {$\times$};
\node[polelabel,anchor=west] at (0.31,2.6415926535898) {$\eta_{\theta_2}^{-},\,\mathrm{Res}=+i$};
\node[pole] at (0,0.7) {$\times$};
\node[polelabel,anchor=west] at (0.31,0.7) {$\eta_{\theta_1}^{-}+2\pi i,\,\mathrm{Res}=+i$};
\node[pole] at (0,-0.7) {$\times$};
\node[polelabel,anchor=west] at (0.31,-0.7) {$\eta_{\theta_1}^{+}-2\pi i,\,\mathrm{Res}=-i$};
\node[pole] at (0,-2.8415926535898) {$\times$};
\node[polelabel,anchor=west] at (0.31,-2.6415926535898) {$\eta_{\theta_2}^{+},\,\mathrm{Res}=-i$};
\node[pole] at (0,-3.4415926535898) {$\times$};
\node[polelabel,anchor=west] at (0.31,-3.6415926535898) {$\eta_{\theta_2}^{-}-2\pi i,\,\mathrm{Res}=+i$};
\node[pole] at (0,-5.5831853071796) {$\times$};
\node[polelabel,anchor=west] at (0.31,-5.5831853071796) {$\eta_{\theta_1}^{-},\,\mathrm{Res}=+i$};
\node[pole] at (0,-6.9831853071796) {$\times$};
\node[polelabel,anchor=west] at (0.31,-6.9831853071796) {$\eta_{\theta_1}^{+}-4\pi i,\,\mathrm{Res}=-i$};
\node[pole] at (0,-9.1247779607694) {$\times$};
\node[polelabel,anchor=east] at (-0.36,-8.8347779607694) {$\eta_{\theta_2}^{+}-2\pi i,\,\mathrm{Res}=-i$};
\fill[contourblue] (-4,9.4247779607694) circle[radius=1.35pt];
\node[above=3pt,text=contourblue] at (-4,9.4247779607694) {$\eta_-$};
\fill[contourblue] (4,-9.4247779607694) circle[radius=1.35pt];
\node[below=3pt,text=contourblue] at (4,-9.4247779607694) {$\eta_+$};
\end{scope}
\path let \p1=(current bounding box.west), \p2=(current bounding box.east),
          \n1={max(abs(\x1),abs(\x2))} in (-\n1,0) -- (\n1,0);
\end{tikzpicture}\endgroup
\caption{The $\eta$ contour for the $(3,4)$ saddle.}
\label{fig:eta-34}
\end{figure}

\begin{figure}[H]
\centering
    \includegraphics[width=0.7\linewidth]{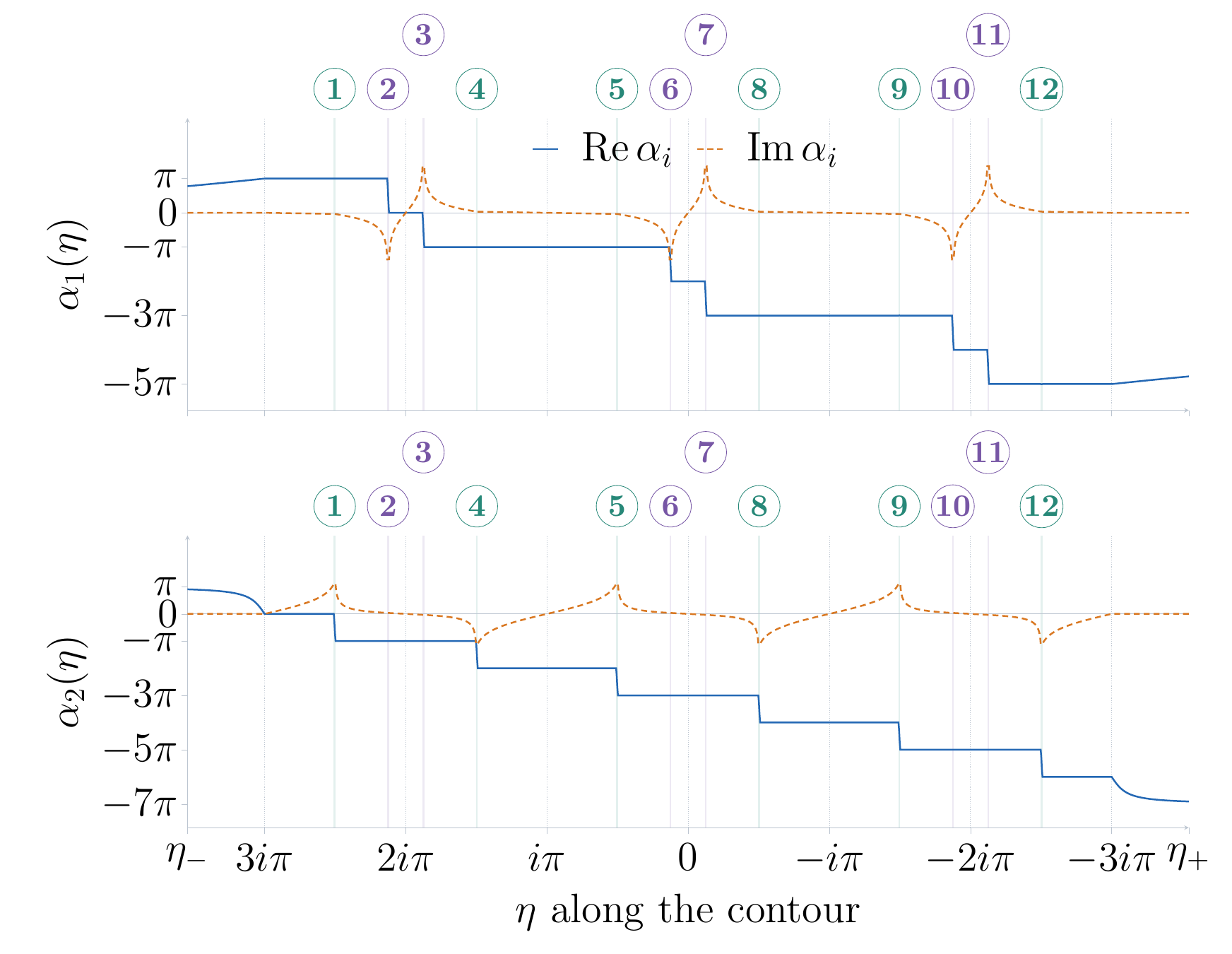}
    \caption{The angle profiles for $(3,4)$}
    \label{fig:alpha_34}
\end{figure}

\begin{figure}[H]
\centering
    \includegraphics[width=0.7\linewidth]{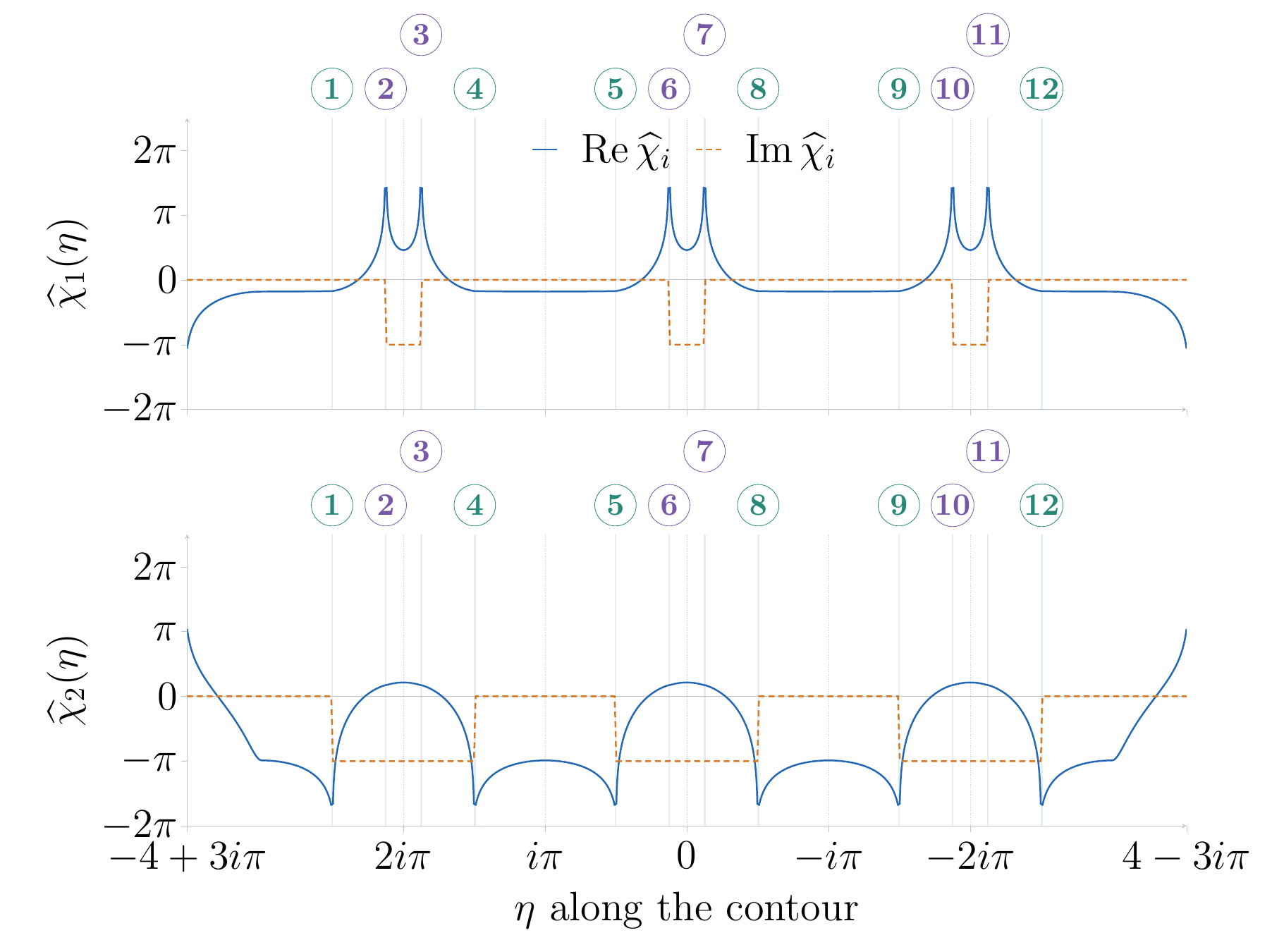}
    \caption{The boundary particle coordinate for $(3,4)$}
    \label{fig:chi_34}
\end{figure}

\begin{figure}[H]
\centering
    \includegraphics[width=0.55\linewidth]{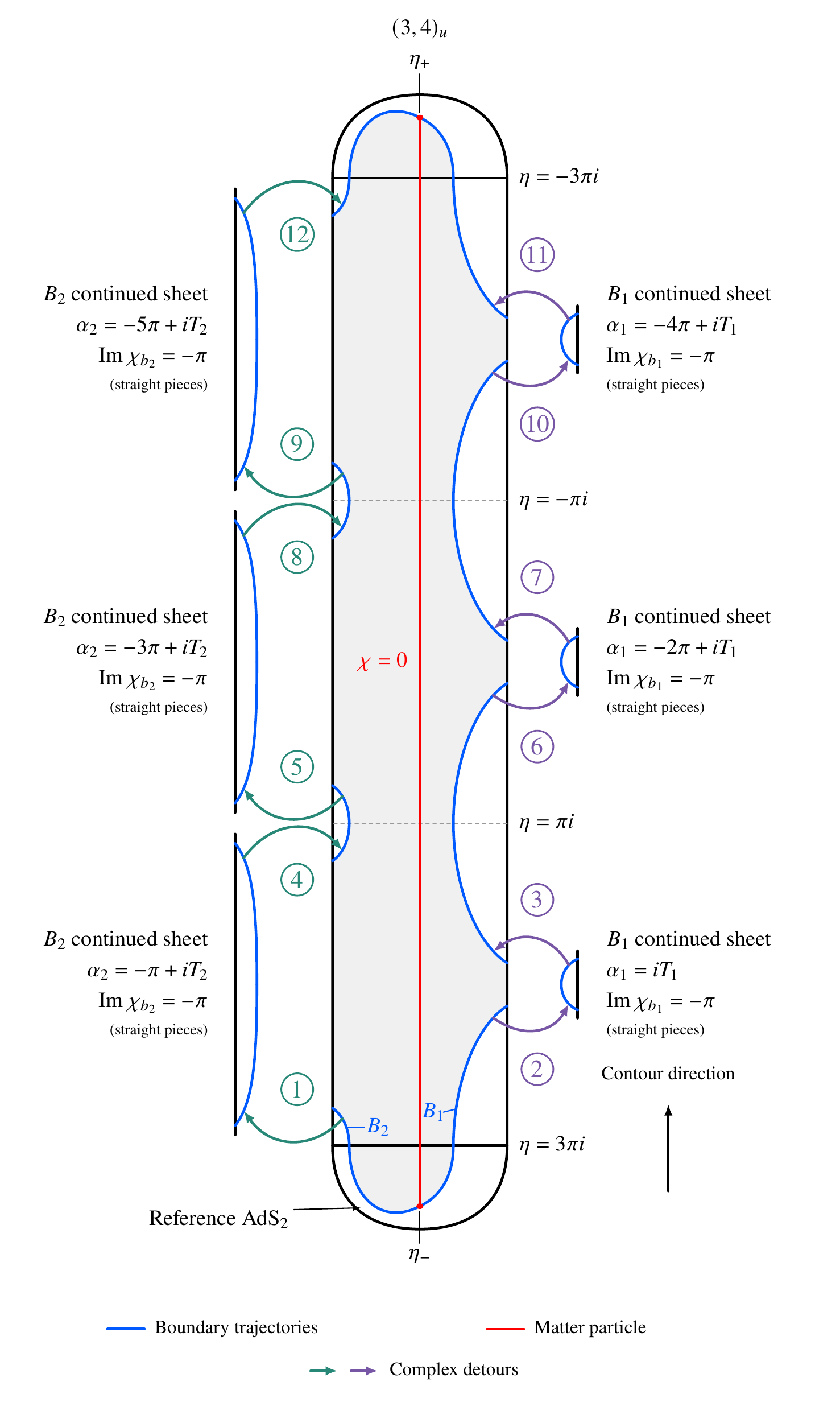}
    \caption{The spacetime desription for $(3,4)$}
    \label{fig:spacetime_34}
\end{figure}

\subsection{$\bf (3,2)$}
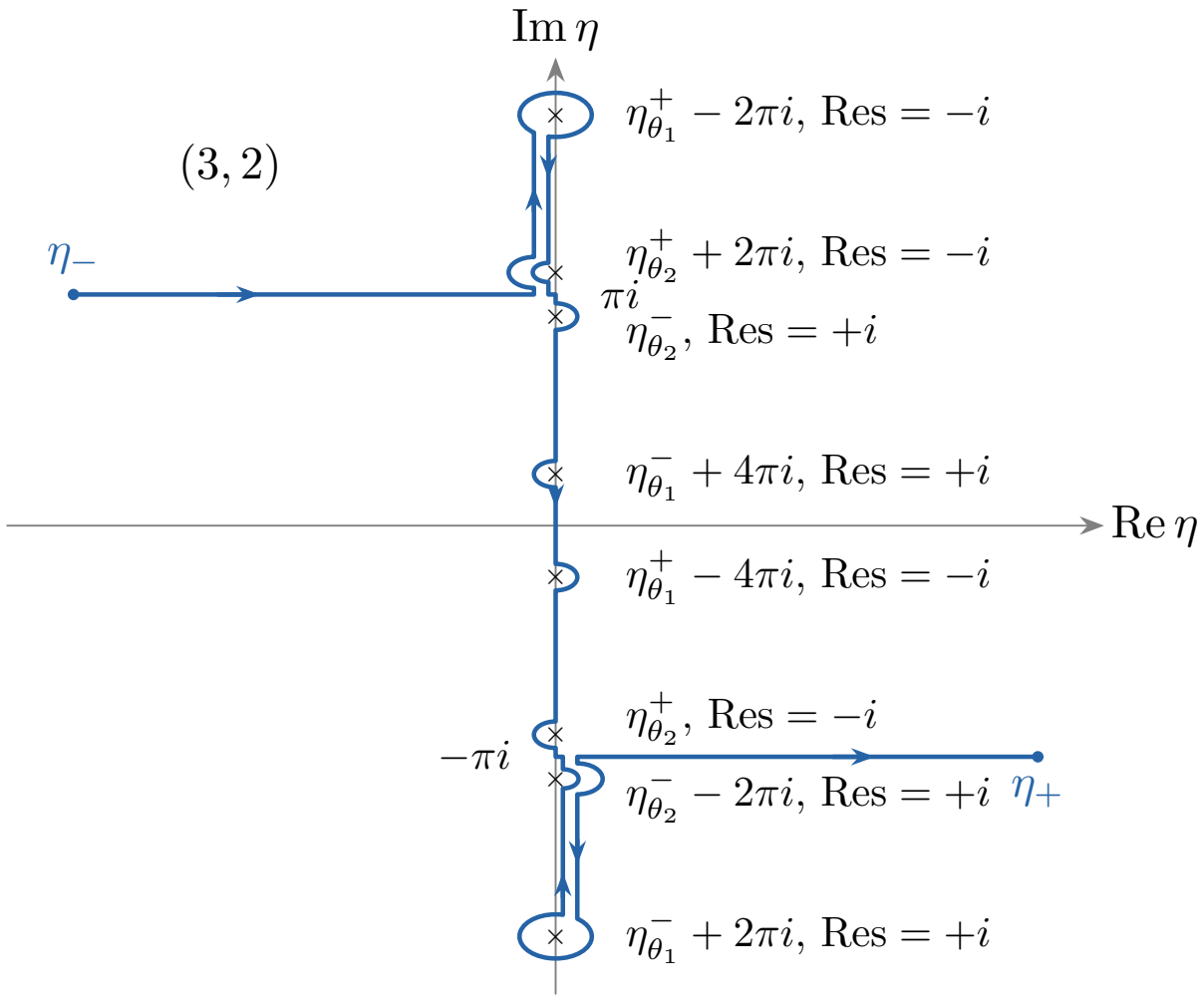
\begin{figure}[H]
\centering
\begingroup\def\etaFigureScale{0.8}\definecolor{contourblue}{HTML}{2563A6}\begin{tikzpicture}[x=1cm,y=0.61cm,>=Stealth,
  line cap=round,line join=round,
  axis/.style={->,black!50,line width=.36pt},
  contour/.style={contourblue,line width=.85pt},
  direction/.style={contourblue,line width=.85pt,-{Stealth[length=4.5pt,width=3.2pt]}},
  pole/.style={font=\fontsize{6}{7}\selectfont,inner sep=0pt},
  polelabel/.style={font=\small,inner sep=.7pt},
  every node/.style={inner sep=1.5pt}]
\begin{scope}[scale=\etaFigureScale,transform shape]
\draw[axis] (-4.55,0) -- (4.55,0) node[right,black] {$\operatorname{Re}\eta$};
\draw[axis] (0,-6.3631853071796) -- (0,6.3631853071796) node[above,black] {$\operatorname{Im}\eta$};
\node[anchor=west,font=\small] at (0.31,3.1415926535898) {$\pi i$};
\node[anchor=east,font=\small] at (-0.31,-3.1415926535898) {$-\pi i$};
\node[] at (-2.7,4.8831853071796) {$(3,2)$};
\draw[contour] (-4,3.1415926535898)
  -- (-0.18,3.1415926535898)
  -- (-0.18,3.2315926535898)
  arc[start angle=-90,end angle=-270,radius=0.21]
  -- (-0.18,5.3431853071796)
  arc[start angle=-126.86989764584,end angle=-461.53695903282,radius=0.3]
  -- (-0.06,3.5715926535898)
  arc[start angle=90,end angle=270,radius=0.13]
  -- (-0.06,3.1415926535898)
  -- (0,3.1415926535898)
  -- (0,3.0215926535898)
  arc[start angle=90,end angle=-90,radius=0.18]
  -- (0,0.88)
  arc[start angle=90,end angle=270,radius=0.18]
  -- (0,-0.52)
  arc[start angle=90,end angle=-90,radius=0.18]
  -- (0,-2.6615926535898)
  arc[start angle=90,end angle=270,radius=0.18]
  -- (0,-3.1415926535898)
  -- (0.06,-3.1415926535898)
  -- (0.06,-3.3115926535898)
  arc[start angle=450,end angle=270,radius=0.13]
  -- (0.06,-5.2892465380456)
  arc[start angle=-281.53695903282,end angle=53.130102354156,radius=0.3]
  -- (0.18,-3.6515926535898)
  arc[start angle=-90,end angle=90,radius=0.21]
  -- (0.18,-3.1415926535898)
  -- (4,-3.1415926535898);
\draw[direction] (-2.8,3.1415926535898) -- (-2.45,3.1415926535898);
\draw[direction] (2.3,-3.1415926535898) -- (2.65,-3.1415926535898);
\draw[direction] (0,0.49) -- (0,0.24);
\draw[direction] (0.18,-4.2715926535898) -- (0.18,-4.6115926535898);
\draw[direction] (0.06,-5.0515926535898) -- (0.06,-4.7115926535898);
\draw[direction] (-0.18,4.2715926535898) -- (-0.18,4.6115926535898);
\draw[direction] (-0.06,5.0515926535898) -- (-0.06,4.7115926535898);
\node[pole] at (0,5.5831853071796) {$\times$};
\node[polelabel,anchor=west] at (0.55,5.5831853071796) {$\eta_{\theta_1}^{+}-2\pi i,\,\mathrm{Res}=-i$};
\node[pole] at (0,3.4415926535898) {$\times$};
\node[polelabel,anchor=west] at (0.55,3.6715926535898) {$\eta_{\theta_2}^{+}+2\pi i,\,\mathrm{Res}=-i$};
\node[pole] at (0,2.8415926535898) {$\times$};
\node[polelabel,anchor=west] at (0.55,2.6115926535898) {$\eta_{\theta_2}^{-},\,\mathrm{Res}=+i$};
\node[pole] at (0,0.7) {$\times$};
\node[polelabel,anchor=west] at (0.55,0.7) {$\eta_{\theta_1}^{-}+4\pi i,\,\mathrm{Res}=+i$};
\node[pole] at (0,-0.7) {$\times$};
\node[polelabel,anchor=west] at (0.55,-0.7) {$\eta_{\theta_1}^{+}-4\pi i,\,\mathrm{Res}=-i$};
\node[pole] at (0,-2.8415926535898) {$\times$};
\node[polelabel,anchor=west] at (0.55,-2.6115926535898) {$\eta_{\theta_2}^{+},\,\mathrm{Res}=-i$};
\node[pole] at (0,-3.4415926535898) {$\times$};
\node[polelabel,anchor=west] at (0.55,-3.6715926535898) {$\eta_{\theta_2}^{-}-2\pi i,\,\mathrm{Res}=+i$};
\node[pole] at (0,-5.5831853071796) {$\times$};
\node[polelabel,anchor=west] at (0.55,-5.5831853071796) {$\eta_{\theta_1}^{-}+2\pi i,\,\mathrm{Res}=+i$};
\fill[contourblue] (-4,3.1415926535898) circle[radius=1.35pt];
\node[above=3pt,text=contourblue] at (-4,3.1415926535898) {$\eta_-$};
\fill[contourblue] (4,-3.1415926535898) circle[radius=1.35pt];
\node[below=3pt,text=contourblue] at (4,-3.1415926535898) {$\eta_+$};
\end{scope}
\path let \p1=(current bounding box.west), \p2=(current bounding box.east),
          \n1={max(abs(\x1),abs(\x2))} in (-\n1,0) -- (\n1,0);
\end{tikzpicture}\endgroup
\caption{The $\eta$ contour for the $(3,2)$ saddle.}
\label{fig:eta-32}
\end{figure}

\begin{figure}[H]
\centering
    \includegraphics[width=0.7\linewidth]{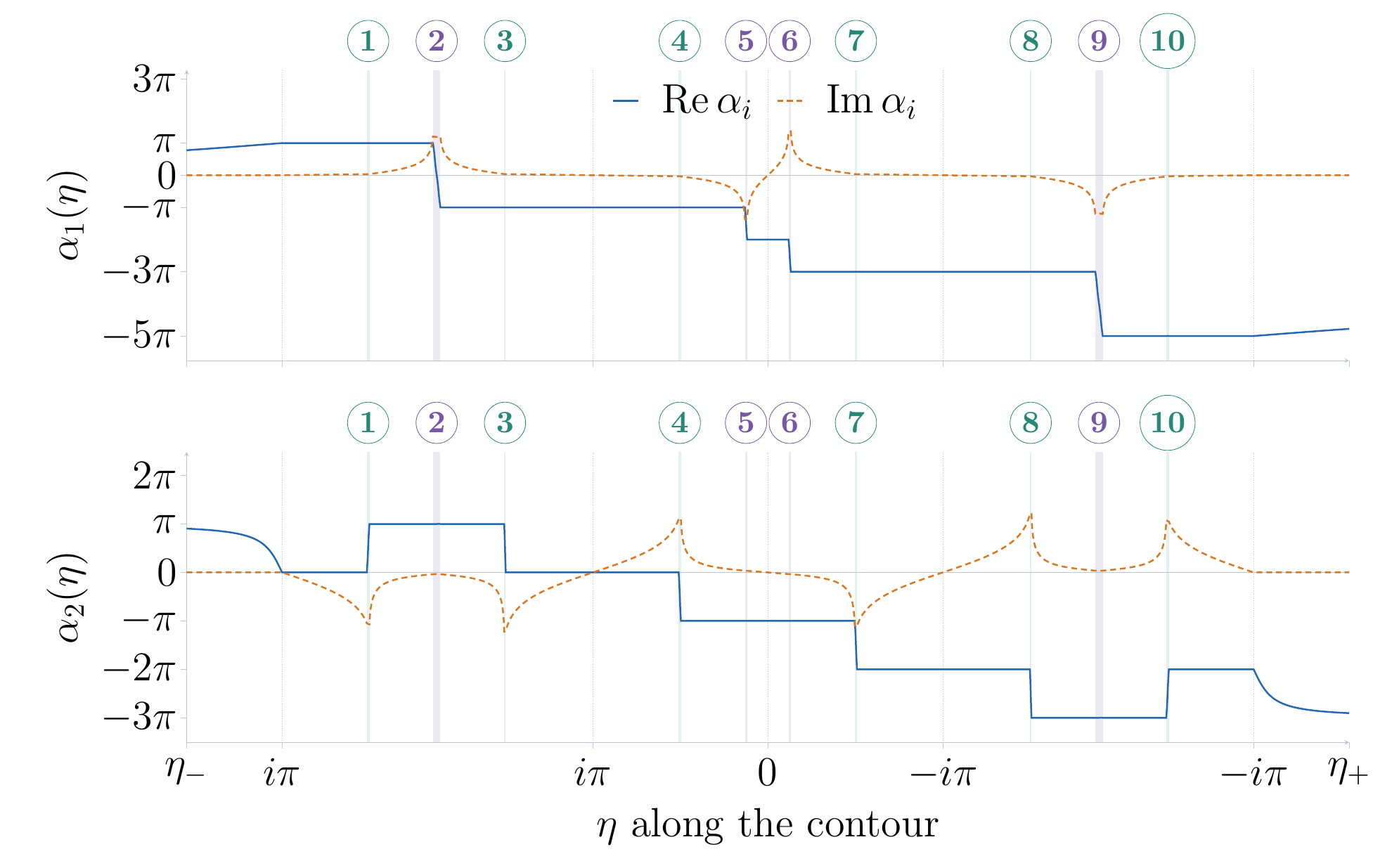}
    \caption{The angle profiles for $(3,2)$}
    \label{fig:alpha_32}
\end{figure}

\begin{figure}[H]
\centering
    \includegraphics[width=0.7\linewidth]{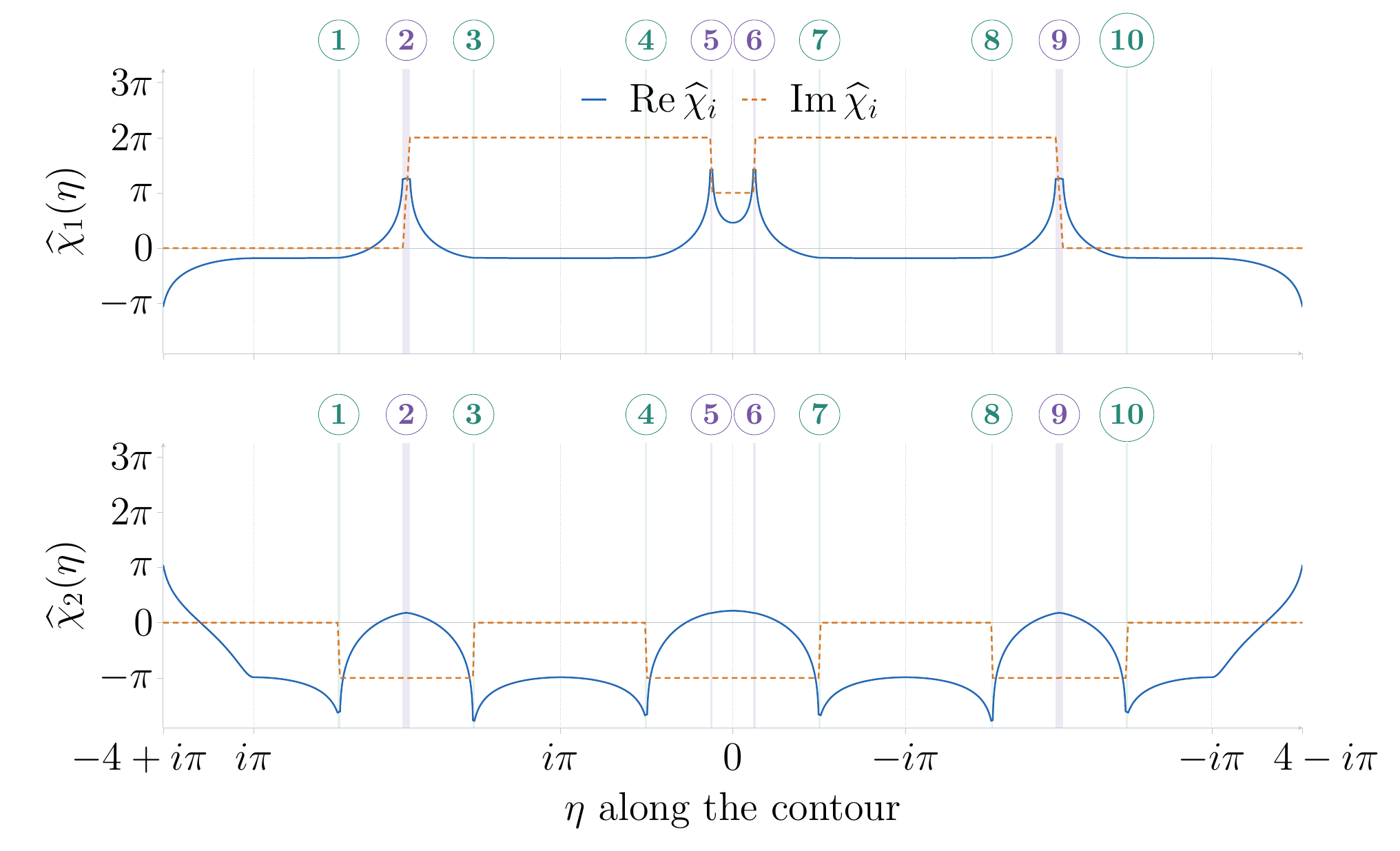}
    \caption{The boundary particle profile for $(3,2)$}
    \label{fig:chi_32}
\end{figure}

\begin{figure}[H]
\centering
    \includegraphics[width=0.7\linewidth]{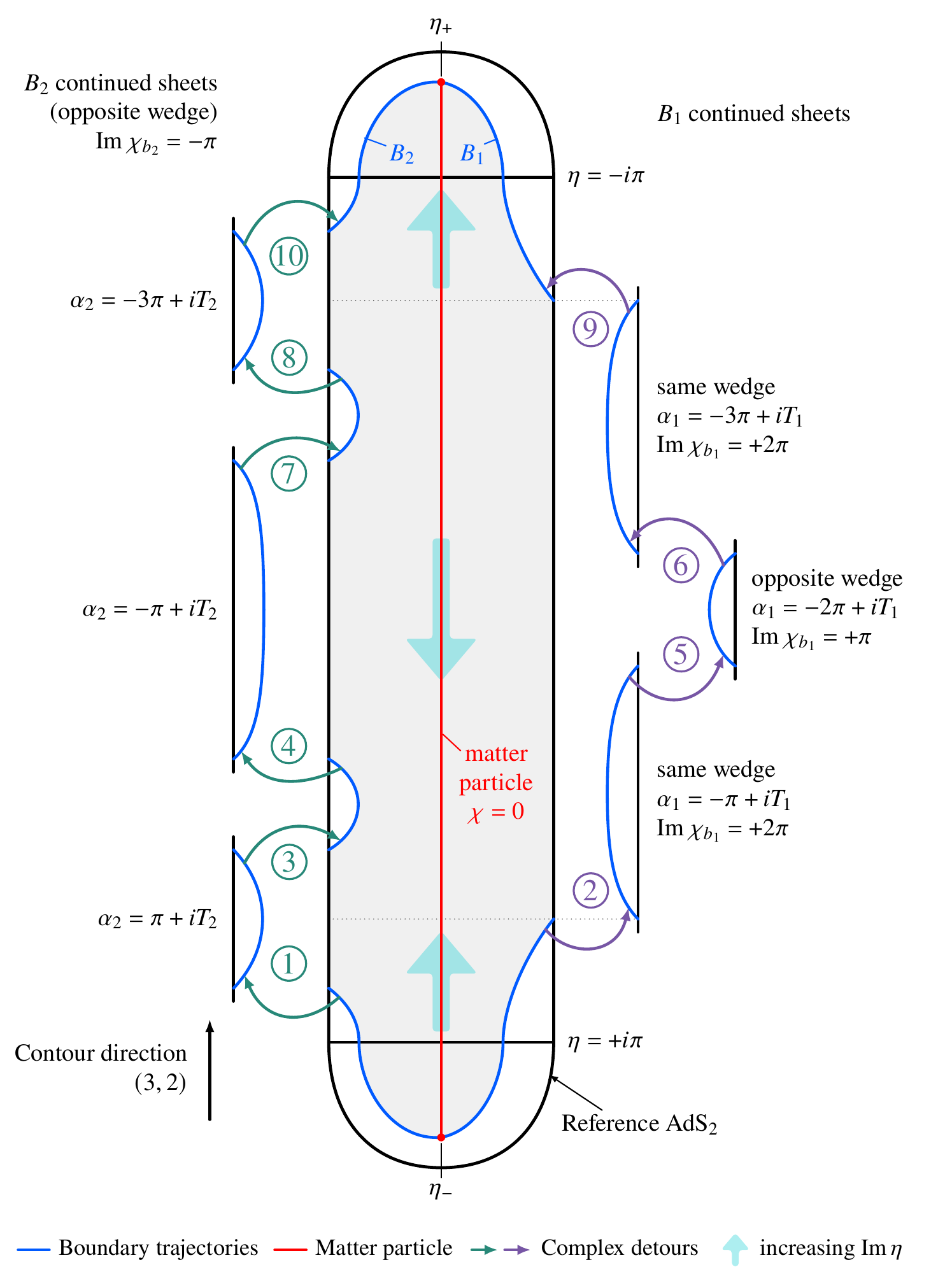}
    \caption{The spacetime description for $(3,2)$}
    \label{fig:spacetime_32}
\end{figure}

\end{document}